\documentclass[nofootinbib,superscriptaddress,floatfix,amsmath,showpacs]{revtex4-1} 
\usepackage[utf8]{inputenc}
\usepackage{graphicx}
\usepackage{dcolumn}
\usepackage{bm}
\usepackage{color} 
\usepackage{slashed}
\usepackage{amssymb}
\usepackage{graphicx}
\usepackage{subcaption}
\usepackage{verbatim}
\usepackage{comment}
\usepackage{wasysym}
\usepackage{textcomp}
\usepackage{amsfonts}
\usepackage{graphics}
\usepackage{epstopdf}
\usepackage{multirow}
\usepackage{adjustbox}
\usepackage{lipsum}
\usepackage{rotating}
\usepackage{xcolor}
\usepackage{wrapfig}
\usepackage{epsfig}

\definecolor{blu}{rgb}{0, 0, 0.699219}
\definecolor{bluc}{rgb}{0, 0, 0.898438}
\definecolor{blus}{rgb}{0, 0, 0.398438}
\definecolor{rosso}{rgb}{0.601562, 0, 0}
\definecolor{rossoc}{rgb}{0.800781, 0, 0}
\definecolor{rossos}{rgb}{0.449219, 0, 0}
\definecolor{verde}{rgb}{0.0585938, 0.75, 0.308594}
\definecolor{verdec}{rgb}{0.0664062, 0.851562, 0.347656}
\definecolor{verdes}{rgb}{0.046875, 0.601562, 0.246094}
\usepackage[bookmarks=false,breaklinks=true,pdfborder={0 0 1},backref=false,colorlinks=false]
{hyperref}
\hypersetup{pdfstartview=FitH}
\usepackage[compat=1.1.0]{tikz-feynman}
\DeclareRobustCommand{\orcidicon}{\hspace{-2.1mm}
\begin{tikzpicture}
\draw[lime,fill=lime] (0,0.0) circle [radius=0.13] node[white] {{\sffamily\tiny ID}}; \draw[white,fill=white] (-0.0525,0.095) circle [radius=0.007];
\end{tikzpicture} \hspace{-3.7mm}}
\foreach \x in {A, ..., Z} {\expandafter\xdef\csname orcid\x\endcsname{\noexpand\href{https://orcid.org/\csname orcidauthor\x\endcsname} {\noexpand\orcidicon}}}

\begin{document}
\newcommand{\hs}{\hspace*{0.5cm}}
\newcommand{\vs}{\vspace*{0.5cm}}
\newcommand{\ben}{\begin{enumerate}}
\newcommand{\bde}{\begin{widetext}}
\newcommand{\ede}{\end{widetext}}
\newcommand{\nn}{\nonumber}
\newcommand{\crn}{\nonumber \\}
\newcommand{\Tr}{\mathrm{Tr}}
\newcommand{\non}{\nonumber}
\newcommand{\noi}{\noindent}
\newcommand{\al}{\alpha}
\newcommand{\la}{\lambda}
\newcommand{\bet}{\beta}
\newcommand{\ga}{\gamma}
\newcommand{\va}{\varphi}
\newcommand{\om}{\omega}
\newcommand{\pa}{\partial}
\newcommand{\+}{\dagger}
\newcommand{\fr}{\frac}
\newcommand{\bc}{\begin{center}}
\newcommand{\ec}{\end{center}}
\newcommand{\Ga}{\Gamma}
\newcommand{\de}{\delta}
\newcommand{\De}{\Delta}
\newcommand{\ep}{\epsilon}
\newcommand{\varep}{\varepsilon}
\newcommand{\ka}{\kappa}
\newcommand{\La}{\Lambda}
\newcommand{\si}{\sigma}
\newcommand{\Si}{\Sigma}
\newcommand{\ta}{\tau}
\newcommand{\up}{\upsilon}
\newcommand{\Up}{\Upsilon}
\newcommand{\ze}{\zeta}
\newcommand{\ps}{\psi}
\newcommand{\Ps}{\Psi}
\newcommand{\ph}{\phi}
\newcommand{\vph}{\varphi}
\newcommand{\Ph}{\Phi}
\newcommand{\Om}{\Omega}
\newcommand{\AdrHEPC}{Phenikaa Institute for Advanced Study, Phenikaa University, Nguyen Trac, Duong Noi, Hanoi 100000, Vietnam}

\title{Dark matter as an isopartner of normal matter} 

\author{Chems eddine Merabet\,\,\orcidC} 
\email{chemseddine.merabet@univ-jijel.dz}
\affiliation{Laboratoire des Matériaux et Physique Mathématique, Faculté des Sciences Exactes et Informatique, University of Jijel PB 98 Ouled Aissa, DZ-18000 Jijel, Algeria}

\author{Nabil Baouche\,\,\orcidN}
\email{nabil.baouche@univ-jijel.dz}
\affiliation{Faculty of Science and Technology, University of Jijel PB 98 Ouled Aissa, DZ-18000 Jijel, Algeria}
\affiliation{Laboratoire de Physique des Particules et Physique Statistique, Ecole Normale Supérieure, BP 92 Vieux Kouba, DZ-16050 Algiers, Algeria}

\author{Amine Ahriche\,\,\orcidA}
\email{ahriche@sharjah.ac.ae}
\affiliation{Department of Applied Physics and Astronomy, University of Sharjah,
P.O. Box 27272 Sharjah, UAE.}
\affiliation{Research Institute of Sciences and Engineering, University of Sharjah,
P.O. Box 27272 Sharjah, UAE.}

\author{Phung Van Dong\,\,\orcidP} 
\email{dong.phungvan@phenikaa-uni.edu.vn (corresponding author)}
\affiliation{\AdrHEPC} 

\author{Nguyen Huy Thao\,\,\orcidT}
\email{nguyenhuythao@hpu2.edu.vn}
\affiliation{Faculty of Physics, Hanoi Pedagogical University 2, Xuan Hoa, Phu Tho, Vietnam}

\author{Van Que Tran\,\,\orcidQ}
\email{vqtran@phys.ncts.ntu.edu.tw}
\affiliation{Physics Division, National Center for Theoretical Sciences,
National Taiwan University, Taipei 106319, Taiwan}
\affiliation{\AdrHEPC}

\date{\today}

\begin{abstract}
According to weak isospin symmetry, each fermion belongs to a left-handed doublet, whereas the corresponding right-handed fermions are singlets. We propose a new isospin symmetry, denoted by $SU(2)_{H}$, under which each right-handed fermion is paired with a new isopartner that may belong to the dark sector. We demonstrate that $SU(2)_H$ unifies dark matter and ordinary matter within common multiplets, thereby extending the ordinary matter sector to include a dark sector. We assume that each new dark-sector particle carries a dark charge $D=\pm 1$, while ordinary standard model fields carry $D=0$. Since $D$ neither commutes nor closes algebraically with the $SU(2)_{H}$ generators, the gauge structure requires an additional Abelian charge, which we call the superdark charge. After gauge symmetry breaking, a residual dark parity, $P_{D}=(-1)^{D}$, remains conserved and stabilizes a dark matter candidate. Furthermore, the framework accommodates small neutrino masses via an inverse seesaw mechanism once sterile fermions are included. We analyze the gauge-boson sector, taking kinetic mixing into account, and diagonalize the scalar sector. Finally, we constrain the model using precision electroweak measurements, dark matter searches, and collider data. 
The observed relic abundance is obtained through resonant annihilation via the new Higgs boson $H_1$ or the new neutral gauge bosons $Z_{2,3}$; together with the LHC dilepton bound, this confines the $SU(2)_H$ breaking scale to $12.6~\mathrm{TeV}\lesssim\omega\lesssim 20.5$~TeV in a benchmark scenario, a range that will be largely probed at the high-luminosity LHC.
\end{abstract} 

\maketitle

\section{Introduction}

The standard model (SM) of fundamental particles and interactions has been remarkably successful in describing most observed phenomena~\cite{pdg}. However, it leaves several striking features of our universe unexplained. First, well-established evidence from neutrino oscillations requires neutrinos to have small, nonzero masses and mixing~\cite{kajita,mcdonald}. Second, astrophysical and cosmological observations establish the existence of dark matter (DM), which accounts for most of the mass of galaxies and galaxy clusters~\cite{bertone,arcadi}. In contrast, the conventional SM predicts massless neutrinos and provides no viable DM candidate, necessitating an extension of the SM.

One of the most compelling extensions of the SM is the left-right symmetric model, in which left-right symmetry serves as a guiding principle~\cite{lr1,lr2,lr3,lr4,lr5}. In this framework, right-handed neutrinos naturally appear, coupling to ordinary neutrinos and acquiring large Majorana masses upon left-right symmetry breaking. This generates small neutrino masses via the seesaw mechanism~\cite{minkowski,yanagida,gell-mann,mohapatra,valle}. However, like the SM, the minimal left-right symmetric model does not provide a DM candidate.

Among the modifications of the left-right symmetry idea, an alternative approach unifies the two Higgs doublets within a right-handed isospin symmetry, known as the gauged two-Higgs-doublet model~\cite{g2hdm,g2hdm2,g2hdm3}. Here, each right-handed fermion is paired with a new isopartner carrying the same electric charge but opposite new-isospin assignment, e.g., $(\nu_R,\nu^H_R)$, $(e^H_R,e_R)$, and so forth. Specifically, $\nu^H_R$ ($e^H_R$) carries an opposite new-isospin $-1/2$ ($1/2$) relative to the SM assignments. This introduces a new particle sector containing $\nu^H_R$, which has recently been interpreted as a DM candidate~\cite{g2hdm4,g2hdm5,g2hdm6}. Here, we propose a novel right-handed isospin symmetry, $SU(2)_H$, which differs from the left-right symmetric model—where ordinary fermions form doublets $(u_R,d_R)$ and $(\nu_R,e_R)$—as well as from the gauged two-Higgs-doublet model, which groups $(u_R,u^H_R)$ and $(d^H_R,d_R)$ (and similarly for right-handed leptons) into doublets of the same fermion type with opposite new-isospin values. Unlike the left-right symmetric model, the gauged two-Higgs-doublet model leaves the hypercharge unextended as in the SM because the doublet components share the same electric charge (e.g., $u_R$ and $u^H_R$). However, this can induce dangerously large mixing between these components, requiring an additional ad hoc global/local symmetry to suppress it.\footnote{In the gauged two-Higgs-doublet model, there are infinitely many choices of the extra Abelian symmetry that forbid unwanted scalar self-couplings and Yukawa interactions, many of which are anomaly free.}

A different, unconventional assignment of right-handed fermions appears in the alternative left-right model (ALRM) inspired by $E_6$~\cite{alrm1,alrm2}, in which the $SU(2)_R$ doublets are $(u,h)_R$ and $(n,e)_R$, where $h$ is an exotic quark of electric charge $-1/3$ and $n$ is an exotic neutral lepton, while $d_R$ and $\nu_R$ remain $SU(2)_R$ singlets. In its dark variants~\cite{dlrm1,dlrm2,dlrm3}, a global $U(1)_S$ symmetry is imposed so that the generalized lepton number $S-T_{3R}$ survives the breaking of $SU(2)_R\otimes U(1)_S$; consequently, $n_R$ and $W^\pm_R$ are odd, and the lightest $n$ becomes a fermionic dark-matter candidate. Gauging $U(1)_S$ requires additional exotic fermions to cancel the resulting anomalies~\cite{dlrm4}.

In our proposal, the right-handed isospin symmetry $SU(2)_H$ pairs an ordinary right-handed fermion $u_R$ $(d_R,e_R,\nu_R)$ with a new isopartner of opposite type $D_R\equiv d^H_R$ $(U_R\equiv u^H_R,N_R\equiv \nu^H_R,E_R\equiv e^H_R)$, respectively, carrying standard new-isospin assignments. Notably, dangerous tree-level mixing is automatically absent because the two components of each doublet carry different electric charges. By construction, the electric charge operator must take the form $Q=T_{3L}+T_{3H}+X$, with hypercharge $Y=T_{3H}+X$, where $X$ is a new Abelian charge introduced to determine hypercharge, distinct from $B-L$ in conventional left-right symmetric models.

Because the new isopartners in the dark sector carry a dark charge (which can also be viewed as an exotic $B-L$ assignment) of $D=\pm 1$, the dark charge neither commutes nor closes algebraically with $SU(2)_H$. Algebraic closure requires the dark charge to take the form $D=T_{3H}+M$, where $M$ is a new Abelian charge—termed the superdark charge—that defines the residual dark charge $D$. Alternatively, one could impose $B-L$ rather than a dark charge in this class of models; in this work, we focus exclusively on the dark-charge realization. After spontaneous symmetry breaking, a residual dark parity $P_D=(-1)^D=(-1)^{T_{3H}+M}$ emerges from $SU(2)_H \otimes U(1)_M$, stabilizing a DM candidate. Furthermore, introducing gauge-singlet sterile fermions naturally generates small neutrino masses via an inverse seesaw mechanism \cite{iss1,iss2,iss3,iss4}.

Compared with the dark variants of the ALRM, the present framework differs in four respects. First, every right-handed SM fermion belongs to an $SU(2)_H$ doublet, so that dark partners of both types, $U$, $D$, $N$, and $E$, appear. Second, the dark charge is gauged, $D=T_{3H}+M$, as dictated by algebraic closure, and the theory is free of anomalies generation by generation without any additional fermions; in fact, anomaly cancellation requires the dark sector. Third, dark parity is therefore a residual gauge symmetry rather than a remnant of an imposed global symmetry. Finally, the dark-matter candidate is a Majorana fermion that couples to the new neutral gauge bosons only through an axial current, so that, in contrast to a Dirac fermion, it has no coherent $Z'$-mediated scattering on nuclei.

The remainder of this paper is organized as follows. In Sec.~\ref{model}, we introduce the model. In Sec.~\ref{higgssec}, we diagonalize the scalar potential. In Sec.~\ref{gaugesec}, we derive the gauge-boson mass spectrum including kinetic mixing. In Sec.~\ref{ewt}, we examine electroweak precision constraints. In Sec.~\ref{fermass}, we determine the fermion masses, including those of neutrinos. In Sec.~\ref{sec:interactions}, we derive the fermion-gauge and scalar-gauge boson interactions. In Sec.~\ref{colliderb}, we analyze collider bounds. In Sec.~\ref{darkmatter}, we compute DM observables. Finally, we summarize our findings and conclude in Sec.~\ref{concl}, while anomaly cancellation, vacuum stability conditions, and the scalar gauge-boson vertices are detailed in Appendices~\ref{appa}, \ref{appb}, and~\ref{appc}, respectively.

\section{\label{model} The model}

The gauge symmetry of the model is given by
\begin{equation}
SU(3)_C\otimes SU(2)_L\otimes SU(2)_H\otimes U(1)_X\otimes U(1)_M,
\end{equation}
where the first two factors correspond to QCD and weak isospin, respectively. As stated above, $SU(2)_H$ groups each ordinary right-handed fermion with a new isopartner of opposite type into a doublet—namely $(u_R,D_R)$, $(U_R,d_R)$, $(\nu_R,E_R)$, and $(N_R,e_R)$—while $D_L,U_L,E_L$, and $N_L$ remain singlets under this group. The electric charge $Q$ neither commutes nor closes algebraically with $SU(2)_L$ or $SU(2)_H$. Indeed, for $(u_R,D_R)$, $Q=\mathrm{diag}(2/3,-1/3)$ implies $[Q,T_{1H}\pm i T_{2H}]=\pm (T_{1H}\pm i T_{2H})\neq 0$, so $Q$ does not commute with $SU(2)_H$; similarly, for $(u_L,d_L)$, $Q=\mathrm{diag}(2/3,-1/3)$ leads to $[Q,T_{1L}\pm i T_{2L}]=\pm (T_{1L}\pm i T_{2L})\neq 0$, so $Q$ does not commute with $SU(2)_L$, as usual. In both cases, $\mathrm{Tr}(Q)=1/3\neq 0$, which prevents algebraic closure unless $Q$ is combined with the generators of $SU(2)_{L,H}$ to form a traceless combination. Observing that $[Q-T_{3L}-T_{3H},T_{1L}\pm i T_{2L}]=0=[Q-T_{3L}-T_{3H},T_{1H}\pm i T_{2H}]$, algebraic closure requires a new Abelian charge $X=Q-T_{3L}-T_{3H}$, or equivalently,
\begin{equation}
Q=T_{3L}+T_{3H}+X,
\end{equation}
where $T_{iL}$ and $T_{iH}$ ($i=1,2,3$) denote the generators of $SU(2)_L$ and $SU(2)_H$, respectively. Accordingly, the ordinary hypercharge is embedded as $Y=T_{3H}+X$.

As discussed above, the new isopartner fermions belong to a dark sector governed by a dark charge $D$. Since ordinary fermions (including right-handed neutrinos) carry zero dark charge, the dark charges of the dark fermions are fixed by $SU(2)_H$ to be $(0,-1)$ or $(1,0)$ when paired with an up-type or down-type ordinary fermion, respectively. Consequently, the dark fermions carry dark charges $D(U_{L,R})=D(N_{L,R})=1$ for up-type dark states and $D(D_{L,R})=D(E_{L,R})=-1$ for down-type dark states, analogous to the electric charge assignments in weak doublets. The dark charge $D$ neither commutes nor closes algebraically with $SU(2)_H$, i.e., $[D, T_{1H}\pm i T_{2H}]=\pm (T_{1H}\pm i T_{2H})\neq 0$ and $\mathrm{Tr}(D)\neq 0$, since $D=\mathrm{diag}(1,0)$ or $\mathrm{diag}(0,-1)$ on a right-handed fermion doublet. Using $[T_{3H}, T_{1H}\pm i T_{2H}]=\pm (T_{1H}\pm i T_{2H})$, we obtain $[D-T_{3H}, T_{1H}\pm i T_{2H}]= 0$. Hence, algebraic closure requires a new Abelian charge $M=D-T_{3H}$, or
\begin{equation}
D=T_{3H}+M.
\end{equation}

\begin{table}[h]
\bc
\begin{tabular}{lccccc}
\hline\hline
Field & $SU(3)_C$ & $SU(2)_L$ & $SU(2)_H$ & $U(1)_X$ & $U(1)_M$\\ 
\hline
$l_L=\begin{pmatrix}
\nu_L\\
e_L
\end{pmatrix}$ & 1 & 2 & 1 & $-\fr 1 2 $ & 0\\
$q_L=\begin{pmatrix}
u_L\\
d_L
\end{pmatrix}$ & 3 & 2 & 1 & $\fr 1 6$ & 0 \\
$I^\nu_R=\begin{pmatrix}
\nu_R\\
E_R
\end{pmatrix}$ & 1 & 1 & 2 & $-\fr 1 2 $ & $-\fr 1 2 $\\
$I_R^e=\begin{pmatrix}
N_R\\
e_R
\end{pmatrix}$ & 1 & 1 & 2 & $-\fr 1 2 $ & $\fr 1 2 $\\
$I_R^u=\begin{pmatrix}
u_R\\
D_R
\end{pmatrix}$ & 3 & 1 & 2 & $\fr 1 6$ & $-\fr 1 2$\\
$I_R^d=\begin{pmatrix}
U_R\\
d_R
\end{pmatrix}$ & 3 & 1 & 2 & $\fr 1 6$ & $\fr 1 2$\\
$N_L$ & 1 & 1 & 1 & 0 & 1\\$E_L$ & 1 & 1 & 1 & $-1$ & $-1$\\
$U_L$ &3 & 1 & 1 & $\fr 2 3$ & 1\\
$D_L$ & 3 & 1 & 1 & $-\fr 1 3$ & $-1$\\
$\varphi=\begin{pmatrix}
\eta^0 & H^+\\
\eta^- & H^0
\end{pmatrix}$ & 1 & 2 & $2^*$ & 0 & $- \fr 1 2 $\\ 
$\phi=\begin{pmatrix}
\phi^+\\
\phi^0
\end{pmatrix}$ & 1 & 1 & 2 & $\fr{1}{2}$ & $\fr{1}{2}$\\
$\chi$ & 1 & 1 & 1 & 0 & $-2$ \\
\hline\hline
\end{tabular}
\caption{\label{tab1} Field representation content of the model.}
\ec
\end{table}

The complete particle content and gauge quantum numbers of the model are summarized in Table~\ref{tab1}.\footnote{Anomaly cancellation is verified in Appendix~\ref{appa}.} In addition to the fermions, we introduce the scalar multiplets $\varphi$, $\phi$, and $\chi$ required for spontaneous symmetry breaking and fermion mass generation. Specifically, the vacuum expectation value (VEV) of $\phi$,
\begin{equation}
\langle \phi\rangle =\begin{pmatrix} 0 \\ \om/\sqrt{2}\end{pmatrix},
\end{equation}
breaks $SU(2)_H\otimes U(1)_X\otimes U(1)_M$ down to $U(1)_Y\otimes U(1)_D$ and generates Dirac masses for the new fermions $N,E,U$, and $D$. The VEV of $\chi$,
\begin{equation}
\langle \chi\rangle =\La/\sqrt{2},
\end{equation}
breaks $U(1)_D$ down to the dark parity $P_D=(-1)^D$ and provides a Majorana mass for $N_L$, which plays a key role in the neutral-fermion mass spectrum. Finally, the VEV of $\varphi$,
\begin{equation}
\langle \varphi\rangle = \begin{pmatrix} 0 & 0\\
0 & v/\sqrt{2}\end{pmatrix},
\end{equation}
breaks $SU(2)_L\otimes U(1)_Y$ down to $U(1)_Q$, generating masses for the ordinary SM fermions and weak gauge bosons. Thus, the symmetry-breaking chain proceeds as
\bc
\begin{tabular}{c}
$SU(3)_C\otimes SU(2)_L\otimes SU(2)_H\otimes U(1)_X\otimes U(1)_M$\\
$\downarrow \om,\La$\\
$SU(3)_C\otimes SU(2)_L\otimes U(1)_Y\otimes P_D$\\
$\downarrow v$\\
$SU(3)_C\otimes U(1)_Q\otimes P_D$.\\
\end{tabular}
\ec

The form of the residual dark parity is straightforward to derive. Any unbroken generator $R$ of $SU(2)_L\otimes SU(2)_H\otimes U(1)_X\otimes U(1)_M$ must be a linear combination $R=a_i T_{iL}+b_i T_{iH}+cX+dM$. Invariance of the vacua $\om$ and $v$ requires $R\langle \phi\rangle =0$ and $[R,\langle \varphi\rangle]=0$, yielding $b_1=b_2=0$, $b_3=c+d$, $a_1=a_2=0$, and $a_3=c$. Hence, $R=c(T_{3L}+T_{3H}+X)+d(T_{3H}+M)=cQ+dD$. Note that $Q$ and $D$ commute, and $Q$ remains unbroken by $\La$, leaving $U(1)_Q$ as the exact electromagnetic gauge symmetry. By contrast, the continuous $U(1)_D$ symmetry is broken by $\La$, leaving a discrete subgroup $U(\al)=e^{i\al D}$ satisfying $U(\al)\La=\La$. Since $\chi$ carries $D=-2$, this implies $e^{-2i\al}=1$, or $\al=k\pi$ for integer $k$. Thus, $P_D=U(k\pi)=e^{ik\pi D}=(-1)^{kD}=\{1,(-1)^D\}\cong Z_2$, and we define the dark parity as $P_D=(-1)^D$. Table~\ref{tab2} lists the dark charge and dark parity assignments of all fields in the model.\footnote{In the gauged two-Higgs-doublet model, the dark fields are odd under an accidental hidden parity, called $h$-parity, whose deeper origin was not identified \cite{g2hdm4}. We suggest that it originates from the gauge symmetry $SU(3)_C\otimes SU(2)_L \otimes U(1)_Y \otimes SU(2)_H\otimes U(1)_{\mathcal{X}}$ if one assigns $(\nu_L,e_L)\sim (1,2,-1/2,1,0)$, $(u_L,d_L)\sim (3,2,1/6,1,0)$, $(\nu_R,\nu^H_R)\sim (1,1,0,2,-1/2)$, $(e^H_R,e_R)\sim (1,1,-1,2,1/2)$, $(u_R,u^H_R)\sim (3,1,2/3,2,-1/2)$, $(d^H_R,d_R)\sim (3,1,-1/3,2,1/2)$, $\nu^H_L\sim(1,1,0,1,-1)$, $e^H_L\sim (1,1,-1,1,1)$, $u^H_L\sim(3,1,2/3,1,-1)$, and $d^H_L\sim(3,1,-1/3,1,1)$. The $h$-parity is then $h=(-1)^{T_{3H}+\mathcal{X}}$.} Note that dark parity conservation forbids the electrically neutral field $\eta^0$ from acquiring a VEV.

\begin{table}[h]
\bc
\begin{tabular}{lccccccccccccccccccc}
\hline\hline
Particle & $\nu$ & $e$ & $u$ & $d$ & $H^{+,0}$ & $\phi^0$ & $A$ & $Z$ & $Z'$ & $Z''$ & $W$ & $N$ & $E^c$ & $U$ & $D^c$ & $\eta^{+,0*}$ & $\phi^+$ & $W'^+$ & $\chi$ \\
\hline 
$D=T_{3H}+M$ & 0 & 0 & 0 & 0 & 0 & 0 & 0 & 0 & 0 & 0 &0 &  1&  1 &  1&  1&  1&  1&  1 & $-2$\\
$P_D=(-1)^D$ & 1& 1& 1& 1& 1& 1& 1& 1& 1& 1& 1 & $-1$& $-1$& $-1$& $-1$& $-1$& $-1$& $-1$ & 1\\
\hline\hline
\end{tabular}
\caption{\label{tab2} Dark charge and dark parity of the model particles.}
\ec
\end{table}

The total Lagrangian is given by
\begin{equation}
\mathcal{L}=\mathcal{L}_{\mathrm{kin}}+\mathcal{L}_{\mathrm{Yuk}}-V(\varphi,\phi,\chi),
\end{equation}
where the Yukawa Lagrangian and scalar potential read
\begin{equation}
\begin{aligned}
\mathcal{L}_{\mathrm{Yuk}}
=&\; y_u\bar{q}_L\tilde{\varphi} I_R^u
+y_d\bar{q}_L \varphi I_R^d
+y_\nu\bar{l}_L\tilde{\varphi} I_R^\nu
+y_e\bar{l}_L \varphi I_R^e +
\frac{1}{2} y_{\chi} 
\chi\bar{N}_L^{c} N_L\crn
&+
y_U\bar{I}_R^d\tilde{\phi} U_L
+y_D \bar{I}_R^u\phi D_L +
y_N\bar{I}_R^e\tilde{\phi} N_L
+y_E\bar{I}_R^\nu \phi E_L
+\mathrm{H.c.},
\end{aligned}
\label{eq:yukawa}
\end{equation}
\begin{equation}
\begin{aligned}
V(\varphi, \phi, \chi) &=\mu_\chi^2 \chi^\dagger \chi+  \mu_\phi^2 \phi^\dagger \phi +\mu_\varphi^2 \text{Tr}(\varphi^\dagger \varphi)   + \lambda_1 (\chi^\dagger \chi)^2 + \lambda_2 (\phi^\dagger \phi)^2 \\
&\quad + \lambda_3 \text{Tr}^2(\varphi^\dagger \varphi) + \lambda_4 \text{Tr}(\varphi^\dagger \varphi)^2   + \lambda_5 (\phi^\dagger \phi)(\chi^\dagger \chi) \\
&\quad + \lambda_6 \text{Tr}(\varphi^\dagger \varphi)(\chi^\dagger \chi)  + \lambda_7 \text{Tr}(\varphi^\dagger \varphi)(\phi^\dagger \phi) + \lambda_8 \phi^\dagger \varphi^\dagger \varphi \phi,
\end{aligned}
\label{eq:potential}
\end{equation}
with $\tilde{\phi}\equiv i\sigma_2 \phi^*$, $\tilde{\varphi}\equiv i\sigma_2 \varphi^* i\sigma_2$, and ``$\Tr$'' denoting the trace. Note that $\tilde{\phi}$ and $\tilde{\varphi}$ carry $U(1)$ charges opposite to those of $\phi$ and $\varphi$, respectively, while transforming under $SU(2)_{L,H}$ identically to the original fields, i.e., $\tilde{\varphi}\rightarrow U_L \tilde{\varphi}U^\dagger_H$ and $\tilde{\phi} \rightarrow  U_H \tilde{\phi}$. The conditions for the scalar potential to be bounded from below and to realize the desired symmetry-breaking vacuum are analyzed in Appendix~\ref{appb}.

The kinetic Lagrangian is
\begin{equation}
\begin{aligned}
\mathcal{L}_{\mathrm{kin}} &= \sum_F \bar{F}i\gamma^\mu D_\mu F + \sum_S (D^\mu S)^\dagger (D_\mu S) \\
&\quad - \frac{1}{4} G_{n\mu\nu}G_n^{\mu\nu} - \frac{1}{4} A_{iL\mu\nu}A_{iL}^{\mu\nu} - \frac{1}{4} A_{iH\mu\nu}A_{iH}^{\mu\nu} \\
&\quad - \frac{1}{4} B_{\mu\nu}B^{\mu\nu} - \frac{1}{4} C_{\mu\nu}C^{\mu\nu} - \frac{\delta}{2} B_{\mu\nu}C^{\mu\nu},
\end{aligned}
\end{equation}
where $F$ and $S$ run over all fermion and scalar multiplets, respectively. The covariant derivative and field-strength tensors are given by
\begin{eqnarray}
D_\mu &=& \partial_\mu + i g_s t_n G_{n\mu} + i g_L T_{iL} A_{iL\mu}\crn 
&&+ i g_H T_{iH} A_{iH\mu} + i g_X X B_\mu + i g_M M C_\mu,\\
G_{n\mu\nu} &=& \partial_\mu G_{n\nu} - \partial_\nu G_{n\mu} - g_s f_{npq} G_{p\mu} G_{q\nu}, \\
A_{iL\mu\nu} &=& \partial_\mu A_{iL\nu} - \partial_\nu A_{iL\mu} - g_L \epsilon_{ijk} A_{jL\mu} A_{kL\nu}, \\
A_{iH\mu\nu} &=& \partial_\mu A_{iH\nu} - \partial_\nu A_{iH\mu} - g_H \epsilon_{ijk} A_{jH\mu} A_{kH\nu}, \\
B_{\mu\nu} &=& \partial_\mu B_\nu - \partial_\nu B_\mu, \hs C_{\mu\nu} = \partial_\mu C_\nu - \partial_\nu C_\mu,
\end{eqnarray}
where $(g_s, g_L, g_H, g_X, g_M)$, $(t_n, T_{iL}, T_{iH}, X, M)$, and $(G_{n\mu}, A_{iL\mu}, A_{iH\mu}, B_\mu, C_\mu)$ denote the gauge couplings, generators, and gauge fields of $(SU(3)_C, SU(2)_L, SU(2)_H, U(1)_X, U(1)_M)$, respectively, while $f_{npq}$ ($n,p,q=1,2,\dots,8$) and $\epsilon_{ijk}$ ($i,j,k=1,2,3$) are the structure constants of $SU(3)_C$ and $SU(2)_{L,H}$.

Here, $\delta$ is a dimensionless parameter characterizing kinetic mixing between the Abelian gauge bosons $B_{\mu}$ and $C_{\mu}$ of $U(1)_X$ and $U(1)_M$~\cite{km0,km0p,km1,km2}. Owing to this kinetic mixing term, $B_\mu$ and $C_\mu$ are not canonically normalized and orthogonal. Performing the non-unitary field redefinition $(B_\mu, C_\mu) \to (\hat{B}_\mu, \hat{C}_\mu)$,
\begin{equation}
\hat{B}_\mu=B_\mu +\delta C_\mu, \quad \hat{C}_\mu=\sqrt{1-\delta^2}C_\mu,
\end{equation}
brings the Abelian gauge kinetic terms into canonical form:
\begin{eqnarray}
\mathcal{L}_{\mathrm{kin}} &\supset& - \frac{1}{4} B_{\mu\nu}B^{\mu\nu} - \frac{1}{4} C_{\mu\nu}C^{\mu\nu} - \frac{\delta}{2} B_{\mu\nu}C^{\mu\nu} =-\frac{1}{4} \hat{B}_{\mu \nu} \hat{B}^{\mu \nu }  -\frac{1}{4} \hat{C}_{\mu \nu} \hat{C}^{\mu \nu }.
\end{eqnarray}
Positive definiteness of the kinetic energy of $\hat{C}_\mu$ requires $1-\delta^2>0$, i.e., $|\delta|<1$. Substituting $C_\mu=\frac{1}{\sqrt{1-\delta^2}}\hat{C}_\mu$ and $B_\mu=\hat{B}_\mu-\frac{\delta}{\sqrt{1-\delta^2}}\hat{C}_\mu$ into the covariant derivative yields
\begin{eqnarray}
D_\mu &=& \partial_\mu + i g_s t_n G_{n\mu} + i g_L T_{iL} A_{iL\mu} + i g_H T_{iH} A_{iH\mu} \crn
&&+ i g_X X \hat{B}_\mu + \frac{i}{\sqrt{1-\delta^2}} (g_M M-\delta g_X X )  \hat{C}_\mu,
\end{eqnarray}
expressed in terms of the canonically normalized fields $\hat{B}_\mu$ and $\hat{C}_\mu$.

\section{\label{higgssec}Scalar sector}

Expanding the neutral scalar fields ($\eta^0, H^0, \phi^0, \chi$) around their VEVs, we write
\begin{equation}
\varphi= \begin{pmatrix}
\dfrac{\eta_R+i\eta_I}{\sqrt{2}} & H^+ \\
\eta^- & \dfrac{v+S_1+iA_1}{\sqrt{2}}
\end{pmatrix},
\end{equation}
\begin{equation}
\phi= \begin{pmatrix}
\phi^+ \\
\dfrac{\omega+S_2+iA_2}{\sqrt{2}}
\end{pmatrix},
\end{equation}
\begin{equation}
\chi=
\frac{1}{\sqrt{2}}
\left(
\Lambda+S_3+iA_3
\right).
\end{equation}

To determine the potential minimization conditions and scalar mass spectrum, we expand $V(\varphi, \phi, \chi)$ to second order in the component fields around the vacuum, decomposing it as $V(\varphi, \phi, \chi) = V_{\mathrm{min}} + V_{\mathrm{linear}} + V_{\mathrm{mass}} + V_{\mathrm{int}}$. Here, $V_{\mathrm{int}}$ contains cubic and quartic self-interactions irrelevant to the tree-level mass spectrum, while $V_{\mathrm{min}}$ is a constant vacuum energy term with no physical impact.

The linear part $V_{\mathrm{linear}}$ must vanish at the vacuum extremum, yielding the tadpole minimization conditions:
\begin{align}
\mu_{\varphi}^2 v + (\lambda_3 + \lambda_4)v^3 + \frac{1}{2}(\lambda_7 + \lambda_8)v \omega^2 + \frac{1}{2}\lambda_6 v \Lambda^2 &= 0, \label{tadpole1} \\
\mu_{\phi}^2 \omega + \lambda_2 \omega^3 + \frac{1}{2}(\lambda_7 + \lambda_8)v^2 \omega + \frac{1}{2}\lambda_5 \omega \Lambda^2 &= 0, \label{tadpole2} \\
\mu_{\chi}^2 \Lambda + \lambda_1 \Lambda^3 + \frac{1}{2}\lambda_5 \omega^2 \Lambda + \frac{1}{2}\lambda_6 v^2 \Lambda &= 0. \label{tadpole3}
\end{align}

The quadratic mass terms $V_{\mathrm{mass}}$ separate into CP-even neutral, CP-odd neutral, and charged scalar sectors:
\begin{equation}
V_{\mathrm{mass}} = V_{\mathrm{mass}}^{S} + V_{\mathrm{mass}}^{A} + V_{\mathrm{mass}}^{\mathrm{charged}}.
\end{equation}

Substituting the minimization conditions into the scalar potential, the CP-even neutral mass terms take the form
\begin{equation}
V^{S}_{\mathrm{mass}} = \frac{1}{2} \begin{pmatrix} S_1 & S_2 & S_3 \end{pmatrix} M_S^2 \begin{pmatrix} S_1 \\ S_2 \\ S_3 \end{pmatrix} + \frac{1}{2}m_{\eta_R}^2 \eta_R^2,
\end{equation}
where $M_S^2$ is the $3\times 3$ mass-squared matrix of $(S_1, S_2, S_3)$,
\begin{equation}
M_S^2 = \begin{pmatrix} 
2(\lambda_3 + \lambda_4)v^2 & (\lambda_7 + \lambda_8)v \omega & \lambda_6 v \Lambda \\ 
(\lambda_7 + \lambda_8)v \omega & 2\lambda_2 \omega^2 & \lambda_5 \omega \Lambda \\ 
\lambda_6 v \Lambda & \lambda_5 \omega \Lambda & 2\lambda_1 \Lambda^2 
\end{pmatrix}.
\end{equation}
Because of dark parity conservation, the dark CP-even component $\eta_R$ decouples as a physical state with mass
\begin{equation}
m_{\eta_R}^2 = -\lambda_4 v^2 - \frac{1}{2}\lambda_8 \omega^2. \label{etar}
\end{equation}

Given the VEV hierarchy $v \ll \omega, \Lambda$, the matrix $M_S^2$ exhibits a seesaw structure and can be block-diagonalized via the seesaw approximation. Consequently, the CP-even spectrum splits into a light SM-like Higgs boson $h$ and two heavy Higgs bosons $H_{1,2}$ at the TeV scale. Diagonalizing the heavy $2\times 2$ submatrix of $M_S^2$ yields the heavy eigenstates and masses:
\begin{eqnarray}
H_1 &=& c_\xi S_2 - s_\xi S_3, \hs  m^2_{H_1} = \lambda_2 \omega^2 + \lambda_1 \Lambda^2 - \sqrt{ (\lambda_2 \omega^2 - \lambda_1 \Lambda^2 )^2+\lambda_{5}^2 \omega^2\Lambda^2},\label{realh1}\\ 
H_2 &=& s_\xi S_2 + c_\xi S_3, \hs  m^2_{H_2} = \lambda_2 \omega^2 + \lambda_1 \Lambda^2 + \sqrt{ (\lambda_2 \omega^2 - \lambda_1 \Lambda^2 )^2+\lambda_{5}^2 \omega^2\Lambda^2}, \label{realh2} 
\end{eqnarray}
where $c_\xi = \cos \xi$, $s_\xi = \sin \xi$, and the mixing angle $\xi$ is defined by
\begin{equation}
t_{2\xi} = \fr{\lambda_{5}\omega\Lambda}{\lambda_{1} \La^2-\la_2 \omega^2}.
\end{equation}
Integrating out the heavy states via the seesaw formula gives the light SM-like Higgs boson,
\begin{equation}
h \simeq S_1-\al_1 S_2-\al_2 S_3,
\end{equation}
with small mixing parameters
\begin{equation}
\alpha_1 = \frac{2\lambda_1(\lambda_7 + \lambda_8) - \lambda_5\lambda_6}{4\lambda_1\lambda_2 - \lambda_5^2} \frac{v}{\omega}, \quad \quad 
\alpha_2 = \frac{2\lambda_2\lambda_6 - \lambda_5(\lambda_7 + \lambda_8)}{4\lambda_1\lambda_2 - \lambda_5^2} \frac{v}{\Lambda},
\end{equation}
suppressed by $v/\omega$ and $v/\Lambda$, respectively. The SM-like Higgs mass is
\begin{equation}
m_{h}^{ 2} \simeq  \left[ 2(\lambda_3 + \lambda_4) - \frac{2\lambda_1(\lambda_7+\lambda_8)^2 - 2\lambda_5\lambda_6(\lambda_7+\lambda_8) + 2\lambda_2\lambda_6^2}{4\lambda_1\lambda_2 - \lambda_5^2} \right] v^2.
\end{equation}
This light state $h$ is identified with the $125$~GeV Higgs boson discovered at the LHC, whereas $H_1$ and $H_2$ are new heavy scalars at the TeV scale.

Note that Eqs.~\eqref{realh1} and \eqref{realh2} give $H_1$ and $H_2$ at leading order. Including the $\alpha_{1,2}$ mixing terms consistently with $h$, the transformation between the gauge and mass bases becomes
\begin{equation}
\begin{pmatrix} S_1\\
S_2\\
S_3\end{pmatrix}=\begin{pmatrix} 1 & \al_1 & \al_2 \\
-\al_1 & 1 & 0\\
-\al_2 & 0 & 1\end{pmatrix} \begin{pmatrix} 
1 & 0 & 0\\
0 & c_\xi & s_\xi\\
0 & -s_\xi & c_\xi \end{pmatrix}
\begin{pmatrix}
h\\
H_1\\
H_2\end{pmatrix}.
\end{equation}
Thus, the gauge states $S_{2,3}$ acquire small $-\alpha_{1,2}h$ components (and $H_{1,2}$ small $S_1$ components), which contribute to DM phenomenology (see Sec.~\ref{darkmatter}), while they can be neglected elsewhere.

The mass terms for the CP-odd neutral scalars $A_1, A_2, A_3$, and $\eta_I$ read
\begin{equation}
V_{\mathrm{mass}}^{A}
=
\frac{1}{2}
\begin{pmatrix}
A_1 & A_2 & A_3
\end{pmatrix}
M_A^2
\begin{pmatrix}
A_1 \\ A_2 \\ A_3 
\end{pmatrix} + \frac{1}{2}m_{\eta_I}^2 \eta_I^2,
\end{equation}
where imposing the minimization conditions gives $M_A^2 = 0$. In accordance with Goldstone's theorem, $G_Z=A_1$, $G_{Z'}=A_2$, and $G_{Z''}=A_3$ are massless Goldstone bosons eaten by the neutral gauge bosons $Z$, $Z'$, and $Z''$ as their longitudinal components. Meanwhile, dark parity prevents $\eta_I$ from mixing with $A_{1,2,3}$, leaving it as a physical dark pseudoscalar with mass
\begin{equation}
m_{\eta_I}^2 = -\lambda_4 v^2 -\frac{1}{2}\lambda_8 \omega^2. \label{etai}
\end{equation}
From Eqs.~\eqref{etar} and \eqref{etai}, $\eta_R$ and $\eta_I$ are degenerate in mass and combine into a physical neutral complex dark scalar,
\begin{equation}
\eta^0=\fr{\eta_R+i\eta_I}{\sqrt{2}},\hs m^2_{\eta^0}=
-\lambda_4 v^2
-\frac{1}{2}\lambda_8 \omega^2. \label{etari}
\end{equation}

Dark parity similarly separates the charged scalar mass terms into normal and dark sectors. In the normal charged sector, $H^\pm$ decouples at tree level and becomes massless upon applying the minimization conditions ($m_{H^\pm} = 0$), serving as the Goldstone boson $G_W^\pm = H^\pm$ eaten by the SM $W^\pm$ boson. Conversely, the dark charged scalars $\eta^\pm$ and $\phi^\pm$ mix through
\begin{eqnarray}
V^{\mathrm{charged}}_{\mathrm{mass}} \supset \left(\begin{array}{cc}
\eta^+ & \phi^+
\end{array}\right) M^2_{C_{\mathrm{dark}}} \left(\begin{array}{c}
\eta^- \\
\phi^-
\end{array}\right),
\end{eqnarray}
with mass-squared matrix
\begin{eqnarray}
M^2_{C_{\mathrm{dark}}} = \frac{1}{2}\lambda_8 \left(\begin{array}{cc}
-\omega^2 & v\omega \\
v\omega & -v^2
\end{array}\right).\label{md_dark}
\end{eqnarray}
The matrix $M^2_{C_{\mathrm{dark}}}$ has one zero eigenvalue corresponding to the Goldstone boson eaten by the new charged gauge boson $W'^\pm$,
\begin{eqnarray}
G_{W^\prime}^\pm = c_\beta \eta^\pm + s_\beta \phi^\pm,
\end{eqnarray}
and one massive orthogonal eigenstate representing a physical dark charged Higgs boson,
\begin{eqnarray}
H_{\mathrm{dark}}^\pm = -s_\beta \eta^\pm + c_\beta \phi^\pm,
\end{eqnarray}
with mass
\begin{eqnarray}
m^2_{H_{\mathrm{dark}}^\pm} = -\frac{1}{2}\lambda_8(v^2 + \omega^2),
\end{eqnarray}
where $c_\beta = \cos\beta$, $s_\beta = \sin\beta$, and $t_\beta = \omega/v$.

In summary, the scalar spectrum contains seven massive physical states—$h$, $H_{1,2}$, $\eta^{0,0*}$, and $H^{\pm}_{\mathrm{dark}}$ (counting complex conjugates)—where $h$ lies at the weak scale and the remaining six states lie at the $\omega, \Lambda$ scales, along with seven massless Goldstone bosons absorbed by the seven massive gauge bosons. At leading order, the physical scalars are related to the gauge-basis fields by
\begin{equation}
\begin{pmatrix} H_1 \\ H_2 \end{pmatrix} \simeq \begin{pmatrix} c_{\xi} & -s_{\xi} \\ s_{\xi} & c_{\xi} \end{pmatrix} \begin{pmatrix} S_2 \\ S_3 \end{pmatrix},\hs \begin{pmatrix} G_{W^\prime}^\pm \\ H_{\mathrm{dark}}^\pm \end{pmatrix} = \begin{pmatrix} c_\beta & s_\beta \\ -s_\beta & c_\beta \end{pmatrix} \begin{pmatrix} \eta^\pm \\ \phi^\pm \end{pmatrix},
\end{equation}
\begin{equation}
  h \simeq S_1,\hs \eta^{0,0*},\hs G_W^\pm \simeq H^\pm,\hs G_{Z}=A_1,\hs G_{Z'}=A_2,\hs  G_{Z''}=A_3,
\end{equation}
with mixing angles given by $t_{2\xi} = \frac{\lambda_{5}\omega\Lambda}{\lambda_{1} \Lambda^2-\lambda_2 \omega^2}$ and $t_\beta = \frac{\om}{v}$.

\section{Gauge sector\label{gaugesec}}

We now determine the gauge-boson mass spectrum. When the scalar fields acquire VEVs, the gauge bosons obtain masses from the scalar kinetic terms,
\begin{eqnarray}
\mathcal{L}_{\mathrm{kin}} \supset \Tr [(D^\mu \varphi)^\dag (D_\mu \varphi)] + (D^\mu \phi)^\dag (D_\mu \phi) + (D^\mu \chi)^\dag (D_\mu \chi),
\label{gma1}
\end{eqnarray}
where the covariant derivatives are given by
\begin{equation}\label{cov_der}
\begin{aligned}
D_\mu \varphi &= \partial_\mu \varphi + i g_L \frac{\sigma_i}{2} A_{iL \mu} \varphi - i g_H \varphi \frac{\sigma_i}{2} A_{iH \mu} + i \frac{g_M M_\varphi}{\sqrt{1-\delta^2}} \hat{C}_\mu \varphi, \\
D_\mu \phi &= \partial_\mu \phi + i g_H \frac{\sigma_i}{2} A_{iH \mu} \phi + i g_X X_\phi \hat{B}_\mu \phi + i \frac{g_M M_\phi - \delta g_X X_\phi}{\sqrt{1-\delta^2}} \hat{C}_\mu \phi, \\
D_\mu \chi &= \partial_\mu \chi + i \frac{g_M M_\chi}{\sqrt{1-\delta^2}} \hat{C}_\mu \chi.
\end{aligned}
\end{equation}
Here, $T_i = \frac{1}{2}\sigma_i$ ($i=1,2,3$) are expressed in terms of the Pauli matrices $\sigma_i$, $X_{\phi}$ is the $U(1)_X$ charge of $\phi$, and $M_{\varphi, \phi, \chi}$ denote the $U(1)_M$ charges of $\varphi, \phi$, and $\chi$, respectively.

Substituting the VEVs of $\varphi$, $\phi$, and $\chi$ into Eq.~\eqref{gma1} yields the gauge-boson mass Lagrangian:
\begin{eqnarray}
\mathcal{L}_{\mathrm{kin}} 
&\supset& \frac{g^2_L}{8} \left[ A_{3L}^\mu - t_H A_{3H}^\mu + \frac{t_M}{\sqrt{1-\delta^2}} \hat{C}^\mu \right]^2 v^2 \nonumber \\
&& + \frac{g^2_L}{8} \left[ t_H A_{3H}^\mu - t_X \hat{B}^\mu - \frac{t_M - \delta t_X}{\sqrt{1-\delta^2}} \hat{C}^\mu \right]^2 \omega^2 + 2 g_L^2 \frac{t_M^2}{1-\delta^2} \Lambda^2 \hat{C}_\mu \hat{C}^\mu \nonumber \\
&& + 2\left[ \frac{g_L^2 v^2}{8} W_{L\mu}^+ W_L^{\mu-} + \frac{g_H^2(v^2 + \omega^2)}{8} W_{H\mu}^+ W_H^{\mu-} \right], \nonumber \\
&=& \begin{pmatrix} W_{L\mu}^+ & W_{H\mu}^+ \end{pmatrix} M_{W}^2 \begin{pmatrix} W_{L}^{\mu-} \\ W_{H}^{\mu-} \end{pmatrix} + \frac{1}{2} \begin{pmatrix} A_{3L}^\mu & A_{3H}^\mu & \hat{B}^\mu & \hat{C}^\mu \end{pmatrix} M^2_0 \begin{pmatrix} A_{3L\mu} \\ A_{3H\mu} \\ \hat{B}_\mu \\ \hat{C}_\mu \end{pmatrix}, \label{mass}
\end{eqnarray}
where we define $t_H = g_H/g_L$, $t_X = g_X/g_L$, $t_M = g_M/g_L$, and the charged gauge fields
\begin{equation}
W_{L\mu}^{\pm} = \frac{1}{\sqrt{2}} \left(A_{1L \mu} \mp i A_{2L \mu} \right), \qquad W_{H\mu}^{\pm} = \frac{1}{\sqrt{2}} \left(A_{1H \mu} \mp i A_{2H \mu} \right). \label{bxddh1}
\end{equation}
In Eq.~\eqref{mass}, $M_W^2$ and $M_0^2$ denote the mass-squared matrices of the charged and neutral gauge bosons, respectively.

Owing to dark parity conservation, the charged gauge bosons $W_L^\pm$ and $W_H^\pm$ do not mix at tree level, so their mass-squared matrix is diagonal:
\begin{equation}
M_{W}^2 = \frac{g_L^2}{4} \begin{pmatrix}
v^2 & 0 \\
0 & t_H^2 (v^2 + \omega^2)
\end{pmatrix}.
\end{equation}
Thus, $W_{L,H}^\pm$ are already physical mass eigenstates, which we denote by
\begin{equation}
W_{1 \mu}^\pm \equiv W_{L \mu}^\pm, \qquad W_{2 \mu}^\pm \equiv W_{H \mu}^\pm, \label{gaugec2}
\end{equation}
with masses
\begin{equation}
m_{W_1}^2 = \frac{g_L^2}{4} v^2, \qquad m_{W_2}^2 = \frac{g_H^2}{4} (v^2 + \omega^2).
\end{equation}
Because $v \ll \omega, \Lambda$, $W_1^{\pm}$ has a weak-scale mass and is identified with the SM $W^{\pm}$ boson, whereas $W_2^{\pm}$ is a new heavy charged gauge boson at the $\omega$ scale.

Diagonalizing the neutral gauge-boson sector is more involved because all four neutral gauge fields generally mix. Their $4\times 4$ mass-squared matrix is
\begin{equation}
M^2_0 = \frac{g_L^2}{4} \begin{pmatrix}
v^2 & -t_H v^2 & 0 & \frac{t_M v^2}{\sqrt{1-\delta^2}} \\[3mm]
-t_H v^2 & t_H^2(v^2 + \omega^2) & -t_H t_X \omega^2 & m^2_{42} \\[3mm]
0 & -t_H t_X \omega^2 & t_X^2 \omega^2 & m^2_{43} \\[3mm]
\frac{t_M v^2}{\sqrt{1-\delta^2}} & m^2_{42} & m^2_{43} & m^2_{44}
\end{pmatrix},
\end{equation}
with
\begin{eqnarray}
m^2_{42} &=& -\frac{t_H}{\sqrt{1-\delta^2}} \big[ (t_M - \delta t_X)\omega^2 + t_M v^2 \big],\\
m^2_{43} &=& \frac{t_X}{\sqrt{1-\delta^2}} (t_M - \delta t_X)\omega^2, \\
m^2_{44} &=& \frac{(t_M - \delta t_X)^2 \omega^2 + t_M^2(v^2 + 16\Lambda^2)}{1-\delta^2}.
\end{eqnarray}

As guaranteed by unbroken $U(1)_Q$ electromagnetic gauge invariance, $M_0^2$ possesses an exact zero eigenvalue corresponding to the massless photon field,
\begin{equation}
A_{\mu}=\frac{t_H t_X}{\sqrt{t_H^2+t_X^2(1+t_H^2)}}\left(A_{3L \mu}+ \frac{1}{t_H}A_{3H \mu}+\frac{1}{t_X}\hat{B}_\mu \right),
\end{equation}
which is independent of the VEVs. Matching the photon coupling to the electromagnetic coupling $e$ gives
\begin{equation}
\frac{1}{e^2} = \frac{1}{g_L^2} + \frac{1}{g_H^2} + \frac{1}{g_X^2},
\end{equation}
from which the Weinberg angle $\theta_W$ is determined via
\begin{equation}
s_W= \frac{t_H t_X}{\sqrt{t_H^2+t_X^2(1+t_H^2)}},
\end{equation}
where $e = g_L s_W$, $s_W=\sin\theta_W$, $c_W=\cos \theta_W$, and $t_W=\tan\theta_W$~\cite{donglong}. The photon field can thus be written as
\begin{equation}
A_\mu = s_W A_{3L \mu}+c_W \left(\frac{t_W}{t_H}A_{3H \mu}+ \frac{t_W}{t_X} \hat{B}_\mu \right),
\end{equation}
where the combination inside the parentheses couples to the SM hypercharge $Y=T_{3H}+X$.

Orthogonal to $A_\mu$, the SM-like $Z$ boson and two new heavy neutral states $Z'$ and $Z''$ are defined by
\begin{equation}
Z_\mu = c_W A_{3L \mu}-s_W \left(\frac{t_W}{t_H}A_{3H \mu}+ \frac{t_W}{t_X} \hat{B}_\mu \right),
\end{equation}
\begin{equation}
Z'_{ \mu} = \frac{1}{\sqrt{t_H^2 + t_X^2}} \left( t_H A_{3H \mu} - t_X \hat{B}_{\mu} \right), \qquad Z''_{ \mu} = \hat{C}_\mu.
\end{equation}
The basis $\{A_\mu, Z_\mu, Z'_{\mu}, Z''_{\mu}\}$ is related to $\{A_{3L \mu}, A_{3H \mu}, \hat{B}_\mu, \hat{C}_\mu\}$ via the orthogonal transformation
\begin{equation}
(A_{3L \mu}, A_{3H \mu}, \hat{B}_\mu, \hat{C}_\mu)^T = U (A_\mu, Z_\mu, Z'_{\mu}, Z''_{\mu})^T,
\end{equation}
where
\begin{equation}
U = \begin{pmatrix}
s_W & c_W & 0 & 0 \\[3mm]
\dfrac{s_W}{t_H} & -\dfrac{s_W t_W}{t_H} & \dfrac{t_H}{\sqrt{t_H^2+t_X^2}} & 0 \\[4mm]
\dfrac{s_W}{t_X} & -\dfrac{s_W t_W}{t_X} & -\dfrac{t_X}{\sqrt{t_H^2+t_X^2}} & 0 \\[3mm]
0 & 0 & 0 & 1
\end{pmatrix}.
\end{equation}
In this basis, the mass-squared matrix becomes
\begin{equation}
M^{\prime 2}_0 = U^T M^2_0 U = \begin{pmatrix} 
0 & 0 \\
0 & M^{\prime 2}
\end{pmatrix},
\end{equation}
explicitly decoupling the massless photon $A_\mu$. The remaining three states $(Z_\mu, Z'_{\mu}, Z''_{\mu})$ mix through the $3\times 3$ submatrix
\begin{equation}
M^{\prime 2} = \frac{g_L^2}{4} \begin{pmatrix}
m'^2_{11} & m'^2_{12} & m'^2_{13} \\[2mm]
m'^2_{12} & m'^2_{22} & m'^2_{23} \\[2mm]
m'^2_{13} & m'^2_{23} & m'^2_{33}
\end{pmatrix},
\end{equation}
whose elements are
\begin{eqnarray}
m'^2_{11} &=& \frac{v^2}{c_W^2}, \hs
m'^2_{12} = -v^2 t_H^2 \frac{\sqrt{t_H^2 + t_X^2(1+t_H^2)}}{t_H^2+t_X^2}, \\
m'^2_{13} &=& \frac{t_M v^2}{\sqrt{1-\delta^2}} \frac{\sqrt{t_H^2 + t_X^2(1+t_H^2)}}{\sqrt{t_H^2+t_X^2}}, \\
m'^2_{22} &=& \omega^2(t_H^2+t_X^2) + \frac{t_H^4 v^2}{t_H^2+t_X^2}, \\
m'^2_{23} &=& -\frac{(t_H^2+t_X^2)(t_M-\delta t_X)\omega^2 + t_H^2 t_M v^2}{\sqrt{1-\delta^2}\sqrt{t_H^2+t_X^2}}, \\
m'^2_{33} &=& \frac{(t_M - \delta t_X)^2 \omega^2 + t_M^2(v^2 + 16\Lambda^2)}{1-\delta^2}.
\end{eqnarray}

Because $v \ll \omega, \Lambda$, the entries in the first row and column of $M^{\prime 2}$ are much smaller than those in the lower-right $2\times 2$ block. Applying the seesaw approximation separates a light state $Z_{1\mu}$ from two heavy states $\mathcal{Z}^\prime_{\mu}$ and $\mathcal{Z}''_{\mu}$. The light mass eigenvalue is
\begin{equation}
m^2_{Z_{1}} \simeq \frac{g_L^2}{4} \left\{ \frac{v^2}{c_W^2} + \frac{\epsilon_1 t_H^2 v^2}{c_W \sqrt{t_H^2+t_X^2}} - \frac{\epsilon_2 t_M v^2}{c_W \sqrt{1-\delta^2}} \right\},
\end{equation}
with the transformation $(Z_\mu, Z^\prime_{\mu}, Z''_\mu)^T = \mathcal{U} (Z_{1\mu}, \mathcal{Z}^\prime_{\mu}, \mathcal{Z}''_{\mu})^T$ given by
\begin{equation}
\mathcal{U} \simeq \begin{pmatrix}
1 & \epsilon_1 & \epsilon_2 \\
-\epsilon_1 & 1 & 0 \\
-\epsilon_2 & 0 & 1
\end{pmatrix},
\end{equation}
where the small mixing parameters $\epsilon_1$ and $\epsilon_2$ are
\begin{eqnarray}
\epsilon_1 &=& \frac{\sqrt{t_H^2+t_X^2} \, v^2 \left[ t_X (t_M - \delta t_X)(t_M t_X + \delta t_H^2) \omega^2 - 16 t_H^2 t_M^2 \Lambda^2 \right]}{c_W \left\{ 16 t_M^2 \Lambda^2 \big[ (t_H^2+t_X^2)^2 \omega^2 + t_H^4 v^2 \big] + t_X^2 \omega^2 v^2 (t_M t_X + \delta t_H^2)^2 \right\}}\ll 1,\\
\epsilon_2 &=& \frac{(t_H^2+t_X^2) \sqrt{1-\delta^2} \, t_X (t_M t_X + \delta t_H^2) \omega^2 v^2}{c_W \left\{ 16 t_M^2 \Lambda^2 \big[ (t_H^2+t_X^2)^2 \omega^2 + t_H^4 v^2 \big] + t_X^2 \omega^2 v^2 (t_M t_X + \delta t_H^2)^2 \right\}}\ll 1,
\end{eqnarray}
suppressed by $v^2/\omega^2$ and $v^2/\Lambda^2$. The heavy states $(\mathcal{Z}^\prime_{\mu}, \mathcal{Z}''_{\mu})$ mix via the leading-order $2\times 2$ mass-squared matrix
\begin{equation}
\mathcal{M}_{2 \times 2}^2 \simeq \frac{g_L^2}{4} \begin{pmatrix}
m''^2_{11} & m''^2_{12} \\
m''^2_{12} & m''^2_{22}
\end{pmatrix},
\end{equation}
where
\begin{equation}
\begin{aligned}
m''^2_{11} &= \frac{t_H^4 v^2}{t_H^2 + t_X^2} + (t_H^2 + t_X^2) \omega^2, \\[3mm]
m''^2_{12} &= -\frac{1}{\sqrt{1-\delta^2}} \left[ \frac{t_H^2 t_M v^2}{\sqrt{t_H^2 + t_X^2}} + (t_M - \delta t_X) \omega^2 \sqrt{t_H^2 + t_X^2} \right], \\[3mm]
m''^2_{22} &= \frac{(t_M - \delta t_X)^2 \omega^2 + t_M^2(v^2 + 16\Lambda^2)}{1-\delta^2}.
\end{aligned}
\end{equation}

At leading order, $\mathcal{M}_{2 \times 2}^2$ describes two heavy states $\mathcal{Z'}\simeq Z'$ and $\mathcal{Z}''\simeq Z''$, which decouple from each other when $\delta=g_M/g_X$ but generally mix significantly for $\delta\neq g_M/g_X$. Since mixing between $Z_1$ and the heavy states is strongly suppressed ($\epsilon_{1,2}\ll 1$ for $v\ll \omega,\Lambda$), $Z_{1}$ is identified with the SM $Z$ boson with leading-order mass $m^2_{Z_1} \simeq \frac{g_L^2}{4c_W^2}v^2$. Diagonalizing the heavy block yields the physical heavy neutral gauge bosons $Z_2$ and $Z_3$:
\begin{equation}
Z_{2} = c_\epsilon \mathcal{Z}^\prime - s_\epsilon \mathcal{Z}'', \qquad Z_{3} =s_\epsilon \mathcal{Z}^\prime +  c_\epsilon \mathcal{Z}'',
\end{equation}
where the mixing angle $\epsilon$ (distinct from the small mixing parameters $\epsilon_{1,2}$) satisfies
\begin{equation}
\tan(2\epsilon) = -\frac{2 (t_M - \delta t_X) \sqrt{t_H^2 + t_X^2} \sqrt{1 - \delta^2} \omega^2}{\left[ (t_M - \delta t_X)^2 - (t_H^2 + t_X^2)(1 - \delta^2) \right] \omega^2 + 16\Lambda^2 t_M^2}.
\end{equation}
The corresponding mass-squared eigenvalues are
\begin{equation}
m^2_{Z_{2}, Z_{3}} = \frac{g_L^2}{8} \left[ m''^2_{11} + m''^2_{22}  \mp \sqrt{(m''^2_{11} - m''^2_{22})^2 + 4 m''^4_{12}} \right],
\end{equation}
which lie at the $\omega$ and $\Lambda$ scales.

In summary, the canonical gauge states are related to the mass eigenstates by $(A_{3L}, A_{3H}, \hat{B}, \hat{C})^T=V(A, Z_1, Z_2, Z_3)^T$, while the original gauge states are related to the mass eigenstates by $(A_{3L}, A_{3H}, B, C)^T=V'(A, Z_1, Z_2, Z_3)^T$. Here, $V'=U_\delta V$ is non-unitary, whereas $V = U\mathcal{U}U_\epsilon \simeq U U_\epsilon$ is unitary, with
\begin{equation}
U_\delta = \begin{pmatrix}
1 & 0 & 0 & 0 \\
0 & 1 & 0 & 0 \\
0 & 0 & 1 & -\frac{\delta}{\sqrt{1-\delta^2}} \\
0 & 0 & 0 & \frac{1}{\sqrt{1-\delta^2}}
\end{pmatrix},\qquad
U_\epsilon = \begin{pmatrix}
1 & 0 & 0 & 0\\
0 & 1 & 0 & 0\\
0 & 0 & c_\epsilon & s_\epsilon \\
0 & 0 & -s_\epsilon & c_\epsilon 
\end{pmatrix}.
\end{equation}
While the heavy-sector mixing angle $\epsilon$ is generically finite and retained, the light-heavy mixing parameters $\epsilon_{1,2}$ are strongly suppressed.

\section{\label{ewt} $\rho$ and $\epsilon_{1,2}$ constraints}

The deviation of the $\rho$ parameter from the SM prediction arises from mixing between the SM $Z$ boson and the new neutral gauge bosons,
\begin{equation}
\Delta\rho=\rho-1= \frac{m_W^2}{c_W^2 m_{Z_1}^2}-1,
\end{equation}
where the physical masses of the light charged and neutral weak gauge bosons are
\begin{equation}
m_W^2=\frac{g_L^2}{4}v^2,
\end{equation}
and
\begin{equation}
m^2_{Z_{1}} \simeq \frac{g_L^2}{4}  \left(
\frac{v^2}{c_W^2} + \frac{\epsilon_1 t_H^2 v^2}{c_W \sqrt{t_H^2+t_X^2}} - \frac{\epsilon_2 t_M v^2}{c_W \sqrt{1-\delta^2}}
\right).
\end{equation}
Substituting these expressions gives
\begin{equation}
\Delta\rho = \frac{1}{ 1 + c_W \dfrac{t_H^2}{\sqrt{t_H^2+t_X^2}} \epsilon_1 - \dfrac{c_W t_M}{\sqrt{1-\delta^2}} \epsilon_2 }-1.
\end{equation}
Expanding to first order in $\epsilon_{1,2}\ll 1$ yields
\begin{equation}
\Delta\rho \simeq - c_W \frac{t_H^2}{\sqrt{t_H^2+t_X^2}} \epsilon_1 +c_W \frac{ t_M}{\sqrt{1-\delta^2}} \epsilon_2,\label{deltarho}
\end{equation}
which is suppressed by $v^2/\omega^2$ and $v^2/\Lambda^2$. Because $\Delta\rho$ is directly controlled by $\epsilon_1$ and $\epsilon_2$, experimental bounds on $\Delta\rho$ place a lower limit on the symmetry-breaking scales $\omega$ and $\Lambda$.

Mixing between $Z$ and $Z', Z''$ also modifies the precisely measured $Z$-fermion couplings, imposing upper limits $\epsilon_{1,2}\lesssim 10^{-3}$ from $Z$-pole precision measurements~\cite{zpolem}. In addition, we conservatively require the new-physics contribution to satisfy $\Delta \rho \lesssim 2 \times 10^{-4}$, which corresponds to the $1\sigma$ uncertainty of the global-fit value $\rho_0 = 1.00031 \pm 0.00019$~\cite{pdg}, where $\rho_0-1$ measures new-physics contributions. A numerical scan indicates that a hierarchy between the two high scales helps satisfy all precision bounds simultaneously. We therefore adopt the benchmark $\Lambda = 10\omega$, together with $t_H = t_X = 0.775$ and $g_M = 0.0173$. In Fig.~\ref{fig:ewpo_decoupling}, we plot the normalized magnitudes of $|\epsilon_1|$, $|\epsilon_2|$, and $\Delta \rho$ as functions of $\omega$. In accordance with the decoupling theorem, all new-physics contributions decrease rapidly and approach zero as $\omega$ increases, falling safely below their experimental upper bounds (indicated by the horizontal dashed line) for sufficiently large $\omega$.

\begin{figure}[h]
\centering
\includegraphics[width=0.9\textwidth]{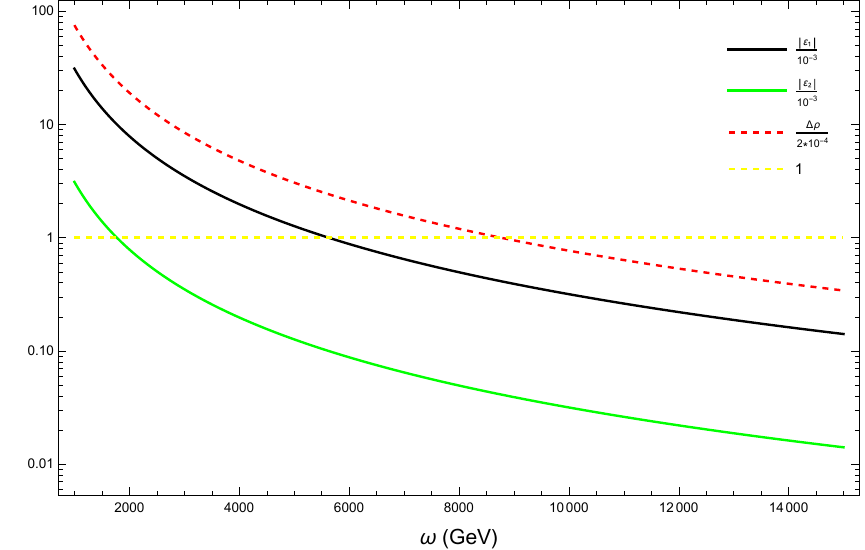}
\caption{Relative magnitudes of the precision observables $|\epsilon_1|$, $|\epsilon_2|$, and $\Delta \rho$ normalized to their respective upper limits ($10^{-3}$, $10^{-3}$, and $2\times 10^{-4}$) as functions of the symmetry-breaking scale $\omega$, for $\delta = 0.1$, $\Lambda = 10\omega$, $t_H = t_X = 0.775$, and $g_M = 0.0173$. The horizontal dashed line indicates the upper bound.}
\label{fig:ewpo_decoupling}
\end{figure}

\begin{figure}[h]
\centering
\includegraphics[width=0.6\textwidth]{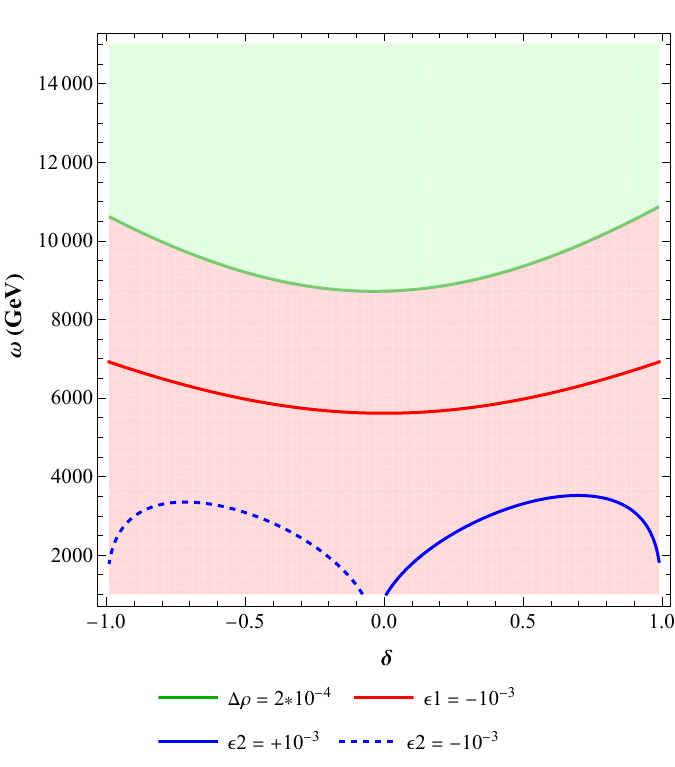}
\caption{Allowed (above) and excluded (below) regions in the $(\delta, \omega)$ parameter space derived from the $\Delta \rho$ and $\epsilon_{1,2}$ constraints. Note that $\epsilon_1$ is always negative, whereas $\epsilon_2$ can take either sign.}
\label{fig:delta_rho_contour}
\end{figure}

To examine the interplay between $\omega$ and the kinetic mixing parameter $\delta$, Fig.~\ref{fig:delta_rho_contour} shows the exclusion contours in the $(\delta, \omega)$ plane. The regions below the curves are excluded by the $\Delta \rho$ and $\epsilon_{1,2}$ bounds, while the regions above remain allowed. As shown in Fig.~\ref{fig:delta_rho_contour}, the lower bound on $\omega$ depends sensitively on $\delta$.

Among the electroweak precision constraints, $\Delta \rho$ sets the strongest lower bound on the new-physics scale. The minimum allowed value is $\omega \approx 8.7$~TeV in the limit of vanishing kinetic mixing ($\delta \approx 0$). As $|\delta|$ increases toward unity, the new-physics contributions grow, pushing the lower bound up to $\omega \approx 11$~TeV. The LHC dilepton searches discussed in Sec.~\ref{colliderb} impose an even stronger bound, $\omega > 11.8$--$15.4$~TeV depending on $\delta$ (see Table~\ref{tab:LHCbounds}).

\section{Fermion Mass}
\label{fermass}

We now examine the fermion mass spectrum. When the scalar fields develop their VEVs,
\begin{equation}
\langle\varphi\rangle =
\frac{1}{\sqrt{2}}
\begin{pmatrix}
0 & 0\\
0 & v
\end{pmatrix},
\qquad
\langle\phi\rangle =
\frac{1}{\sqrt{2}}
\begin{pmatrix}
0\\
\omega
\end{pmatrix},
\qquad
\langle\chi\rangle =
\frac{\Lambda}{\sqrt{2}},
\end{equation}
the Yukawa interactions in Eq.~\eqref{eq:yukawa} generate mass terms for both ordinary and exotic fermions.

The ordinary fermions, including right-handed neutrinos, acquire Dirac masses from the electroweak VEV $v$ of the bidoublet $\varphi$:
\begin{equation}
m_u = \frac{y_u v}{\sqrt{2}},
\qquad
m_d =- \frac{y_d v}{\sqrt{2}},
\qquad
m_e = -\frac{y_e v}{\sqrt{2}},
\qquad
m^D_\nu = \frac{y_\nu v}{\sqrt{2}},
\end{equation}
where $m^D_\nu$ denotes the neutrino Dirac mass (a superscript $^D$ is omitted for the charged fermions, which have purely Dirac masses).

The exotic fermions acquire Dirac masses from the $SU(2)_H$-breaking VEV $\omega$ of the doublet $\phi$:
\begin{equation}
m_U = - \frac{y_U \omega}{\sqrt{2}},
\qquad
m_D = -\frac{y_D \omega}{\sqrt{2}},
\qquad
m_E = - \frac{y_E \omega}{\sqrt{2}},
\qquad
m_N^{D} = -\frac{y_N \omega}{\sqrt{2}},
\end{equation}
where $m_N^D$ denotes the Dirac mass of the neutral exotic fermion $N$.

In addition, the scalar singlet $\chi$ generates a Majorana mass for $N_L$,
\begin{equation}
m_N^{M} = -\frac{y_\chi \Lambda}{\sqrt{2}},
\end{equation}
where the superscript $^M$ indicates a Majorana mass. Consequently, the neutral dark fermion mass matrix in the basis $(N_L, N_R^c)^T$ is
\begin{equation}
\mathcal{M}_N =
\begin{pmatrix}
m_N^{M} & m_N^{D} \\
m_N^{D} & 0
\end{pmatrix}.
\end{equation}
Diagonalizing $\mathcal{M}_N$ yields two physical mass eigenvalues at the $\omega, \Lambda$ scales,
\begin{equation}
m_{N_{1,2}}=\fr 1 2 \left[m^M_N\mp \sqrt{(m^M_N)^2+4(m^D_N)^2}\right],
\end{equation}
with corresponding Majorana mass eigenstates
\begin{equation}
N_1=c_\theta N_L - s_\theta N^c_R,\hs N_2=s_\theta N_L + c_\theta N^c_R,
\end{equation}
where the mixing angle $\theta$ is given by $t_{2\theta}=-\frac{2m^D_N}{m^M_N}$. Each generation contains two Majorana fermions $N_{1,2}$, giving six states across three families. Depending on $\omega$, $\Lambda$, and $y_{N,\chi}$, the lightest eigenstate $N_1$ is stabilized by dark parity and serves as the DM candidate.

On the other hand, a purely Dirac neutrino mass $m^D_\nu=y_\nu v/\sqrt{2}$ with $v=246$~GeV would require an unnaturally tiny Yukawa coupling $y_\nu \sim 10^{-12}$ to match the observed neutrino mass scale $\sim 0.1$~eV~\cite{pdg}. To generate small neutrino masses naturally, we introduce a gauge-singlet sterile chiral fermion $S_L\sim (1,1,1,0,0)$ per generation, which leaves gauge anomaly cancellation unaffected and realizes an inverse seesaw mechanism~\cite{iss1,iss2,iss3,iss4}.

Including $S_L$, the Yukawa Lagrangian admits the additional terms
\begin{equation}
\mathcal{L}_{\mathrm{Yuk}}\supset x_\nu \bar{S}_L\phi I^\nu_R-\fr 1 2 \mu \bar{S}_L S^c_L + \mathrm{H.c.},
\end{equation}
which generate a Dirac mass $M=x_\nu\omega/\sqrt{2}$ coupling $S_L$ and $\nu_R$, together with a Majorana mass $\mu$ for $S_L$. In the basis $(\nu^c_L,\nu_R,S^c_L)^T$, the neutral lepton mass matrix takes the inverse seesaw form
\begin{equation}
\mathcal{M}_\nu=\begin{pmatrix}
0 & m^D & 0 \\
m^D & 0 & M\\
0 & M & \mu 
\end{pmatrix}.
\end{equation}
Since $v \ll \omega$, we naturally have $m^D \ll M$. In the regime $\mu \ll m^D \ll M$, the light active neutrino mass is given by
\begin{equation}
m_\nu\simeq (m^D/M)^2\mu,
\end{equation}
which is doubly suppressed by $v/\omega$, in contrast to the canonical type-I seesaw mechanism.

Reproducing $m_\nu\sim 0.1$~eV is achieved for $M\sim \mathrm{TeV}$ and $\mu\sim \mathrm{keV}$. Mixing between the active neutrino $\nu_L$ and the heavy states $(\nu_R,S_L)$ is suppressed by $v/\omega$, while $(\nu_R,S_L)$ form a pseudo-Dirac pair with mass $\sim M$ at the TeV scale. Furthermore, the smallness of $\mu$ is technically natural in the sense of 't Hooft, as taking $\mu\rightarrow 0$ restores global lepton-number symmetry~\cite{thooft}.

\section{INTERACTION}
\label{sec:interactions}

\subsection{Fermion--gauge boson interaction}
\label{subsec:fermion_gauge}

The interactions between fermions and gauge bosons arise from the fermion kinetic terms,
\begin{equation}
\mathcal{L}_{\text{kin}} \supset \bar{\Psi}i\gamma^\mu D_\mu \Psi,
\label{eq:L_fermion}
\end{equation}
where $\Psi$ runs over all fermion multiplets. Writing the covariant derivative as $D_\mu = \partial_\mu + ig_s G_\mu + ig P_\mu$, with $G_\mu \equiv t_n G_{n\mu}$, $P_\mu \equiv T_{iL} A_{iL\mu} + t_H T_{iH} A_{iH\mu} + t_X X B_\mu + t_M M C_\mu$, and $g \equiv g_L$, Eq.~\eqref{eq:L_fermion} expands to
\begin{equation}
\mathcal{L}_{\text{kin}} \supset \bar{\Psi}i\gamma^\mu \partial_\mu \Psi - g_s \bar{\Psi}\gamma^\mu G_\mu \Psi - g \bar{\Psi}\gamma^\mu P_\mu \Psi,
\label{eq:L_fermion_expanded}
\end{equation}
where the last two terms describe the strong and electroweak/new gauge interactions, respectively.

Since the $SU(3)_C$ generators $t_n$ vanish for leptons and equal $\frac{\lambda_n}{2}$ for both ordinary and exotic quarks ($q = u, d, U, D$), the gluon-fermion interaction takes the standard QCD form:
\begin{equation}
-g_s \bar{\Psi}\gamma^\mu G_\mu \Psi = -g_s \bar{q}_L \gamma^\mu \frac{\lambda_n}{2} q_L G_{n\mu} - g_s \bar{q}_R \gamma^\mu \frac{\lambda_n}{2} q_R G_{n\mu} = -g_s \bar{q} \gamma^\mu \frac{\lambda_n}{2} q G_{n\mu}.
\end{equation}

Decomposing $P_\mu = P^{\mathrm{CC}}_\mu + P^{\mathrm{NC}}_\mu$ into charged-current and neutral-current parts,
\begin{align}
P^{\mathrm{CC}}_\mu &\equiv T_{1L} A_{1L\mu} + T_{2L} A_{2L\mu} + t_H (T_{1H} A_{1H\mu} + T_{2H} A_{2H\mu}),
\label{eq:P_structures1} \\
P^{\mathrm{NC}}_\mu &\equiv T_{3L} A_{3L\mu} + t_H T_{3H} A_{3H\mu} + t_X X B_\mu + t_M M C_\mu,
\label{eq:P_structures}
\end{align}
the gauge interaction term becomes
\begin{equation}
-g \bar{\Psi}\gamma^\mu P_\mu \Psi = -g \bar{\Psi}\gamma^\mu P^{\mathrm{CC}}_\mu \Psi - g \bar{\Psi}\gamma^\mu P^{\mathrm{NC}}_\mu \Psi.
\end{equation}

Transforming $P^{\mathrm{NC}}_\mu$ to the neutral gauge-boson mass basis (neglecting tiny $\mathcal{O}(\epsilon_{1,2})$ corrections), we obtain
\begin{align}
P^{\mathrm{NC}}_\mu &= s_W (T_{3L} + T_{3H} + X) A_\mu + \left[ c_W T_{3L} - s_W t_W (X + T_{3H}) \right] Z_{1\mu} \nonumber \\
&\quad + \left[ \frac{t_H^2 c_\epsilon}{\sqrt{t_H^2 + t_X^2}} T_{3H} - \left( \frac{t_X^2 c_\epsilon}{\sqrt{t_H^2 + t_X^2}} - \frac{\delta t_X s_\epsilon}{\sqrt{1-\delta^2}} \right) X - \frac{t_M s_\epsilon}{\sqrt{1-\delta^2}} M \right] Z_{2\mu} \nonumber \\
&\quad + \left[ \frac{t_H^2 s_\epsilon}{\sqrt{t_H^2 + t_X^2}} T_{3H} - \left( \frac{t_X^2 s_\epsilon}{\sqrt{t_H^2 + t_X^2}} + \frac{\delta t_X c_\epsilon}{\sqrt{1-\delta^2}} \right) X + \frac{t_M c_\epsilon}{\sqrt{1-\delta^2}} M \right] Z_{3\mu}.
\label{eq:P_NC_substituted}
\end{align}
The neutral-current Lagrangian therefore reads
\begin{align}
-g \bar{\Psi}\gamma^\mu P^{\mathrm{NC}}_\mu \Psi &= -g s_W \bar{\Psi}\gamma^\mu (T_{3L} + T_{3H} + X) \Psi A_\mu - g \bar{\Psi}\gamma^\mu \left[ c_W T_{3L} - s_W t_W (X + T_{3H}) \right] \Psi Z_{1\mu} \nonumber \\
&\quad - g \bar{\Psi}\gamma^\mu \left[ \frac{t_H^2 c_\epsilon}{\sqrt{t_H^2 + t_X^2}} T_{3H} - \left( \frac{t_X^2 c_\epsilon}{\sqrt{t_H^2 + t_X^2}} - \frac{\delta t_X s_\epsilon}{\sqrt{1-\delta^2}} \right) X - \frac{t_M s_\epsilon}{\sqrt{1-\delta^2}} M \right] \Psi Z_{2\mu} \nonumber \\
&\quad - g \bar{\Psi}\gamma^\mu \left[ \frac{t_H^2 s_\epsilon}{\sqrt{t_H^2 + t_X^2}} T_{3H} - \left( \frac{t_X^2 s_\epsilon}{\sqrt{t_H^2 + t_X^2}} + \frac{\delta t_X c_\epsilon}{\sqrt{1-\delta^2}} \right) X + \frac{t_M c_\epsilon}{\sqrt{1-\delta^2}} M \right] \Psi Z_{3\mu}.
\label{eq:L_NC_full}
\end{align}

Using $e = g s_W$ and $Q = T_{3L} + T_{3H} + X$, the photon-fermion interaction reduces to the standard electromagnetic form,
\begin{equation}
-g s_W \bar{\Psi}\gamma^\mu (T_{3L} + T_{3H} + X) \Psi A_\mu = -e Q(f) \bar{f}\gamma^\mu f A_\mu,
\end{equation}
where $f$ denotes any fermion.

Similarly, the $Z_1$-fermion interaction takes the canonical SM form:
\begin{align}
-g \bar{\Psi}\gamma^\mu \left[ c_W T_{3L} - s_W t_W (X + T_{3H}) \right] \Psi Z_{1\mu} &= -\frac{g}{c_W} \left\{ \bar{f}_L \gamma^\mu \left[ T_{3L}(f_L) - s_W^2 Q(f_L) \right] f_L \right. \nonumber \\
&\quad \left. + \bar{f}_R \gamma^\mu \left[ -s_W^2 Q(f_R) \right] f_R \right\} Z_{1\mu} \nonumber \\
&= -\frac{g}{2c_W} \bar{f}\gamma^\mu \left[ g_V^{Z_1}(f) - g_A^{Z_1}(f)\gamma_5 \right] f Z_{1\mu},
\label{eq:Z1_canonical}
\end{align}
with vector and axial-vector couplings
\begin{equation}
g_V^{Z_1}(f) \equiv T_{3L}(f_L) - 2s_W^2 Q(f), \qquad g_A^{Z_1}(f) \equiv T_{3L}(f_L),
\end{equation}
which are listed in Table~\ref{tab:Z1couplings}.

The interactions of $Z_2$ and $Z_3$ with fermions can be parameterized in the same manner:
\begin{equation}
-\frac{g}{2c_W} \bar{f}\gamma^\mu \left[ g_V^{Z_2}(f) - g_A^{Z_2}(f)\gamma_5 \right] f Z_{2\mu} - \frac{g}{2c_W} \bar{f}\gamma^\mu \left[ g_V^{Z_3}(f) - g_A^{Z_3}(f)\gamma_5 \right] f Z_{3\mu},
\end{equation}
where
\begin{align}
g_V^{Z_2}(f) &= c_W \left[ \frac{t_H^2 c_\epsilon}{\sqrt{t_H^2 + t_X^2}} (T_{3H}(f_L) + T_{3H}(f_R)) - \left( \frac{t_X^2 c_\epsilon}{\sqrt{t_H^2 + t_X^2}} - \frac{\delta t_X s_\epsilon}{\sqrt{1-\delta^2}} \right) (X(f_L) + X(f_R)) \right. \nonumber \\
&\qquad \left. - \frac{t_M s_\epsilon}{\sqrt{1-\delta^2}} (M(f_L) + M(f_R)) \right], \\
g_A^{Z_2}(f) &= c_W \left[ \frac{t_H^2 c_\epsilon}{\sqrt{t_H^2 + t_X^2}} (T_{3H}(f_L) - T_{3H}(f_R)) - \left( \frac{t_X^2 c_\epsilon}{\sqrt{t_H^2 + t_X^2}} - \frac{\delta t_X s_\epsilon}{\sqrt{1-\delta^2}} \right) (X(f_L) - X(f_R)) \right. \nonumber \\
&\qquad \left. - \frac{t_M s_\epsilon}{\sqrt{1-\delta^2}} (M(f_L) - M(f_R)) \right],
\end{align}
and
\begin{equation}
g_{V,A}^{Z_3}(f) = g_{V,A}^{Z_2}(f) (c_\epsilon \rightarrow s_\epsilon, s_\epsilon \rightarrow -c_\epsilon).
\end{equation}
Notice that the $Z_3$ couplings are obtained directly from those of $Z_2$ under the replacement $(c_\epsilon \rightarrow s_\epsilon, s_\epsilon \rightarrow -c_\epsilon)$. For completeness, we list the couplings of $Z_2$ and $Z_3$ to all fermions in Tables~\ref{tab:Z2couplings} and~\ref{tab:Z3couplings}, respectively.

\begin{table}[h]
\centering
\begin{tabular}{ccc}
\hline\hline
Fermion & $g_V^{Z_1}$ & $g_A^{Z_1}$ \\
\hline

$\nu$
&
$\dfrac{1}{2}$
&
$\dfrac{1}{2}$
\\

$e$
&
$-\dfrac{1}{2}+2s_W^2$
&
$-\dfrac{1}{2}$
\\

$N$
&
$0$
&
$0$
\\

$E$
&
$2s_W^2$
&
$0$
\\

$u$
&
$\dfrac{1}{2}-\dfrac{4}{3}s_W^2$
&
$\dfrac{1}{2}$
\\

$d$
&
$-\dfrac{1}{2}+\dfrac{2}{3}s_W^2$
&
$-\dfrac{1}{2}$
\\

$U$
&
$-\dfrac{4}{3}s_W^2$
&
$0$
\\

$D$
&
$\dfrac{2}{3}s_W^2$
&
$0$
\\

\hline\hline
\end{tabular}
\caption{Vector and axial-vector couplings of $Z_1$ to fermions.}
\label{tab:Z1couplings}
\end{table}

\begin{table}[h]
\centering
\begin{tabular}{ccc}
\hline\hline
Fermion & $g_V^{Z_2}$ & $g_A^{Z_2}$ \\
\hline
$\nu$ & $\fr 1 2 c_W \left[ \frac{t_H^2 + 2t_X^2}{\sqrt{t_H^2 + t_X^2}} c_\epsilon + \frac{t_M - 2\delta t_X}{\sqrt{1-\delta^2}} s_\epsilon \right]$ & $-\fr 1 2 c_W \left[ \frac{t_H^2}{\sqrt{t_H^2 + t_X^2}} c_\epsilon + \frac{t_M}{\sqrt{1-\delta^2}} s_\epsilon \right]$ \\
$e$ & $\fr 1 2 c_W \left[ \frac{2t_X^2 - t_H^2}{\sqrt{t_H^2 + t_X^2}} c_\epsilon - \frac{t_M + 2\delta t_X}{\sqrt{1-\delta^2}} s_\epsilon \right]$ & $\fr 1 2 c_W \left[ \frac{t_H^2}{\sqrt{t_H^2 + t_X^2}} c_\epsilon + \frac{t_M}{\sqrt{1-\delta^2}} s_\epsilon \right]$ \\
$N$ & $\fr 1 2 c_W \left[ \sqrt{t_H^2 + t_X^2} \, c_\epsilon - \frac{3t_M + \delta t_X}{\sqrt{1-\delta^2}} s_\epsilon \right]$ & $-\fr 1 2 c_W \left[ \sqrt{t_H^2 + t_X^2} \, c_\epsilon + \frac{t_M - \delta t_X}{\sqrt{1-\delta^2}} s_\epsilon \right]$ \\
$E$ & $\fr 1 2 c_W \left[ \frac{3t_X^2 - t_H^2}{\sqrt{t_H^2 + t_X^2}} c_\epsilon + \frac{3t_M - 3\delta t_X}{\sqrt{1-\delta^2}} s_\epsilon \right]$ & $\fr 1 2 c_W \left[ \sqrt{t_H^2 + t_X^2} \, c_\epsilon + \frac{t_M - \delta t_X}{\sqrt{1-\delta^2}} s_\epsilon \right]$ \\
$u$ & $\fr 1 2 c_W \left[ \frac{t_H^2 - \frac{2}{3}t_X^2}{\sqrt{t_H^2 + t_X^2}} c_\epsilon + \frac{t_M + \frac{2}{3}\delta t_X}{\sqrt{1-\delta^2}} s_\epsilon \right]$ & $-\fr 1 2 c_W \left[ \frac{t_H^2}{\sqrt{t_H^2 + t_X^2}} c_\epsilon + \frac{t_M}{\sqrt{1-\delta^2}} s_\epsilon \right]$ \\
$d$ & $-\fr 1 2 c_W \left[ \frac{t_H^2 + \frac{2}{3}t_X^2}{\sqrt{t_H^2 + t_X^2}} c_\epsilon + \frac{t_M - \frac{2}{3}\delta t_X}{\sqrt{1-\delta^2}} s_\epsilon \right]$ & $\fr 1 2 c_W \left[ \frac{t_H^2}{\sqrt{t_H^2 + t_X^2}} c_\epsilon + \frac{t_M}{\sqrt{1-\delta^2}} s_\epsilon \right]$ \\
$U$ & $\fr 1 2 c_W \left[ \frac{t_H^2 - \frac{5}{3}t_X^2}{\sqrt{t_H^2 + t_X^2}} c_\epsilon - \frac{3t_M - \frac{5}{3}\delta t_X}{\sqrt{1-\delta^2}} s_\epsilon \right]$ & $ -\fr 1 2 c_W \left[ \sqrt{t_H^2 + t_X^2} \, c_\epsilon + \frac{t_M - \delta t_X}{\sqrt{1-\delta^2}} s_\epsilon \right]$ \\
$D$ & $\fr 1 2 c_W \left[ \frac{\frac{1}{3}t_X^2 - t_H^2}{\sqrt{t_H^2 + t_X^2}} c_\epsilon + \frac{3t_M - \frac{1}{3}\delta t_X}{\sqrt{1-\delta^2}} s_\epsilon \right]$ & $\fr 1 2 c_W \left[ \sqrt{t_H^2 + t_X^2} \, c_\epsilon + \frac{t_M - \delta t_X}{\sqrt{1-\delta^2}} s_\epsilon \right]$ \\
\hline\hline
\end{tabular}
\caption{Vector and axial-vector couplings of $Z_2$ to fermions.}
\label{tab:Z2couplings}
\end{table}

\begin{table}[h]
\centering
\begin{tabular}{ccc}
\hline\hline
Fermion & $g_V^{Z_3}$ & $g_A^{Z_3}$ \\
\hline
$\nu$ & $\fr 1 2 c_W \left[ \frac{t_H^2 + 2t_X^2}{\sqrt{t_H^2 + t_X^2}} s_\epsilon - \frac{t_M - 2\delta t_X}{\sqrt{1-\delta^2}} c_\epsilon \right]$ & $-\fr 1 2 c_W \left[ \frac{t_H^2}{\sqrt{t_H^2 + t_X^2}} s_\epsilon - \frac{t_M}{\sqrt{1-\delta^2}} c_\epsilon \right]$ \\
$e$ & $\fr 1 2 c_W \left[ \frac{2t_X^2 - t_H^2}{\sqrt{t_H^2 + t_X^2}} s_\epsilon + \frac{t_M + 2\delta t_X}{\sqrt{1-\delta^2}} c_\epsilon \right]$ & $\fr 1 2 c_W \left[ \frac{t_H^2}{\sqrt{t_H^2 + t_X^2}} s_\epsilon - \frac{t_M}{\sqrt{1-\delta^2}} c_\epsilon \right]$ \\
$N$ & $\fr 1 2 c_W \left[ \sqrt{t_H^2 + t_X^2} \, s_\epsilon + \frac{3t_M + \delta t_X}{\sqrt{1-\delta^2}} c_\epsilon \right]$ & $-\fr 1 2 c_W \left[ \sqrt{t_H^2 + t_X^2} \, s_\epsilon - \frac{t_M - \delta t_X}{\sqrt{1-\delta^2}} c_\epsilon \right]$ \\
$E$ & $\fr 1 2 c_W \left[ \frac{3t_X^2 - t_H^2}{\sqrt{t_H^2 + t_X^2}} s_\epsilon - \frac{3t_M - 3\delta t_X}{\sqrt{1-\delta^2}} c_\epsilon \right]$ & $\fr 1 2 c_W \left[ \sqrt{t_H^2 + t_X^2} \, s_\epsilon - \frac{t_M - \delta t_X}{\sqrt{1-\delta^2}} c_\epsilon \right]$ \\
$u$ & $\fr 1 2 c_W \left[ \frac{t_H^2 - \frac{2}{3}t_X^2}{\sqrt{t_H^2 + t_X^2}} s_\epsilon - \frac{t_M + \frac{2}{3}\delta t_X}{\sqrt{1-\delta^2}} c_\epsilon \right]$ & $-\fr 1 2 c_W \left[ \frac{t_H^2}{\sqrt{t_H^2 + t_X^2}} s_\epsilon - \frac{t_M}{\sqrt{1-\delta^2}} c_\epsilon \right]$ \\
$d$ & $-\fr 1 2 c_W \left[ \frac{t_H^2 + \frac{2}{3}t_X^2}{\sqrt{t_H^2 + t_X^2}} s_\epsilon - \frac{t_M - \frac{2}{3}\delta t_X}{\sqrt{1-\delta^2}} c_\epsilon \right]$ & $\fr 1 2 c_W \left[ \frac{t_H^2}{\sqrt{t_H^2 + t_X^2}} s_\epsilon - \frac{t_M}{\sqrt{1-\delta^2}} c_\epsilon \right]$ \\
$U$ & $\fr 1 2 c_W \left[ \frac{t_H^2 - \frac{5}{3}t_X^2}{\sqrt{t_H^2 + t_X^2}} s_\epsilon + \frac{3t_M - \frac{5}{3}\delta t_X}{\sqrt{1-\delta^2}} c_\epsilon \right]$ & $-\fr 1 2 c_W \left[ \sqrt{t_H^2 + t_X^2} \, s_\epsilon - \frac{t_M - \delta t_X}{\sqrt{1-\delta^2}} c_\epsilon \right]$ \\
$D$ & $\fr 1 2 c_W \left[ \frac{\frac{1}{3}t_X^2 - t_H^2}{\sqrt{t_H^2 + t_X^2}} s_\epsilon - \frac{3t_M - \frac{1}{3}\delta t_X}{\sqrt{1-\delta^2}} c_\epsilon \right]$ & $\fr 1 2 c_W \left[ \sqrt{t_H^2 + t_X^2} \, s_\epsilon - \frac{t_M - \delta t_X}{\sqrt{1-\delta^2}} c_\epsilon \right]$ \\
\hline\hline
\end{tabular}
\caption{Vector and axial-vector couplings of $Z_3$ to fermions.}
\label{tab:Z3couplings}
\end{table}

\subsection{Scalar--gauge boson interaction}
\label{subsec:scalar_gauge}

The interactions between scalars and gauge bosons originate from the scalar kinetic terms,
\begin{equation}
\mathcal{L}_{\mathrm{kin}}\supset (D^\mu \Phi)^\dagger (D_\mu \Phi),
\end{equation}
where $\Phi$ runs over the scalar multiplets $\varphi, \phi$, and $\chi$. In the unitary gauge, we decompose $\Phi=\langle \Phi \rangle + \Phi'$ as
\begin{eqnarray}
\varphi&=&
\begin{pmatrix}
{0} & 0 \\
0 & \dfrac{v}{\sqrt{2}}
\end{pmatrix}+\begin{pmatrix}
{\eta^0} & 0 \\
-s_\beta H_{dark}^- & \dfrac{h}{\sqrt{2}}
\end{pmatrix}, \\
\phi&=&
\begin{pmatrix}
0 \\
\dfrac{\omega}{\sqrt{2}}
\end{pmatrix}+\begin{pmatrix}
c_\beta H_{dark}^+ \\
\dfrac{c_\xi H_1 +s_\xi H_2}{\sqrt{2}}
\end{pmatrix}, \\ 
\chi &=&\frac{\Lambda}{\sqrt{2}}+
\frac{-s_\xi H_1 + c_\xi H_2}{\sqrt{2}},
\end{eqnarray}
where the first term denotes the VEV $\langle \Phi \rangle$ and the second term $\Phi'$ contains the physical scalar fields. Using $D_\mu =\pa_\mu+igP_\mu = \pa_\mu + ig(P^{\mathrm{CC}}_\mu+P^{\mathrm{NC}}_\mu)$ from Eqs.~\eqref{eq:P_structures1} and \eqref{eq:P_structures} (noting that all scalars are color singlets and hence have no strong interactions), we expand
\begin{eqnarray}
 \mathcal{L}_{\mathrm{kin}}&\supset&(\pa^\mu \Phi')^\dagger (\pa_\mu \Phi') + \left[ig(\pa^\mu \Phi')^\dagger (P_\mu \langle\Phi\rangle)+\mathrm{H.c.}\right]  + g^2\langle \Phi \rangle^\dagger P^\mu P_\mu \langle \Phi \rangle \crn
&&+\left[ig (\pa^\mu \Phi')^\dagger (P_\mu \Phi')+\mathrm{H.c.}\right]+\left[g^2\langle \Phi \rangle^\dagger P^\mu P_\mu \Phi'+\mathrm{H.c.}\right] +g^2\Phi'^\dagger P^\mu P_\mu \Phi'. 
\end{eqnarray}
The first line contains the scalar kinetic terms, gauge-scalar mixing terms, and gauge-boson mass terms, whereas the second line yields all trilinear and quartic scalar-gauge interactions.

The trilinear interactions of one gauge boson with two scalars come from
\begin{equation}
ig(\pa^\mu \Phi')^\dagger (P_\mu \Phi')+\mathrm{H.c.}=ig(\pa^\mu \Phi')^\dagger (P^{\mathrm{CC}}_\mu \Phi')+ig(\pa^\mu \Phi')^\dagger (P^{\mathrm{NC}}_\mu \Phi')+\mathrm{H.c.} 
\end{equation}
Substituting the physical scalar fields into this expression yields the couplings collected in Tables~\ref{bangdd1} and~\ref{bangdd2} of Appendix \ref{appc}, where $A\overleftrightarrow{\pa}B\equiv A(\pa B) - (\pa A)B$.

The trilinear interactions of one scalar with two gauge bosons arise from
\begin{eqnarray}
 g^2\langle \Phi \rangle^\dagger P^\mu P_\mu \Phi'+\mathrm{H.c.}&=& g^2\langle \Phi \rangle^\dagger P^{\mathrm{CC}\mu}P^{\mathrm{CC}}_\mu \Phi'+g^2\langle \Phi \rangle^\dagger (P^{\mathrm{CC}\mu} P^{\mathrm{NC}}_\mu+P^{\mathrm{NC}\mu} P^{\mathrm{CC}}_\mu) \Phi'\crn
&&+g^2\langle \Phi \rangle^\dagger P^{\mathrm{NC}\mu}P^{\mathrm{NC}}_\mu \Phi'+\mathrm{H.c.},
\end{eqnarray}
and the resulting vertices are summarized in Tables~\ref{bangdd3},~\ref{bangdd4}, and~\ref{bangdd5} of Appendix \ref{appc}, respectively.

Finally, the quartic interactions of two scalars with two gauge bosons follow from
\begin{eqnarray}
 g^2\Phi'^\dagger P^\mu P_\mu \Phi' &=& g^2\Phi'^\dagger P^{\mathrm{CC}\mu} P^{\mathrm{CC}}_\mu \Phi' + g^2\Phi'^\dagger (P^{\mathrm{CC}\mu} P^{\mathrm{NC}}_\mu+P^{\mathrm{NC}\mu} P^{\mathrm{CC}}_\mu) \Phi' \crn &+& g^2\Phi'^\dagger P^{\mathrm{NC}\mu} P^{\mathrm{NC}}_\mu \Phi', 
\end{eqnarray}
and are listed in Tables~\ref{bangdd6},~\ref{bangdd7}, and (\ref{bangdd8},~\ref{bangdd9}) of Appendix \ref{appc}, respectively.

\section{\label{colliderb} Collider bounds}

\subsection{LEPII}

LEPII measurements provide stringent bounds on heavy neutral gauge bosons mediating four-fermion processes,
\begin{equation}
e^{+}e^{-}\rightarrow f\bar f,
\end{equation}
where \(f\) denotes any SM fermion~\cite{lepii}. In our model, new-physics contributions arise from the exchange of \(Z_2\) and \(Z_3\). Because the LEPII center-of-mass energy is well below the masses of \(Z_{2,3}\), integrating out these heavy gauge bosons yields the effective four-fermion Lagrangian
\begin{equation}
\mathcal{L}_{\mathrm{eff}}
=
-\frac{g^{2}}{c_W^{2} m_I^{2}}
\left[
\bar e\gamma^\mu
\left(
a_L^{I}(e)P_L+a_R^{I}(e)P_R
\right)e
\right]
\left[
\bar f\gamma_\mu
\left(
a_L^{I}(f)P_L+a_R^{I}(f)P_R
\right)f
\right],
\end{equation}
where $I=Z_2, Z_3$ and the chiral couplings are defined as
\begin{equation}
a_L^{I}(f)=\frac{g_V^{I}(f)+g_A^{I}(f)}{2},
\qquad
a_R^{I}(f)=\frac{g_V^{I}(f)-g_A^{I}(f)}{2}.
\end{equation}

Consider the representative process
\begin{equation}
e^{+}e^{-}\rightarrow \mu^{+}\mu^{-}.
\end{equation}
Since the electron and muon carry identical gauge quantum numbers, their chiral couplings are equal, $a_{L,R}^{I}(\mu)=a_{L,R}^{I}(e)$. From Tables~\ref{tab:Z2couplings} and~\ref{tab:Z3couplings}, the electron chiral couplings are
\begin{equation}
a_L^{Z_2}(e)
=
\fr 1 2 c_W \left[ \frac{t_X^2}{\sqrt{t_H^2 + t_X^2}} c_\epsilon - \frac{\delta t_X}{\sqrt{1-\delta^2}} s_\epsilon \right],
\qquad
a_R^{Z_2}(e)
=
\fr 1 2 c_W \left[ \frac{t_X^2 - t_H^2}{\sqrt{t_H^2 + t_X^2}} c_\epsilon - \frac{t_M + \delta t_X}{\sqrt{1-\delta^2}} s_\epsilon \right],
\end{equation}
and
\begin{equation}
a_L^{Z_3}(e)
=
\fr 1 2 c_W \left[ \frac{t_X^2}{\sqrt{t_H^2 + t_X^2}} s_\epsilon + \frac{\delta t_X}{\sqrt{1-\delta^2}} c_\epsilon \right],
\qquad
a_R^{Z_3}(e)
=
\fr 1 2 c_W \left[ \frac{t_X^2 - t_H^2}{\sqrt{t_H^2 + t_X^2}} s_\epsilon + \frac{t_M + \delta t_X}{\sqrt{1-\delta^2}} c_\epsilon \right].
\end{equation}
The effective Lagrangian then takes the form
\begin{equation}
\mathcal{L}_{\mathrm{eff}}
=
-\frac{g^{2}}{c_W^{2}}
\left(
\frac{|a_L^{Z_2}(e)|^{2}}{m_{Z_2}^{2}}
+
\frac{|a_L^{Z_3}(e)|^{2}}{m_{Z_3}^{2}}
\right)
(\bar e\gamma^\mu P_L e)
(\bar\mu\gamma_\mu P_L\mu)
+(LR)+(RL)+(RR),
\end{equation}
where the remaining terms correspond to the $(LR)$, $(RL)$, and $(RR)$ chiral structures.

LEPII searches for contact interactions constrain the new-physics scale to the multi-TeV regime. Following standard analyses, we impose the representative bound~\cite{lepiib}
\begin{equation}
\frac{g^{2}}{c_W^{2}}
\left(
\frac{|a_L^{Z_2}(e)|^{2}}{m_{Z_2}^{2}}
+
\frac{|a_L^{Z_3}(e)|^{2}}{m_{Z_3}^{2}}
\right)
<
\frac{1}{(6~\mathrm{TeV})^{2}}.
\label{eq:LEPII_bound}
\end{equation}
Using $\Lambda=10\omega$ and the benchmark couplings adopted in Sec.~\ref{ewt}, Eq.~\eqref{eq:LEPII_bound} translates into a $\delta$-dependent lower bound on $\omega$, as shown in Fig.~\ref{fig03}.

\begin{figure}[h]
\centering
\includegraphics[width=0.6\textwidth]{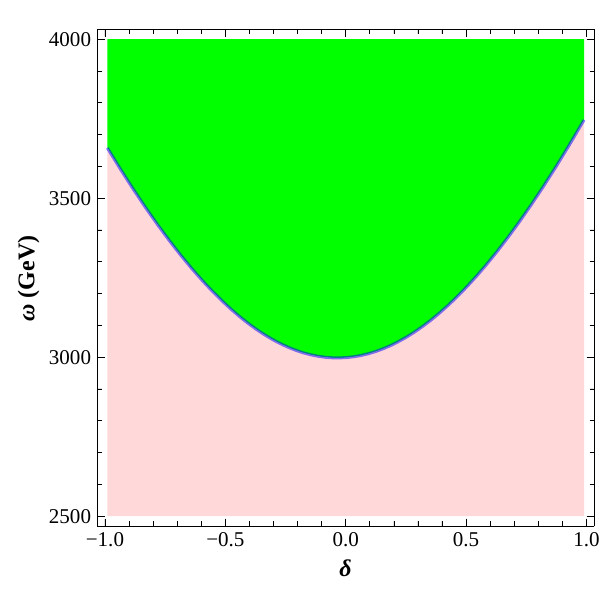}
\caption[]{\label{fig03}LEPII lower bound on the symmetry-breaking scale $\omega$ as a function of the kinetic mixing parameter $\delta$.}
\end{figure}

Because the left-hand side of Eq.~\eqref{eq:LEPII_bound} is summed over both heavy eigenstates, it equals $g^2 q^T (\mathcal{M}_{2 \times 2}^2)^{-1} q$, where $q=\big(t_X^2/(2\sqrt{t_H^2+t_X^2}),\ \delta t_X/(2\sqrt{1-\delta^2})\big)$ contains the couplings of $e_L$ to $(\mathcal{Z}',\mathcal{Z}'')$. It is therefore independent of the mixing angle $\epsilon$, and to leading order in $v^2/\omega^2$ it takes the simple form
\begin{equation}
\frac{g^2}{c_W^2}\sum_{I=Z_2,Z_3}\frac{|a_L^{I}(e)|^2}{m_{I}^2}\simeq\frac{t_X^4}{(t_H^2+t_X^2)^2}\,\frac{1}{\omega^2}+\frac{t_X^2\,(t_M t_X+\delta\, t_H^2)^2}{16\,t_M^2\,(t_H^2+t_X^2)^2}\,\frac{1}{\Lambda^2}.
\label{eq:LEPII_analytic}
\end{equation}
The first term is set by the scale $\omega$ and does not depend on $\delta$, whereas the second term is set by $\Lambda$ and vanishes at $\delta=-t_M t_X/t_H^2$. For the benchmark values, the bound is therefore weakest at $\delta\simeq -0.03$, where $\omega>6~\mathrm{TeV}\times t_X^2/(t_H^2+t_X^2)\simeq 3.0$~TeV. It strengthens smoothly with $|\delta|$, reaching $\omega>3.17$ ($3.22$)~TeV for $\delta=-0.5$ ($+0.5$) and $\omega>3.55$ ($3.63$)~TeV for $\delta=-0.9$ ($+0.9$). The mild asymmetry between positive and negative $\delta$ arises from the interference term $2\delta\, t_M t_X t_H^2$ in the numerator of the second term. For $\Lambda\gg\omega$ the second term decouples and the bound becomes independent of $\delta$, $\omega>6~\mathrm{TeV}\times t_X^2/(t_H^2+t_X^2)$. Over the whole range of $\delta$, the LEPII bound is weaker than the $\Delta\rho$ bound of Sec.~\ref{ewt}, $\omega\gtrsim 8.7$--$11$~TeV, so it does not further constrain the benchmark.

\subsection{LHC}

At the LHC, the heavy neutral gauge bosons $Z_{2,3}$ can be resonantly produced and decay into dilepton ($ee^c$, $\mu\mu^c$) or dijet ($qq^c$) final states. In the narrow-width approximation, the production cross section is given by
\begin{equation}
\sigma(pp\to Z'\to ff^c)=\sum_q \fr{dL_{qq^c}}{dm^2_{Z'}}\hat{\sigma}(qq^c\to Z')\mathrm{Br}(Z'\to ff^c),
\end{equation}
where $Z'\equiv (Z_2,Z_3)$, $q=u,d,s,c,b$, $f=e,\mu,u,d$, and $dL_{qq^c}/dm^2_{Z'}$ denotes the parton luminosity, which we evaluate with the PDF4LHC21 parton distributions~\cite{lume} through LHAPDF~\cite{lhapdf} at the scale $\mu=m_{Z'}$. The partonic cross section, averaged over the spins and colors of the incoming quarks, and the partial decay widths are
\begin{eqnarray}
 && \hat{\sigma}(qq^c\to Z')=\fr{\pi g^2}{12c^2_W}[(g^{Z'}_V(q))^2+(g^{Z'}_A(q))^2],\\
&&\Ga(Z'\to f'f'^c)=\fr{g^2 m_{Z'}}{48\pi c^2_W}N_C(f')[(g^{Z'}_V(f'))^2+(g^{Z'}_A(f'))^2],
\end{eqnarray}
where $N_C(f')=3$ ($1$) for quarks (leptons), and the couplings $g^{Z'}_{V,A}$ are listed in Tables~\ref{tab:Z2couplings} and~\ref{tab:Z3couplings}. The branching ratio $\mathrm{Br}(Z'\to ff^c)=\Ga(Z'\to ff^c)/\Ga_{Z'}$ is computed with the total width $\Ga_{Z'}$ obtained by summing $f'$ over the three generations of SM quarks and leptons and adding the channels $Z'\to W^+W^-,\,Zh$ induced by $Z$-$Z'$ mixing, which contribute about $3\%$ of $\Ga_{Z'}$. Decays into the new fermions and dark scalars are assumed to be kinematically closed. We include the next-to-leading-order QCD correction to the Drell-Yan-type production~\cite{aem}, which enhances the cross section by $25$--$40\%$ for $m_{Z'}=2$--$5$~TeV. As a check, the same procedure applied to the sequential standard model gives $m_{Z'_{\mathrm{SSM}}}>5.0$~TeV, in good agreement with the bound of $5.1$~TeV obtained by ATLAS~\cite{atlas}.

The two heavy states are nearly degenerate for $\Lambda=10\omega$: at $\delta=0$, $m_{Z_2}\simeq 0.345\,\omega$ and $m_{Z_3}\simeq 0.359\,\omega$, so $Z_3$ does not decouple. Their couplings to SM fermions are, however, very different. Because the right-handed SM fermions are $SU(2)_H$ doublets, $\mathcal{Z}'$ couples to them with gauge strength $g_H$ and $g_X$, whereas $\mathcal{Z}''$ couples to them only through $g_M$ ($t_M\simeq 0.027$) and through the kinetic mixing $\delta$. At $\delta=0$, $Z_2$ is $89\%$ $\mathcal{Z}''$, with $\Ga_{Z_2}/m_{Z_2}\simeq 0.1\%$, while $Z_3$ is $89\%$ $\mathcal{Z}'$, with $\Ga_{Z_3}/m_{Z_3}\simeq 1.1\%$. Consequently, for a given $\omega$ the dilepton rate of $Z_3$ exceeds that of $Z_2$ by a factor of $6$--$7$, and $Z_3$ governs the LHC limit. As $|\delta|$ increases, the $\mathcal{Z}'$ component moves into the lighter state $Z_2$, while $Z_3$ becomes heavier, so that $Z_2$ dominates for $|\delta|\gtrsim 0.2$. We therefore include both states.

In Fig.~\ref{fig:Z2}, we compare the predicted fiducial dilepton cross sections of $Z_2$ and $Z_3$ for $\delta=0$ with the observed ATLAS upper limits on the fiducial cross section times branching ratio to a single lepton flavor, obtained with $139~\mathrm{fb}^{-1}$ at $\sqrt{s}=13$~TeV~\cite{atlas}, for the relative widths $\Ga/m=0$ and $1.2\%$, which match the widths of $Z_2$ and $Z_3$. The fiducial region ($|\eta_\ell|<2.5$, $p_T^\ell>30$~GeV, and $m_{\ell\ell}>m_{Z'}-2\Ga_{Z'}$) contains $85$--$89\%$ of the signal for $m_{Z'}=2$--$6$~TeV. The $Z_3$ resonance requires $m_{Z_3}>4.5$~TeV, i.e., $\omega>12.6$~TeV, whereas $Z_2$ alone would give $\omega>9.8$~TeV. Treating the two resonances separately is conservative; adding their rates, as appropriate when the two peaks are not resolved, strengthens the bound to $\omega>12.9$~TeV. The lower bounds for other values of $\delta$ are listed in Table~\ref{tab:LHCbounds}; they lie between $11.8$ and $15.4$~TeV for $|\delta|\le 0.95$. These limits are stronger than the $\Delta\rho$ bound of Sec.~\ref{ewt} for every $\delta$. In particular, $\omega=8.7$~TeV, the lowest value allowed by $\Delta\rho$ at $\delta=0$, is excluded, since its $Z_3$ signal exceeds the observed limit by a factor of about $20$. Additional decay channels into the new fermions or dark scalars would reduce $\mathrm{Br}(Z'\to\ell\ell)$; even a reduction by a factor of two would lower the bound at $\delta=0$ only to $\omega>11.1$~TeV. Dijet searches are less restrictive and are therefore not shown.

\begin{figure}[h]
\centering
\includegraphics[width=0.6\textwidth]{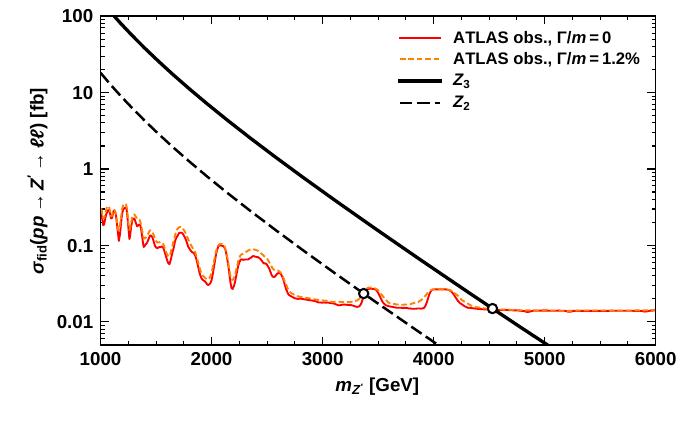}
\caption[]{\label{fig:Z2} Fiducial dilepton cross sections $\sigma_{\mathrm{fid}}(pp\to Z'\to\ell\ell)$ for a single lepton flavor of $Z_3$ (solid) and $Z_2$ (dashed) at the $\sqrt{s}=13$~TeV LHC as functions of their masses, for $\delta=0$, $\Lambda=10\omega$, and the benchmark couplings of Sec.~\ref{ewt}, including next-to-leading-order QCD corrections. They are compared with the observed ATLAS upper limits for relative widths $\Ga/m=0$ and $1.2\%$~\cite{atlas}. Open circles mark the resulting lower bounds on $m_{Z_3}$ and $m_{Z_2}$.}
\end{figure}

\begin{table}[h]
\centering
\begin{tabular}{lccccccccc}
\hline\hline
$\delta$ & $-0.9$ & $-0.6$ & $-0.3$ & $-0.1$ & $0$ & $0.1$ & $0.3$ & $0.6$ & $0.9$ \\
\hline
$\omega_{\min}^{\mathrm{LHC}}$ [TeV] & $15.2$ & $13.3$ & $12.4$ & $12.0$ & $12.6$ & $12.4$ & $12.1$ & $13.2$ & $15.0$ \\
Dominant state & $Z_2$ & $Z_2$ & $Z_2$ & $Z_3$ & $Z_3$ & $Z_3$ & $Z_2$ & $Z_2$ & $Z_2$ \\
$\omega_{\min}^{\Delta\rho}$ [TeV] & $10.3$ & $9.4$ & $8.9$ & $8.7$ & $8.7$ & $8.7$ & $9.0$ & $9.6$ & $10.5$ \\
$\omega_{\mathrm{reach}}^{\mathrm{HL\text{-}LHC}}$ [TeV] & $20.5$--$21.3$ & $19.1$--$19.9$ & $17.6$--$18.3$ & $16.4$--$17.1$ & $16.9$--$17.6$ & $16.7$--$17.3$ & $17.4$--$18.1$ & $18.9$--$19.6$ & $20.1$--$20.9$ \\
\hline\hline
\end{tabular}
\caption{\label{tab:LHCbounds} Lower bounds on $\omega$ from the ATLAS dilepton search~\cite{atlas} for representative values of the kinetic mixing parameter, together with the resonance that sets each bound. The $\Delta\rho$ bounds of Sec.~\ref{ewt} are shown for comparison. The last row gives the range of the projected HL-LHC reach discussed in Sec.~\ref{sec:prospects}.}
\end{table}

\subsection{Collider constraints on the exotic charged fermions~\label{sec:collider}}

The residual $Z_2$ dark parity, $P_{D}=(-1)^{D}$ with $D=T_{3H}+M$, renders the dark fermions $E$, $U$, $D$, and $N_{1,2}$ odd, forbidding any mixing with SM fermions and eliminating standard decays into $W$, $Z$, or $h$ plus a SM fermion. From the Yukawa Lagrangian, the dominant decays are $E\to\nu H^-_{\rm dark}$, $U\to d\,H^+_{\rm dark}$, and $D\to u\,H^-_{\rm dark}$, with couplings $\propto c_\beta y_{E,U,D}=-\sqrt2\,c_\beta m_{E,U,D}/\omega$, followed by $H^\pm_{\rm dark}\to\ell^\pm N_i$ via $c_\beta y_N$. These couplings carry the suppression $c_\beta\simeq v/\omega$. Through the $\eta$ components ($s_\beta\simeq 1$), the SM Yukawa couplings induce competing decays, $U\to u\,\eta^0,\, d\,H^+_{\rm dark}$ via $y_d$, $D\to d\,\eta^0,\, u\,H^-_{\rm dark}$ via $y_u$, and $E\to e\,\eta^0,\, \nu\,H^-_{\rm dark}$ via $y_\nu$, which are negligible for small Yukawa couplings but dominate for the third-generation quarks, e.g., $D_3\to t\,H^-_{\rm dark},\, b\,\eta^0$ via $y_t\simeq 1$. Decays into $W_2$ are kinematically open only when $m_{W_2}<m_{E,U,D}$. Assuming $N_1$ is the lightest odd particle and escapes detection, pair production yields the collider signatures $pp\to E^+E^-\to\nu\bar\nu\,\ell^+\ell^-+\slashed{E}_T$ and $pp\to Q\bar Q\to 2\,\text{jets}+\ell^+\ell^-+\slashed{E}_T$ ($Q=U,D$). These topologies resemble slepton and squark cascades rather than those targeted by conventional vector-like lepton or quark searches.

The exotic charged lepton $E$ is pair-produced via $q\bar q\to\gamma^*/Z\,(/Z')\to E^+E^-$. Since $E_L$ and $E_R$ are $SU(2)_L$ singlets with hypercharge $Y=-1$, $E$ couples to $\gamma$ and $Z$ like a right-handed slepton (with purely vectorial $Z$ coupling $\tan\theta_W$), and its pair-production cross section exceeds that of a complex scalar of the same mass by the factor $2(3-\beta^2)/\beta^2\geq 4$, where $\beta$ is the velocity of $E$ in the partonic center-of-mass frame. LEP excludes heavy charged leptons below $100.8$~GeV for $L^\pm\to\nu W$ and $101.9$~GeV for mass splittings above $15$~GeV~\cite{PDG}, charged sleptons below $99.4$~GeV (selectron), $96.4$~GeV (smuon), and $87.1$~GeV (stau) for a $40$~GeV neutralino~\cite{LEPSUSY}, and charged Higgs bosons below $80$~GeV~\cite{LEPHpm}; we therefore require $m_E\gtrsim 100$~GeV and $m_{H^\pm_{\rm dark}}\gtrsim 80\text{--}100$~GeV. At the LHC, the ATLAS vector-like lepton search excludes singlets below $320$~GeV (electron-coupled) and $400$~GeV (muon-coupled)~\cite{ATLASVLL}, but assumes decays via mixing with SM leptons and thus does not apply here. Instead, direct slepton searches in the same final state provide the relevant limits: CMS excludes right-handed (left-handed) selectrons and smuons up to about $290$ ($400$)~GeV for a massless LSP~\cite{CMSslep}, ATLAS excludes three-generation degenerate sleptons up to $700$~GeV~\cite{ATLASslep}, and in the compressed regime ($\Delta m=2\text{--}100$~GeV) the reach is $300$~GeV (selectron) and $350$~GeV (smuon)~\cite{ATLAScompressed}. Accounting for the larger fermionic cross section of $E$ partially offset by the extra neutrinos and softer lepton acceptance in the cascade $E\to\nu H^\pm_{\rm dark}\to\nu\ell N_1$, we estimate $m_E\gtrsim 500\text{--}800$~GeV for a light $N_1$ and $\sim 300$~GeV in the compressed limit (with a dedicated recast needed for precise limits). If $E$ or $H^\pm_{\rm dark}$ were stable or long-lived, heavy stable charged particle searches would apply: CMS excludes charge-$1e$ $\tau'$ fermions below $1.14$~TeV and Drell-Yan staus below $0.69$~TeV~\cite{CMSHSCP}. Because the $SU(2)_L$-singlet $E$ has a smaller cross section than a weak-doublet $\tau'$, the stau bound provides the more conservative reference. Cosmological considerations also favor a neutral lightest odd particle, so we take $m_{N_1}<m_{H^\pm_{\rm dark}}<m_E$.

The exotic quarks are pair-produced via QCD, $gg,\,q\bar q\to Q\bar Q$, with a cross section depending solely on $m_Q$ that exceeds that of a scalar squark of equal mass by roughly an order of magnitude at TeV masses (subject to verification against NNLO+NNLL predictions). The cascade $Q\to q\,H^\pm_{\rm dark}\to q\,\ell N_1$ produces jets, leptons, and missing transverse energy, closely resembling squark pair production: ATLAS excludes eight-fold degenerate first- and second-generation squarks below $1.85$~TeV and gluinos below $2.30$~TeV for a massless neutralino~\cite{ATLASsq}. Although single-flavor limits are weaker, the larger fermionic production cross section partly compensates. The closest vector-like quark search, $Q\to Wq$ with $\mathcal B=1$, excludes masses below $1.53$~TeV~\cite{ATLASVLQ}, though it relies on $Z_2$-forbidden mixing and serves only as an order-of-magnitude benchmark. If $U$ or $D$ were long-lived, they would hadronize into heavy charged $R$-hadrons, which are excluded below $1.47$~TeV (top-squark $R$-hadrons) and $2.08$~TeV (gluino $R$-hadrons)~\cite{CMSHSCP}. Overall, we expect $m_{U,D}\gtrsim 1.5\text{--}2$~TeV for a light $N_1$ and an uncompressed spectrum.

These mass bounds directly constrain the underlying model parameters. Since $m_{E,U,D}=-y_{E,U,D}\,\omega/\sqrt2$, perturbativity ($|y|\lesssim \sqrt{4\pi}$) implies $\omega\gtrsim 0.4\,m_{E,U,D}$, so $m_Q\simeq 1.8$~TeV requires $\omega\gtrsim 0.7$~TeV, which also sets the mass scale of $W'$ and $Z'$. The collider limits depend primarily on $m_{E,U,D}$ and the mass hierarchy $m_{N_1}<m_{H^\pm_{\rm dark}}<m_E$: a small splitting $m_{H^\pm_{\rm dark}}-m_{N_1}$ produces soft leptons, relaxing the bounds toward the compressed-slepton reach. Finally, because the same $Z_2$ symmetry forbids any $\bar\nu N_1$ mass term and stabilizes $N_1$, collider searches probe the relevant parameter space, namely $y_N$, $m_N^{D,M}$, and the dark scalar masses. Separately, the inverse seesaw implies collider signals of the heavy pseudo-Dirac neutrinos formed by $\nu_R$ and $S_L$, which decay as $\nu_R\to e^-W^+,\ \nu_L Z,\ \nu_L h$ through their mixing with $\nu_L$, where the weak and Higgs bosons subsequently decay to jets and leptons.

\section{\label{darkmatter} Dark matter}

\subsection{Candidate, spectrum, and interactions}

The model predicts a dark sector comprising $N$, $E$, $U$, $D$, $\eta^0$, $H^-_{\mathrm{dark}}$ ($\sim \eta^-$), $G_{W_2}$ ($\sim \phi^\pm$), and $W_2$ (identical to $W'$ or $W_H$), all of which are odd under dark parity $P_D$. After $G_{W_2}$ is absorbed by $W_2$, the physical dark states $N$, $E$, $U$, $D$, $\eta^0$, $H^-_{\mathrm{dark}}$, and $W_2$ all reside at the $\omega, \Lambda$ scales. A viable DM candidate must be electrically and color neutral, leaving only $N$ or $\eta^0$. However, $\eta^0$ couples to the SM $Z$ boson at tree level, inducing a spin-independent direct-detection cross section well above experimental limits~\cite{msplt}. Consequently, $N$ is the sole viable DM candidate. Across the three generations of dark neutral fermions, we assume the lightest generation mixes between $N_L$ and $N_R$ to form the Majorana mass eigenstates $N_{1,2}$, with $N_1$ being the lightest dark-sector particle, stabilized by dark parity.

Throughout this section we fix $\theta=\pi/3$, so that $m_{N_2}=3m_{N_1}$, $y_N=\sqrt{6}\,m_{N_1}/\om$, and $y_\chi=2\sqrt{2}\,m_{N_1}/\La$; all couplings of $N_1$ are then determined by its mass and the symmetry-breaking scales. This choice also fixes the role of coannihilation. In general, $m_{N_2}/m_{N_1}=t^2_\theta$ for $\pi/4<\theta<\pi/2$, and a dark partner $X$ affects the relic abundance only if its relative mass splitting $\Delta_X\equiv(m_X-m_{N_1})/m_{N_1}$ is comparable to $1/x_F\simeq 0.04$, i.e., $\Delta_X\lesssim 0.1$~\cite{griest}. For $N_2$ this requires $t^2_\theta\lesssim 1.1$, i.e., $\theta$ within about $1.4^\circ$ of $\pi/4$, where $N_{1,2}$ become a pseudo-Dirac pair; for $\theta=\pi/3$, $\Delta_{N_2}=2$ and $N_2$ plays no role. Among the dark bosons, $W_2$ is the lightest for the parameters used below, with $m_{W_2}=\frac12 g_H\sqrt{v^2+\om^2}\simeq 0.25\,\om$, and $W_2$ coannihilation would require $m_{N_1}\gtrsim 0.9\,m_{W_2}$. The viable regions found below satisfy $m_{N_1}\leq 0.71\,m_{W_2}$, so coannihilation can be neglected throughout. Finally, $N_1$ is stable only if $m_{N_1}<m_{W_2}$ (assuming $E$, $U$, and $D$ are heavier than $W_2$), which bounds the DM mass from above.

\begin{figure}[t]
\bc
\includegraphics[width=0.9\textwidth]{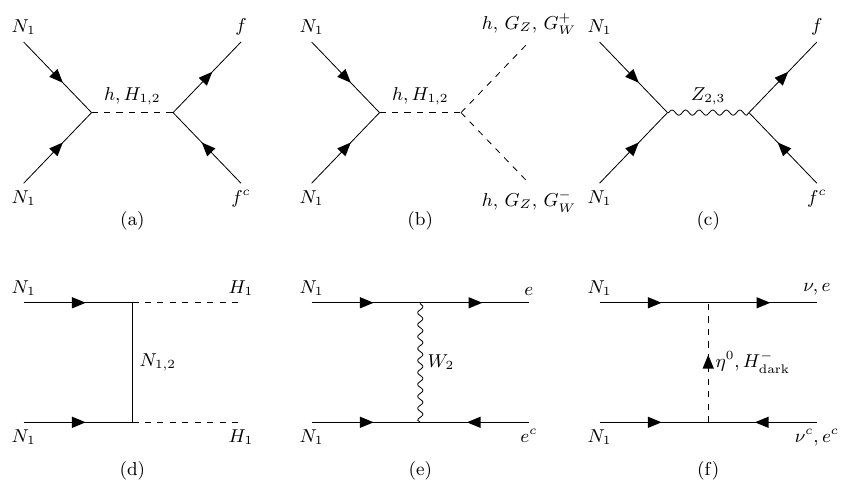}
\caption[]{\label{fig05} Annihilation channels of DM $N_1$: $s$-channel exchange of the CP-even scalars into fermion pairs (a) and into $hh$, $ZZ$, and $W^+W^-$, represented by the Goldstone bosons $G_{Z}$ and $G^\pm_{W}$ (b); $s$-channel exchange of $Z_{2,3}$ (c), which also yields $W^+W^-$ and $Zh$; $t$-channel exchange of $N_{1,2}$ into $H_1H_1$ (d); and $t$-channel exchange of $W_2$ (e) and of $\eta^0$, $H^-_{\mathrm{dark}}$ (f) into lepton pairs. The $u$-channel diagrams of (d)--(f) are not shown.}
\ec
\end{figure}

\begin{figure}[tb]
\bc
\includegraphics[width=0.45\textwidth]{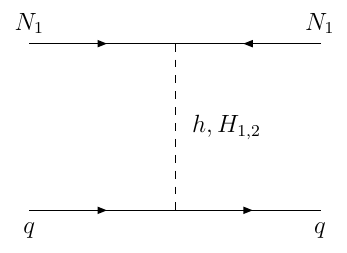}
\caption[]{\label{fig06} Tree-level scattering of DM $N_1$ off quarks inside nucleons.}
\ec
\end{figure}

Because $N_1$ is a Majorana fermion, its annihilation is velocity suppressed: through the CP-even scalars $h$ and $H_{1,2}$ it proceeds only in the $p$-wave, whereas through $Z_{2,3}$ the $s$-wave amplitude is helicity suppressed. Since all mediators lie at the $\omega,\Lambda$ scales, the observed relic density requires resonant enhancement, which occurs for $m_{N_1}$ close to $\frac12 m_{H_{1,2}}$ or $\frac12 m_{Z_{2,3}}$. We therefore include all channels shown in Fig.~\ref{fig05}: $s$-channel exchange of $h$, $H_{1,2}$, and $Z_{2,3}$, and $t$- and $u$-channel exchanges of $N_{1,2}$, $W_2$, $\eta^0$, and $H^-_{\mathrm{dark}}$. In direct-detection experiments, $N_1$ scatters off quarks via $t$-channel exchange of $(h, H_{1,2})$, as shown in Fig.~\ref{fig06}; the $Z_{2,3}$ exchange gives only spin-dependent or velocity-suppressed scattering. The relevant interaction terms are
\begin{eqnarray}
 \mathcal{L} &\supset& -\fr{1}{2\sqrt{2}} \left[ (y_\chi c^2_\theta \al_2 -y_Ns_{2\theta}\al_1)h  + (y_N s_{2\theta}c_\xi+y_\chi c^2_\theta s_\xi) H_1 + (y_N s_{2\theta}s_\xi-y_\chi c^2_\theta c_\xi)H_2\right] N^2_1+\mathrm{H.c.}\crn
&&-\fr{m_f}{v}\left[h+(\al_1 c_\xi -\al_2 s_\xi)H_1+(\al_1 s_\xi +\al_2 c_\xi)H_2\right]\bar{f}f\crn
&&-\fr 1 2 \left[(\la_{78}c_\xi \om -\la_6 s_\xi \La )H_1+ (\la_{78}s_\xi \om +\la_6 c_\xi \La) H_2\right]\left(h^2+G_Z^2+2G^+_WG^-_W\right)\crn
&&-\sum_{a=2,3}\Big\{g\,Q_{Z_a}(N_1)\,\bar{N}_1\gamma^\mu N_1+\fr{g}{2c_W}\,\bar{f}\gamma^\mu\left[g^{Z_a}_V(f)-g^{Z_a}_A(f)\gamma_5\right]f\crn
&&\hspace*{1.3cm}+\,g\,Q_{Z_a}(\Phi)\left[i\left(G^-_W\partial^\mu G^+_W-G^+_W\partial^\mu G^-_W\right)+G_Z\,\partial^\mu h-h\,\partial^\mu G_Z\right]\Big\}Z_{a\mu}\crn
&&+\fr{g_H s_\theta}{\sqrt{2}}\left(\bar{N}^c_1\gamma^\mu e_R W^+_{2\mu}+\mathrm{H.c.}\right),\label{dmlag}
\end{eqnarray}
where $f$ is an ordinary SM fermion, $N_1$ is written in left-handed Majorana notation, $\la_{78}\equiv \la_7+\la_8$, $N^2_1\equiv \bar{N}^c_1 N_1$, and $G_Z\equiv A_1$ and $G^\pm_W\equiv H^\pm$ are the Goldstone bosons eaten by $Z$ and $W^\pm$. Note that the couplings of $H_2$ follow from those of $H_1$ under $(c_\xi\to s_\xi,s_\xi\to-c_\xi)$. Using the seesaw relations of Sec.~\ref{higgssec}, $\la_{78}c_\xi\om-\la_6 s_\xi\La\simeq \kappa_1 m^2_{H_1}/v$ and $\la_{78}s_\xi\om+\la_6 c_\xi\La\simeq \kappa_2 m^2_{H_2}/v$, with $\kappa_1\equiv\al_1 c_\xi-\al_2 s_\xi$ and $\kappa_2\equiv\al_1 s_\xi+\al_2 c_\xi$, so the couplings of $H_{1,2}$ to SM fermions and to $h$, $Z$, and $W$ are controlled by the same mixing parameters. By the Goldstone-boson equivalence theorem, the third line of Eq.~\eqref{dmlag} describes annihilation into longitudinal $ZZ$ and $W^+W^-$, with $hh:ZZ:W^+W^-\simeq 1:1:2$. In the fourth and fifth lines, $f$ is summed over all SM fermions, $g^{Z_a}_{V,A}(f)$ are listed in Tables~\ref{tab:Z2couplings} and~\ref{tab:Z3couplings}, and $\Phi=(G^+_W,(v+h+iG_Z)/\sqrt{2})^T$ is the SM-like Higgs doublet contained in $\varphi$, with $(T_{3H},X,M)=(\frac12,0,-\frac12)$; the $Z_a$--$G_Z$ mixing term is removed by gauge fixing. Since $N_1$ is a Majorana fermion, $\bar{N}_1\gamma^\mu N_1=-\frac{1}{2}\bar{\Psi}_1\gamma^\mu\gamma_5\Psi_1$ with $\Psi_1=N_1+N^c_1$, i.e., $N_1$ couples to $Z_{2,3}$ only through an axial current. From Eq.~\eqref{eq:L_NC_full} with $N_L\sim(T_{3H},X,M)=(0,0,1)$ and $N_R\sim(\frac12,-\frac12,\frac12)$, we obtain
\begin{eqnarray}
&& Q_{Z_2}(N_1)=-\fr12\left(\sqrt{t^2_H+t^2_X}\,s^2_\theta c_\epsilon-K s_\epsilon\right),\hs Q_{Z_3}(N_1)=-\fr12\left(\sqrt{t^2_H+t^2_X}\,s^2_\theta s_\epsilon+K c_\epsilon\right),\crn
&& Q_{Z_2}(\Phi)=\fr12\left(\fr{t^2_H c_\epsilon}{\sqrt{t^2_H+t^2_X}}+\fr{t_M s_\epsilon}{\sqrt{1-\delta^2}}\right),\hs Q_{Z_3}(\Phi)=\fr12\left(\fr{t^2_H s_\epsilon}{\sqrt{t^2_H+t^2_X}}-\fr{t_M c_\epsilon}{\sqrt{1-\delta^2}}\right),\label{QZN}
\end{eqnarray}
where $K\equiv\left[t_M(1-3c^2_\theta)+\delta t_X s^2_\theta\right]/\sqrt{1-\delta^2}$. As for the fermions, the $Z_3$ couplings follow from those of $Z_2$ under $(c_\epsilon\to s_\epsilon,s_\epsilon\to-c_\epsilon)$. The field $N_1$ does not couple to the photon, and its coupling to $Z_1$ arises only through $\epsilon_{1,2}$, of order $v^2/\omega^2$, and is neglected. For $\delta=0$, $\theta=\pi/3$, and $\omega=13$~TeV, $gQ_{Z_2}(N_1)\simeq-0.09$ and $gQ_{Z_3}(N_1)\simeq0.25$, while the last term in the braces gives the decays $Z_{2,3}\to W^+W^-,Zh$, which contribute about $3\%$ of $\Gamma_{Z_{2,3}}$. The last line of Eq.~\eqref{dmlag} is the $SU(2)_H$ charged current of $(N_R,e_R)$, where $e_R$ belongs to the same generation as $N_1$ and we have used $N_R=-s_\theta N^c_1+c_\theta N^c_2$. By contrast, $\eta^0$ and $H^-_{\mathrm{dark}}$ couple $N_1$ to leptons only through $y_e=\sqrt{2}\,m_e/v$ and $c_\beta y_N\simeq (v/\om)\,y_N$, respectively [cf. Eq.~\eqref{eq:yukawa}], so the diagrams in Fig.~\ref{fig05}(f) are negligible.

\subsection{Annihilation cross sections and relic density}

Writing the first line of Eq.~\eqref{dmlag} as $-\frac{1}{2}\sum_a g_a H_a N^2_1+\mathrm{H.c.}$ with $H_a=h,H_1,H_2$, the scalar-mediated annihilation cross sections are
\begin{eqnarray}
\sigma v_{\mathrm{rel}}(N_1N_1\to t\bar{t}) &=& \fr{3m^2_t}{8\pi v^2}\left(s-4m^2_{N_1}\right)\left(1-\fr{4m^2_t}{s}\right)^{\fr 3 2}\left|\sum_a\fr{g_a\kappa_a}{D_a(s)}\right|^2,\crn
\sigma v_{\mathrm{rel}}(N_1N_1\to hh,ZZ,W^+W^-) &\simeq& \fr{s-4m^2_{N_1}}{8\pi s}\left|\sum_a\fr{g_a\kappa_a m^2_a}{v\,D_a(s)}\right|^2,\label{sigmav}
\end{eqnarray}
where the second line is summed over the three final states, $\kappa_h\simeq 1$, $D_a(s)=s-m^2_a+im_a\Gamma_a$, and $s-4m^2_{N_1}\simeq m^2_{N_1}v^2_{\mathrm{rel}}$ for nonrelativistic $N_1$, so the annihilation proceeds in the $p$-wave. For $m_{N_1}>\frac12(m_{H_1}+m_h)$ and $m_{N_1}>m_{H_1}$, the channels $N_1N_1\to H_1h$ and $H_1H_1$ open, the latter also receiving $t$- and $u$-channel $N_{1,2}$ exchange [Fig.~\ref{fig05}(d)]; we include them numerically. The $Z_{2,3}$-mediated annihilation into SM fermions is obtained from the fourth and fifth lines of Eq.~\eqref{dmlag} as
\begin{eqnarray}
\sigma v_{\mathrm{rel}}(N_1N_1\to f\bar{f}) &=& \fr{N_C(f)\,\beta_f\, g^4}{24\pi c^2_W s}\sum_{a,b=2,3}\mathrm{Re}\left[\fr{Q_{Z_a}(N_1)Q_{Z_b}(N_1)}{D_a(s)D^*_b(s)}\right]\Big\{g^{Z_a}_V g^{Z_b}_V\left(s-4m^2_{N_1}\right)\left(s+2m^2_f\right)\crn
&&+\,g^{Z_a}_A g^{Z_b}_A\left[\left(s-4m^2_{N_1}\right)\left(s-4m^2_f\right)+12m^2_{N_1}m^2_f\left(1-\fr{s}{m^2_{Z_a}}\right)\left(1-\fr{s}{m^2_{Z_b}}\right)\right]\Big\},\crn
\sigma v_{\mathrm{rel}}(N_1N_1\to W^+W^-) &\simeq& \sigma v_{\mathrm{rel}}(N_1N_1\to Zh) \simeq \fr{g^4\left(s-4m^2_{N_1}\right)}{24\pi}\left|\sum_{a=2,3}\fr{Q_{Z_a}(N_1)Q_{Z_a}(\Phi)}{D_a(s)}\right|^2,\label{sigmavZ}
\end{eqnarray}
where $g^{Z_a}_{V,A}\equiv g^{Z_a}_{V,A}(f)$, $\beta_f=(1-4m^2_f/s)^{1/2}$, and $D_a(s)=s-m^2_{Z_a}+im_{Z_a}\Gamma_{Z_a}$. Because the $Z_{2,3}$ couple to the axial current of $N_1$, the only $s$-wave term is proportional to $m^2_f$, $\sigma v_{\mathrm{rel}}\to N_C g^4 m^2_f\left|\sum_a Q_{Z_a}(N_1)g^{Z_a}_A(f)/m^2_{Z_a}\right|^2/(8\pi c^2_W)\simeq 2\times10^{-31}~\mathrm{cm}^3\,\mathrm{s}^{-1}$ for the top quark, far too small to affect freeze-out, so that also this channel is effectively $p$-wave. Although some final states, such as $t\bar{t}$ and $W^+W^-$, are produced by both the scalar and the $Z_{2,3}$ exchanges, the corresponding amplitudes do not interfere once the spins of the annihilating $N_1$ pair are summed over. The scalars couple to the ${}^3P_0$ state of the pair, whereas $Z_{2,3}$, through the axial current, couple to the ${}^3P_1$ and ${}^1S_0$ states; formally, the interference term is proportional to $\mathrm{Tr}[(\slashed{p}_1+m_{N_1})\gamma^\mu\gamma_5(\slashed{p}_2-m_{N_1})]=0$, where $p_{1,2}$ are the momenta of the two $N_1$. Hence the cross sections in Eqs.~\eqref{sigmav} and~\eqref{sigmavZ} simply add, while within each class the amplitudes of $h$, $H_1$, $H_2$ and of $Z_2$, $Z_3$ are summed coherently, as written. The $W_2$ exchange in Fig.~\ref{fig05}(e) gives $N_1N_1\to e^-e^+$ with
\begin{equation}
\sigma v_{\mathrm{rel}}(N_1N_1\to e^-e^+)\simeq \fr{g^4_H s^4_\theta\, m^2_{N_1}v^2_{\mathrm{rel}}}{48\pi m^4_{W_2}},\label{sigmavW2}
\end{equation}
valid for $m_{N_1}\ll m_{W_2}$; we use the exact expression with the full $t$- and $u$-channel propagators, which is smaller by $17\%$ for $m_{N_1}\simeq 1.5$~TeV. This channel is again $p$-wave and nonresonant. In contrast to the scalar case, the $W_2$ exchange does interfere with the $Z_{2,3}$-mediated $e^-e^+$ amplitude, since after a Fierz transformation it also involves the axial current of $N_1$. We include this interference, which is small because $W_2$ couples only to $e_R$: it changes $\Om h^2$ by less than $0.02\%$ for $\delta=0$, where for $t_H=t_X$ the $e_R$ couplings to $Z_{2,3}$ arise only from the $U(1)_M$ component, and by less than $0.2\%$ for $|\delta|\le 0.6$.

We compute the thermally averaged cross section following Ref.~\cite{gondolo},
\begin{equation}
\langle\sigma v_{\mathrm{rel}}\rangle=\fr{1}{8m^4_{N_1}TK^2_2(x)}\int^\infty_{4m^2_{N_1}}\sigma(s)\left(s-4m^2_{N_1}\right)\sqrt{s}\,K_1\!\left(\fr{\sqrt{s}}{T}\right)ds,\label{thavg}
\end{equation}
which properly accounts for annihilation near the poles~\cite{griest}, where $x=m_{N_1}/T$, $\sigma(s)$ is the sum over all channels described above, and $K_{1,2}$ are modified Bessel functions. Because the annihilation is $p$-wave and resonant, $\langle\sigma v_{\mathrm{rel}}\rangle$ depends strongly on $x$, and we solve the Boltzmann equation for the yield $Y=n_{N_1}/s_{\mathrm{ent}}$ numerically~\cite{gondolo,kolb},
\begin{equation}
\fr{dY}{dx}=-\sqrt{\fr{\pi}{45}}\,\fr{M_{\mathrm{Pl}}\,m_{N_1}\,g^{1/2}_*}{x^2}\,\langle\sigma v_{\mathrm{rel}}\rangle\left(Y^2-Y^2_{\mathrm{eq}}\right),\hs Y_{\mathrm{eq}}=\fr{45\,x^2K_2(x)}{2\pi^4 g_{*s}},\label{boltz}
\end{equation}
where $s_{\mathrm{ent}}$ is the entropy density, $g^{1/2}_*\equiv (g_{*s}/\sqrt{g_{*\rho}})\left(1+\frac13 d\ln g_{*s}/d\ln T\right)$, $g_{*\rho}(T)$ and $g_{*s}(T)$ are the effective numbers of relativistic degrees of freedom of the SM plasma~\cite{husdal}, and $M_{\mathrm{Pl}}=1.22\times 10^{19}$~GeV. The relic density is $\Om h^2=2.744\times10^8\,(m_{N_1}/\mathrm{GeV})\,Y_\infty$ (where $h$ here denotes the reduced Hubble parameter, not to be confused with the SM-like Higgs field). We start the integration at $x=10$, where $N_1$ is in equilibrium, and continue to $x=3000$, beyond which the residual annihilation is negligible. Freeze-out occurs at $x_F\simeq 26$--$28$, and the familiar approximation $\Om h^2\simeq 1.07\times 10^9\,\mathrm{GeV}^{-1}/[\sqrt{g_*}M_{\mathrm{Pl}}\int^\infty_{x_F}\langle\sigma v_{\mathrm{rel}}\rangle x^{-2}dx]$~\cite{kolb} agrees with the numerical solution to within $5\%$. Elastic scattering on SM fermions through $Z_{2,3}$ keeps $N_1$ in kinetic equilibrium down to temperatures of a few GeV, well below $T_F\simeq m_{N_1}/27$, so that early kinetic decoupling, which can modify resonant annihilation~\cite{binder}, plays no role. As a check, a constant $\langle\sigma v_{\mathrm{rel}}\rangle=2.2\times10^{-26}~\mathrm{cm}^3\,\mathrm{s}^{-1}$ gives $\Om h^2=0.114$ for $m_{N_1}=1.5$~TeV. QCD interactions reduce $g_{*\rho}$ and $g_{*s}$ by a few percent at $T\sim 10$--$100$~GeV~\cite{saikawa}; lowering the QCD contribution to $g_{*\rho,s}$ by $5\%$ changes $\Om h^2$ by $+2\%$, which shifts the boundaries of the viable regions by less than 2~GeV.

\subsection{Benchmark point}

As a benchmark, we take $\omega=13$~TeV, just above the LHC bound of Sec.~\ref{colliderb}, $\delta=0$, $\Lambda=10\omega$, $m_{H_1}=3$~TeV, $m_{H_2}=5$~TeV, $s_\xi=0.2$, $\al_1=0.02$, and $\al_2=0$, which correspond to $\la_1=7.2\times10^{-4}$, $\la_2=0.029$, $\la_5=1.9\times10^{-3}$, $\la_6=2.0\times10^{-3}$, $\la_{78}=0.060$, and $\la_3+\la_4=0.16$ for $m_h=125$~GeV. We also take $\la_4=0$ and $\la_8=-0.2$, so that $m_{\eta^0}\simeq m_{H^\pm_{\mathrm{dark}}}\simeq 4.1$~TeV, and assume the exotic fermions $E$, $U$, and $D$ to be heavier than $W_2$. The other relevant masses are $m_{W_2}=3.29$~TeV, $m_{Z_2}=4.48$~TeV, and $m_{Z_3}=4.66$~TeV, so that $N_1$ is stable for $m_{N_1}<3.29$~TeV. The couplings of $N_1$ to the scalars are fixed by its mass, e.g., $g_{H_1}\simeq 1.5\,m_{N_1}/\omega$. The heavy Higgs bosons are narrow, $\Gamma_{H_1}\simeq 6.9$~GeV and $\Gamma_{H_2}\simeq 1.3$~GeV, and decay dominantly into $W^+W^-$, $ZZ$, and $hh$, with $t\bar{t}$ contributing about $1\%$; we use $m_t=173$~GeV. The $Z_{2,3}$ widths are $\Gamma_{Z_2}\simeq 4.9$--$5.1$~GeV and $\Gamma_{Z_3}\simeq 52$--$54$~GeV, including the decay $Z_{2,3}\to N_1N_1$ when it is open.

Figure~\ref{fig07} shows the resulting relic density as a function of $m_{N_1}$. Away from the resonances, the $p$-wave suppressed annihilation gives $\Om h^2\gg 0.12$; in this region the $Z_{2,3}$- and $W_2$-mediated channels dominate, the latter contributing up to about $25\%$ of $\langle\sigma v_{\mathrm{rel}}\rangle$ at freeze-out. The observed abundance, $\Om h^2=0.120\pm0.001$~\cite{planck}, is reproduced in two regions. The first, $m_{N_1}=1447$--$1495$~GeV, lies just below the $H_1$ pole, where annihilation into $W^+W^-$, $ZZ$, and $hh$ accounts for about $99\%$ of $\langle\sigma v_{\mathrm{rel}}\rangle$ and the minimum, $\Om h^2=0.074$, is reached at $m_{N_1}\simeq 1479$~GeV. The second, $m_{N_1}=2183$--$2333$~GeV, covers the $Z_2$ and $Z_3$ poles, $\frac12 m_{Z_{2,3}}=2240$ and $2332$~GeV; here annihilation proceeds into SM fermion pairs (about $96\%$), mostly down-type quarks, and into $W^+W^-$ and $Zh$ (about $3.5\%$), with two minima: $\Om h^2\simeq 0.080$ at $m_{N_1}\simeq 2230$~GeV below the $Z_2$ pole and a deeper one, $\Om h^2\simeq 0.050$ at $m_{N_1}\simeq2295$~GeV, below the $Z_3$ pole, reflecting the larger coupling $|gQ_{Z_3}(N_1)|$ and the larger width of $Z_3$. In the $H_1$ window, the $Z_{2,3}$ and $W_2$ exchanges contribute at most about $1\%$ of $\langle\sigma v_{\mathrm{rel}}\rangle$, whereas in the $Z_{2,3}$ window the scalar-mediated channels contribute at most about $3\%$. Near the $H_2$ pole, the $H_2$ resonance alone only reaches $\Om h^2\simeq 2.1$, because $H_2$ is dominantly the $\chi$-like scalar, whose coupling to $N_1$ is suppressed by $s_\xi$ and by $m_{N_1}/\Lambda$; together with the tail of the $Z_3$ resonance, the relic density remains of order unity there. For $m_{N_1}>m_{W_2}$, $N_1$ is no longer the lightest dark particle.

\begin{figure}[h]
\bc
\includegraphics[width=0.8\textwidth]{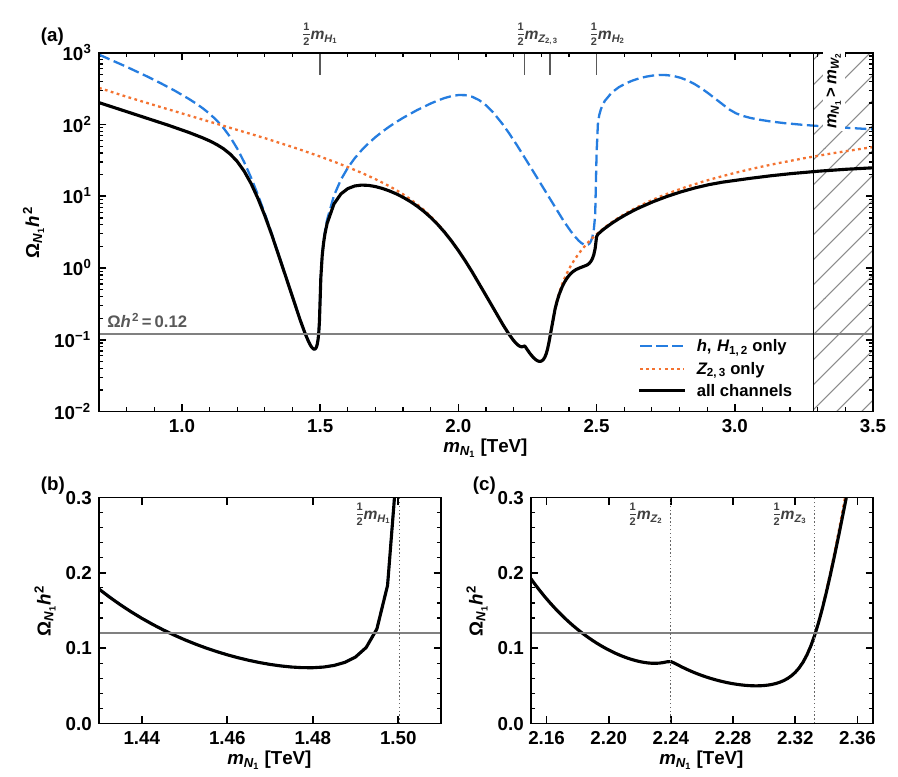}
\caption[]{\label{fig07} DM relic abundance as a function of $m_{N_1}$ for the benchmark point ($\omega=13$~TeV, $\delta=0$, $m_{H_1}=3$~TeV, $m_{H_2}=5$~TeV). The solid curve includes all annihilation channels, while the dashed and dotted curves include only the scalar ($h$, $H_{1,2}$) and only the $Z_{2,3}$ mediated channels, respectively. The horizontal line indicates the observed value $\Om h^2=0.120$~\cite{planck}. The lower panels zoom into the $H_1$ and $Z_{2,3}$ resonances. The hatched region $m_{N_1}>m_{W_2}$ is excluded because $N_1$ is no longer the lightest dark particle.}
\ec
\end{figure}

\subsection{Viable parameter space}

To explore the parameter space beyond the benchmark point, we vary $\omega$ while keeping all dimensionless couplings ($\la_i$, $g$, $t_{H,X,M}$, $\theta$) and the ratio $\La/\om=10$ fixed, so that $m_{H_{1,2}}$, $m_{Z_{2,3}}$, and $m_{W_2}$ scale linearly with $\om$, while $\al_1=0.02\times(13~\mathrm{TeV}/\om)$. Figure~\ref{fig08} shows the resulting regions in the $(\om,m_{N_1})$ plane where $\Om h^2\leq 0.12$, bounded by the curves on which $\Om h^2=0.120$; since the windows are narrow, we plot $m_{N_1}/\om$. Because all couplings and mass ratios are fixed, $\langle\sigma v_{\mathrm{rel}}\rangle$ scales as $1/\om^2$ and the minimum relic density in each window grows as $\om^2$. Consequently, the $H_1$ window closes at $\om\simeq 16.8$~TeV ($m_{N_1}\simeq 1.91$~TeV) and the $Z_{2,3}$ window at $\om\simeq 20.5$~TeV ($m_{N_1}\simeq 3.62$~TeV); above $\om\simeq 15.9$~TeV the latter splits into two parts, and the part around $\frac12 m_{Z_2}$ closes at $\om\simeq 16.2$~TeV. Combined with the LHC bound $\om>12.6$~TeV (or $12.9$~TeV when the $Z_2$ and $Z_3$ signals are added), the observed DM abundance is obtained for $12.6~\mathrm{TeV}<\om<20.5$~TeV in this setup, with $m_{N_1}\simeq (0.111$--$0.115)\,\om$ in the $H_1$ window and $m_{N_1}\simeq (0.168$--$0.180)\,\om$ in the $Z_{2,3}$ window, both well below $m_{W_2}\simeq 0.25\,\om$. The upper bound from the $H_1$ window hardly depends on $m_{H_1}$, which is a free parameter through $\la_2$. In the window $m_{N_1}\simeq\frac12 m_{H_1}$, so that $g_{H_1}\simeq 2c_\xi s^2_\theta m_{N_1}/\om\propto m_{H_1}/\om$, while the resonant cross section scales as $g^2_{H_1}/m^2_{H_1}$; hence $\langle\sigma v_{\mathrm{rel}}\rangle\propto c^2_\xi s^4_\theta/\om^2$, independently of $m_{H_1}$, as long as $H_1$ is narrow compared with the thermal spread of $\sqrt{s}$. Indeed, for $\om=13$~TeV we find the same window, $m_{N_1}\simeq(0.964$--$0.996)\,\frac12 m_{H_1}$, for $m_{H_1}=2.4$, $3$, and $4$~TeV, with minima $\Om h^2\simeq 0.073$, $0.074$, and $0.076$, respectively; the slight increase reflects the larger width, $\Gamma_{H_1}\propto m^3_{H_1}$ at fixed $\al_1$. The window thus moves with $m_{H_1}$ as long as $m_{H_1}<2m_{W_2}$, and it closes at $\om\simeq 16.5$--$17$~TeV for $\theta=\pi/3$. The $Z_{2,3}$ window is fixed by the gauge couplings and $\theta$ and is therefore a more rigid prediction of the model. It depends on the kinetic mixing, which modifies the $Z_{2,3}$ masses and, through $K$ in Eq.~\eqref{QZN}, their couplings to $N_1$: for $\delta=\pm0.3$ ($\pm0.6$), the ratio $m_{Z_3}/m_{Z_2}$ increases to $1.2$--$1.3$ ($1.6$--$1.7$), so that the two resonances produce separate and narrower windows, and for $\delta=\pm0.6$ only the $Z_2$ window survives because $\frac12 m_{Z_3}$ approaches or exceeds $m_{W_2}$. For $\om=14$~TeV, the minimum relic density in these windows is $\Om h^2\simeq 0.077$--$0.087$, compared with $0.058$ for $\delta=0$, so that they close at $\om\simeq 16.5$--$17.5$~TeV, still above the corresponding LHC bounds in Table~\ref{tab:LHCbounds}.

\begin{figure}[h]
\bc
\includegraphics[width=0.65\textwidth]{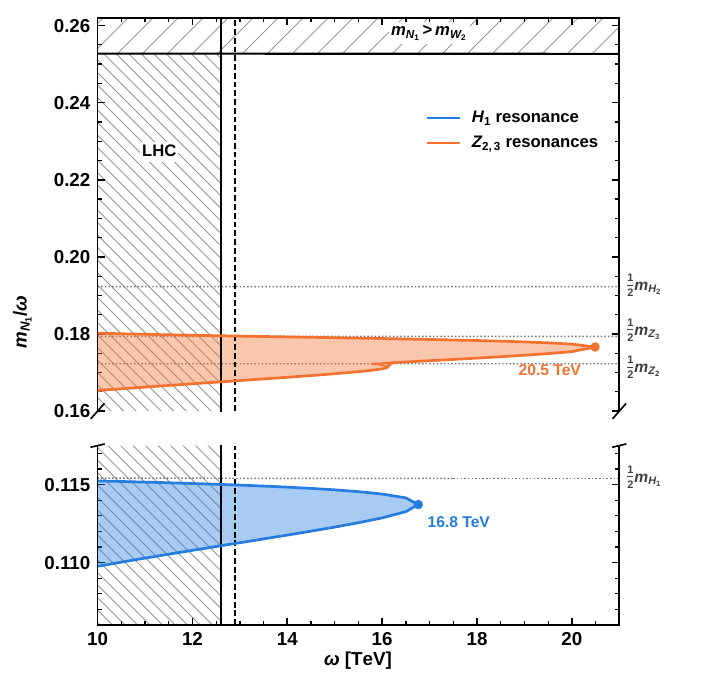}
\caption[]{\label{fig08} Regions in the $(\om,m_{N_1})$ plane, shown in terms of $m_{N_1}/\om$, where $\Om h^2\leq 0.12$ near the $Z_{2,3}$ resonances (upper panel) and near the $H_1$ resonance (lower panel), for $\delta=0$, $\theta=\pi/3$, $\La=10\om$, and fixed scalar couplings (see text). Their boundaries correspond to $\Om h^2=0.120$, and the dots mark the values of $\om$ at which the windows close. The dotted lines show $\frac12 m_{H_1}$, $\frac12 m_{Z_2}$, $\frac12 m_{Z_3}$, and $\frac12 m_{H_2}$. The hatched regions are excluded by the LHC dilepton searches (left of the solid vertical line; the dashed line shows the bound obtained by adding the $Z_2$ and $Z_3$ signals) and by the stability condition $m_{N_1}<m_{W_2}$ (top).}
\ec
\end{figure}

\subsection{Direct and indirect detection}

From Fig.~\ref{fig06}, the effective Lagrangian for spin-independent $N_1$-quark scattering is $\mathcal{L}_{\mathrm{eff}}\supset \al_q N^2_1(\bar{q}q)$, where
\begin{equation}
\al_q=\fr{m_q (y_\chi c^2_\theta \al_2 -y_Ns_{2\theta}\al_1)}{2\sqrt{2}\,v m^2_{h}},
\end{equation}
is dominated by the SM-like Higgs boson $h$, while contributions from $H_{1,2}$ are suppressed by $m^2_h/m^2_{H_{1,2}}\ll 1$. The spin-independent $N_1$-nucleon ($p,n$) elastic scattering cross section is~\cite{bjma}
\begin{equation}
\sigma^{\mathrm{SI}}_{N_1-p,n}=\fr{4 m^2_{p,n}}{\pi} (f^{p,n})^2,
\end{equation}
with the hadronic form factor
\begin{equation}
\fr{f^{p,n}}{m_{p,n}}=\sum_{q=u,d,s}\fr{\al_q}{m_q} f^{p,n}_{Tq} +\fr{2}{27} f^{p,n}_{TG}\sum_{q=c,b,t} \fr{\al_q}{m_q}\simeq \fr{0.35 (y_\chi c^2_\theta \al_2 -y_Ns_{2\theta}\al_1)}{2\sqrt{2}\,v m^2_{h}},
\end{equation}
where $f^{p,n}_{TG}=1-\sum_{q=u,d,s}f^{p,n}_{Tq}$, $f^p_{Tu}=0.02$, $f^p_{Td}=0.026$, $f^p_{Ts}=0.118$, $f^n_{Tu}=f^p_{Td}$, $f^n_{Td}=f^p_{Tu}$, and $f^n_{Ts}=f^p_{Ts}$~\cite{jelis}. Taking $m_{p,n}=0.94$~GeV, $m_{h}=125$~GeV, and $v=246$~GeV, we obtain
\begin{equation}
\sigma^{\mathrm{SI}}_{N_1-p,n}\simeq \fr{0.061\, m^4_{p,n} (y_\chi c^2_\theta \al_2 -y_Ns_{2\theta}\al_1)^2}{\pi v^2 m^4_{h}}\simeq \left(\fr{y_\chi c^2_\theta \al_2 -y_Ns_{2\theta}\al_1}{10^{-2}}\right)^2\times 4.0\times 10^{-47}\ \mathrm{cm}^2.
\end{equation}
\begin{figure}[htb]
\bc
\includegraphics[width=0.65\textwidth]{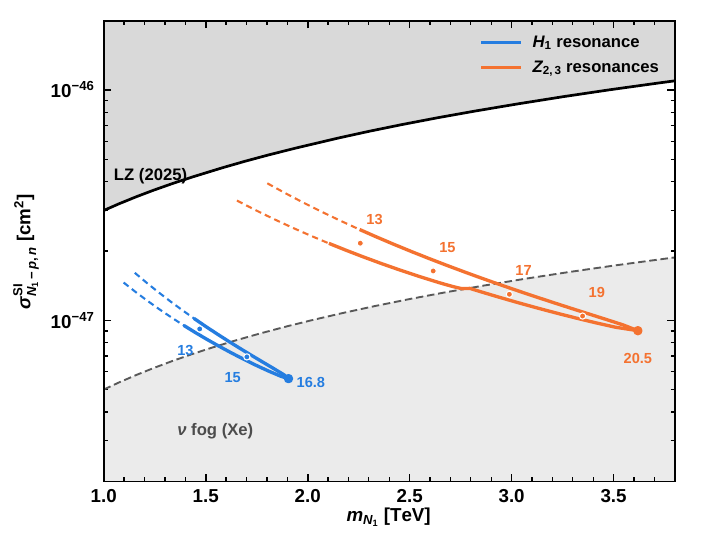}
\caption[]{\label{fig09} Spin-independent $N_1$-nucleon cross section along the boundaries ($\Om h^2=0.120$) of the viable regions near the $H_1$ and $Z_{2,3}$ resonances of Fig.~\ref{fig08}, compared with the LZ limit~\cite{lux} and the boundary of the neutrino fog for xenon~\cite{ohare}. For each window, the two curves correspond to its lower and upper boundaries and join where the window closes. Dashed segments correspond to $\om<12.6$~TeV, excluded by the LHC, and the numbers along the curves indicate $\om$ in TeV.}
\ec
\end{figure}

For $\theta=\pi/3$ and $\al_2=0$, $y_N s_{2\theta}\al_1=(3/\sqrt{2})(m_{N_1}/\om)\al_1$, so that at the benchmark point $\sigma^{\mathrm{SI}}_{N_1-p,n}\simeq 9\times10^{-48}~\mathrm{cm}^2$ in the $H_1$ window and $2\times10^{-47}~\mathrm{cm}^2$ in the $Z_{2,3}$ window, i.e., factors of about 5 and 3, respectively, below the current LZ limit~\cite{lux}. Using the smaller strange-quark content $f_{Ts}\simeq 0.04$ favored by recent determinations~\cite{eno} would reduce these values by about $30\%$. Figure~\ref{fig09} shows $\sigma^{\mathrm{SI}}_{N_1-p,n}$ along the boundaries of the viable regions of Fig.~\ref{fig08}. Along each window $m_{N_1}/\om$ is nearly constant, so $\sigma^{\mathrm{SI}}_{N_1-p,n}\propto \al^2_1\propto 1/\om^2$ decreases with $m_{N_1}$, while the experimental sensitivity weakens in proportion to $m_{N_1}$. All points satisfying the LHC bound lie below the LZ limit; the points in the $H_1$ window lie above the boundary of the neutrino fog for $\om\lesssim 14$~TeV and those in the $Z_{2,3}$ window for $\om\lesssim 16$~TeV, whereas for larger $\om$ they enter the fog, where the coherent scattering of atmospheric and diffuse supernova neutrinos limits the discovery reach of xenon experiments. Note that $\sigma^{\mathrm{SI}}_{N_1-p,n}$ scales as $\al^2_1$, whereas the relic density depends only weakly on $\al_1$. The $Z_{2,3}$ window does not involve $\al_1$ at all, and in the $H_1$ window the thermal average is controlled by $\Gamma(H_1\to N_1N_1)\,\mathrm{Br}(H_1\to\mathrm{SM})$ as long as $\Gamma_{H_1}$ is small compared with $T_F$. Since $\mathrm{Br}(H_1\to\mathrm{SM})\simeq 1$ for $\al_1\gtrsim 0.005$, the minimum $\Om h^2$ at $\om=13$~TeV changes by only $5\%$ for $\al_1=0.006$--$0.02$, while it increases by $20\%$ for $\al_1=0.04$, where $\Gamma_{H_1}\simeq 28$~GeV broadens the resonance. Direct detection therefore probes the scalar mixing rather than the relic-density mechanism, and the LZ bound translates into $\al_1\lesssim 0.03$--$0.04$ at the benchmark point. The $Z_{2,3}$ exchange also induces spin-dependent scattering through the axial couplings of $N_1$ and the quarks, with $\sigma^{\mathrm{SD}}_{N_1-p,n}\simeq 6$--$7\times10^{-46}~\mathrm{cm}^2$, several orders of magnitude below the current limits~\cite{lux}.

Finally, indirect-detection signals are strongly suppressed. Since both the scalar- and $Z_{2,3}$-mediated annihilations are $p$-wave or helicity suppressed, the present-day relative velocity in the Galactic halo, $v_{\mathrm{rel}}\sim 10^{-3}$, suppresses the annihilation rate by $v^2_{\mathrm{rel}}\sim 10^{-6}$ even on resonance, and we find $\langle\sigma v_{\mathrm{rel}}\rangle_0\simeq 2\times10^{-31}$--$2\times10^{-30}~\mathrm{cm}^3\,\mathrm{s}^{-1}$ in the viable regions, where the lower value is set by the helicity-suppressed $Z_{2,3}$-mediated $t\bar{t}$ channel and the upper one is reached only for $m_{N_1}$ very close to $\frac12 m_{Z_{2,3}}$. This is more than four orders of magnitude below the H.E.S.S. limit from the Galactic Center, $\langle\sigma v\rangle<3.7\times 10^{-26}~\mathrm{cm}^3\,\mathrm{s}^{-1}$ for $m_{\mathrm{DM}}=1.5$~TeV in the $W^+W^-$ channel and an Einasto profile~\cite{hess}. Hence, the model can be tested by next-generation direct-detection experiments and by searches for $Z_{2,3}$ and $H_{1,2}$ at future colliders rather than by indirect detection.

\subsection{\label{sec:prospects}Prospects}

The viable windows are accessible to forthcoming experiments. To estimate the reach of the HL-LHC ($3~\mathrm{ab}^{-1}$ at $\sqrt{s}=14$~TeV), we combine the expected dielectron and dimuon limits of Ref.~\cite{atlas}, rescale them by the luminosity ratio, as appropriate in the essentially background-free region $m_{Z'}\gtrsim 5$~TeV, and keep them constant above $6$~TeV, while the signal is computed as in Sec.~\ref{colliderb} at $\sqrt{s}=14$~TeV. This procedure gives $m_{Z'_{\mathrm{SSM}}}>6.7$~TeV for the sequential standard model, close to the CMS projection, $m_{Z'_{\mathrm{SSM}}}\approx 6.85$~TeV~\cite{cmsHL}, and $\omega>17.6$~TeV for $\delta=0$; normalizing instead to the more conservative ATLAS projection, $m_{Z'_{\mathrm{SSM}}}>6.5$~TeV~\cite{YR}, gives $\omega>16.9$~TeV. Adding the $Z_2$ and $Z_3$ rates raises these values by about $0.25$~TeV, and replacing PDF4LHC21 by CT14~\cite{ct14}, whose antiquark distributions remain positive at $x\gtrsim 0.5$, changes them by at most $0.2$~TeV. The projected reach for other values of $\delta$ is given in Table~\ref{tab:LHCbounds}; for $\delta=\pm 0.3$ ($\pm 0.6$) it amounts to $\omega\simeq 17.4$--$18.3$ ($18.9$--$19.9$)~TeV, beyond the values at which all DM windows close, $\omega\lesssim 17.5$~TeV. Hence, for $0.3\lesssim|\delta|\lesssim 0.6$ the HL-LHC can probe the entire region in which $N_1$ makes up all of the DM, whereas for $\delta\simeq 0$ it covers the $H_1$ window and the lower part of the $Z_{2,3}$ window, leaving $\omega\simeq 17$--$20.5$~TeV, i.e., $m_{Z_3}\simeq 6.1$--$7.4$~TeV, which is well within the reach of a $100$~TeV collider~\cite{fcchh}. In addition, the points above the neutrino fog in Fig.~\ref{fig09} lie within the projected sensitivity of next-generation xenon experiments~\cite{xlzd}.

\section{\label{concl}Conclusion}

We have investigated a novel extension of the standard model in which dark matter arises as the lightest Majorana eigenstate $N_1$, formed through mixing between the $SU(2)_H$-singlet fermion $N_L$ and the right-handed dark isopartner $N_R$ (which forms an $SU(2)_H$ doublet with the right-handed charged lepton $e_R$). Spontaneous symmetry breaking leaves an unbroken residual dark parity $P_D=(-1)^D$, which stabilizes $N_1$ as a viable DM candidate. The observed DM relic density is achieved via resonant annihilation through the heavy Higgs boson $H_1$ or through the new neutral gauge bosons $Z_{2,3}$, which requires $m_{N_1}$ slightly below $m_{H_1}/2$ or $m_{Z_{2,3}}/2$ (about $1.45$--$1.50$~TeV or $2.18$--$2.33$~TeV for $\omega=13$~TeV). Solving the Boltzmann equation with all annihilation channels, we find that for $\theta=\pi/3$ the $H_1$ window closes at $\omega\simeq 17$~TeV, nearly independently of $m_{H_1}$, and the $Z_{2,3}$ window, which is fixed by the gauge couplings, at $\omega\simeq 20.5$~TeV for vanishing kinetic mixing. The spin-independent cross section, governed by SM-like Higgs exchange, lies a factor of $3$--$5$ below the current LZ limit for the benchmark mixing $\alpha_1=0.02$ and partly above the neutrino fog, but it is not fixed by the relic density, whereas indirect-detection signals are strongly suppressed by the $p$-wave nature of the annihilation. Electroweak precision observables ($\Delta\rho$, $\epsilon_{1,2}$) and collider constraints from LEPII and the LHC place lower bounds on the symmetry-breaking scales and new gauge-boson masses. The high-luminosity LHC can extend the dilepton reach to $\omega\simeq 17$~TeV for $\delta=0$ and, for $0.3\lesssim|\delta|\lesssim 0.6$, cover the entire region in which $N_1$ accounts for the observed dark matter. Furthermore, small active neutrino masses are naturally generated via an inverse seesaw mechanism once gauge-singlet sterile fermions $S_L\sim(1,1,1,0,0)$ are introduced. Alternatively, a UV completion of the model may provide a deeper origin for the sterile states, dark matter, and symmetry-breaking scales~\cite{gutdh}.

\section*{Acknowledgments}

This research is funded by Vietnam Ministry of Education and Training and Hanoi Pedagogical University 2 under grant number B.2026-SP2-02. A.A. is funded by the University of Sharjah via the HEP RG operational grant. AI tools were used to polish the language in the text.

\appendix

\section{\label{appa} Verifying anomaly cancellation}

The potentially nontrivial gauge and gravitational anomalies associated with the extended gauge symmetry $SU(3)_C \otimes SU(2)_L \otimes SU(2)_H \otimes U(1)_X \otimes U(1)_M$ are $[SU(3)_C]^2 U(1)_{X,M}$, $[SU(2)_L]^2 U(1)_{X,M}$, $[SU(2)_H]^2 U(1)_{X,M}$, $[\text{Gravity}]^2 U(1)_{X,M}$, $[U(1)_X]^3$, $[U(1)_M]^3$, $[U(1)_X]^2 U(1)_M$, and $U(1)_X [U(1)_M]^2$~\cite{ano1,ano2,ano3,ano4}. All other anomaly combinations vanish identically.

Using the fermion representations listed in Table~\ref{tab1}, we evaluate each anomaly condition explicitly, denoting by $X_f$ and $M_f$ the $U(1)_X$ and $U(1)_M$ charges of a fermion multiplet $f$, respectively, and accounting for color and $SU(2)$ multiplicities.

The mixed QCD-Abelian anomalies are
\begin{eqnarray}
[SU(3)_C]^2 U(1)_X &\sim& \sum_{\text{all quarks}} (X_{f_L} - X_{f_R}) \nonumber \\
&=& 2 X_{q_L} + X_{U_L} + X_{D_L} - 2 X_{I_R^u} - 2 X_{I_R^d} \nonumber \\
&=& 2 \left(\frac{1}{6}\right) + \left(\frac{2}{3}\right) + \left(-\frac{1}{3}\right) - 2 \left(\frac{1}{6}\right) - 2 \left(\frac{1}{6}\right)=0,
\end{eqnarray}
and
\begin{eqnarray}
[SU(3)_C]^2 U(1)_M &\sim& \sum_{\text{all quarks}} (M_{f_L} - M_{f_R}) \nonumber \\
&=& 2 M_{q_L} + M_{U_L} + M_{D_L} -  2 M_{I_R^u} - 2 M_{I_R^d} \nonumber \\
&=& 2 (0) + (1) + (-1) -  2 \left(-\frac{1}{2}\right) - 2 \left(\frac{1}{2}\right) =0.
\end{eqnarray}

The mixed $SU(2)_L$-Abelian anomalies are
\begin{eqnarray}
[SU(2)_L]^2 U(1)_X &\sim& \sum_{\text{all } SU(2)_L\text{ doublets}} X_{f_L} \nonumber \\
&=& 3 X_{q_L} + X_{l_L} \nonumber \\
&=& 3 \left(\frac{1}{6}\right) + \left(-\frac{1}{2}\right) =0,
\end{eqnarray}
and
\begin{eqnarray}
[SU(2)_L]^2 U(1)_M &\sim& \sum_{\text{all } SU(2)_L\text{ doublets}} M_{f_L}  \nonumber \\
&=& 3 M_{q_L} + M_{l_L} \nonumber \\
&=& 3 (0) + (0) = 0.
\end{eqnarray}

The mixed $SU(2)_H$-Abelian anomalies are
\begin{eqnarray}
[SU(2)_H]^2 U(1)_X &\sim& \sum_{\text{all } SU(2)_H\text{ doublets}} (- X_{f_R})\nonumber \\
&=& - (3 X_{I_R^u} + 3 X_{I_R^d} + X_{I_R^\nu} + X_{I_R^e}) \nonumber \\
&=& - \left[ 3 \left(\frac{1}{6}\right) + 3 \left(\frac{1}{6}\right) + \left(-\frac{1}{2}\right) + \left(-\frac{1}{2}\right) \right] =0,
\end{eqnarray}
and
\begin{eqnarray}
[SU(2)_H]^2 U(1)_M &\sim& \sum_{\text{all } SU(2)_H\text{ doublets}} (- M_{f_R}) \nonumber \\
&=& - (3 M_{I_R^u} + 3 M_{I_R^d} + M_{I_R^\nu} + M_{I_R^e}) \nonumber \\
&=& - \left[ 3\left(-\frac{1}{2}\right) + 3 \left(\frac{1}{2}\right) + \left(-\frac{1}{2}\right) + \left(\frac{1}{2}\right) \right] = 0.
\end{eqnarray}

The mixed gravitational anomalies are
\begin{eqnarray}
[\text{Gravity}]^2 U(1)_X &\sim& \sum_{\text{all fermions}} (X_{f_L} - X_{f_R}) \nonumber \\
&=& 3 \times 2 X_{q_L} +  2 X_{l_L} +  3 X_{U_L} +  3 X_{D_L} +  X_{N_L} + X_{E_L} \nonumber \\
&& - (3 \times 2 X_{I_R^u} +  3 \times 2 X_{I_R^d} +  2 X_{I_R^\nu} + 2 X_{I_R^e}) \nonumber \\
&=& 3 \times  2 \left(\frac{1}{6}\right) + 2 \left(-\frac{1}{2}\right) + 3 \left(\frac{2}{3}\right) + 3 \left(-\frac{1}{3}\right) + (0) + (-1) \nonumber \\
&& - 3 \times 2 \left(\frac{1}{6}\right) - 3 \times  2 \left(\frac{1}{6}\right) -  2 \left(-\frac{1}{2}\right) -  2 \left(-\frac{1}{2}\right) =0,
\end{eqnarray}
and
\begin{eqnarray}
[\text{Gravity}]^2 U(1)_M &\sim& \sum_{\text{all fermions}} (M_{f_L} - M_{f_R}) \nonumber \\
&=& 3 \times  2 M_{q_L} +  2 M_{l_L} +  3 M_{U_L} +  3 M_{D_L} +  M_{N_L} +  M_{E_L} \nonumber \\
&& - (3 \times  2 M_{I_R^u} + 3 \times  2 M_{I_R^d} + 2 M_{I_R^\nu} +  2 M_{I_R^e}) \nonumber \\
&=& 3 \times 2 (0) +  2 (0) +  3 (1) +  3 (-1) + (1) + (-1) \nonumber \\
&& -  3 \times 2 \left(-\frac{1}{2}\right) - 3 \times 2 \left(\frac{1}{2}\right) -  2 \left(-\frac{1}{2}\right) -  2 \left(\frac{1}{2}\right) = 0.
\end{eqnarray}

The cubic Abelian anomalies are
\begin{eqnarray}
[U(1)_X]^3 &\sim& \sum_{\text{all fermions}} (X_{f_L}^3 - X_{f_R}^3) \nonumber \\
&=& 3 \times 2 X_{q_L}^3 +  2 X_{l_L}^3 +  3 X_{U_L}^3 +  3 X_{D_L}^3 +  X_{N_L}^3 +  X_{E_L}^3 \nonumber \\
&& - (3 \times 2 X_{I_R^u}^3 + 3 \times 2 X_{I_R^d}^3 + 2 X_{I_R^\nu}^3 + 2 X_{I_R^e}^3) \nonumber \\
&=& 3 \times 2 \left(\frac{1}{6}\right)^3 +  2 \left(-\frac{1}{2}\right)^3 +  3 \left(\frac{2}{3}\right)^3 +  3 \left(-\frac{1}{3}\right)^3 + (0)^3 + (-1)^3 \nonumber \\
&& - 3 \times 2 \left(\frac{1}{6}\right)^3 - 3 \times 2 \left(\frac{1}{6}\right)^3 -  2 \left(-\frac{1}{2}\right)^3 -  2 \left(-\frac{1}{2}\right)^3 =0,
\end{eqnarray}
and
\begin{eqnarray}
[U(1)_M]^3 &\sim& \sum_{\text{all fermions}} (M_{f_L}^3 - M_{f_R}^3) \nonumber \\
&=& 3 \times  2 M_{q_L}^3 +  2 M_{l_L}^3 +  3 M_{U_L}^3 +  3 M_{D_L}^3 +  M_{N_L}^3 +  M_{E_L}^3 \nonumber \\
&& - ( 3 \times 2 M_{I_R^u}^3 + 3 \times 2 M_{I_R^d}^3 +  2 M_{I_R^\nu}^3 +  2 M_{I_R^e}^3) \nonumber \\
&=& 3 \times 2 (0)^3 +  2 (0)^3 +  3 (1)^3 +  3 (-1)^3 + (1)^3 + (-1)^3 \nonumber \\
&& -  3 \times 2 \left(-\frac{1}{2}\right)^3 -  3 \times 2 \left(\frac{1}{2}\right)^3 -  2 \left(-\frac{1}{2}\right)^3 -  2 \left(\frac{1}{2}\right)^3  = 0.
\end{eqnarray}

Finally, the mixed Abelian anomalies are
\begin{eqnarray}
[U(1)_X]^2 U(1)_M &\sim& \sum_{\text{all fermions}} (X_{f_L}^2 M_{f_L} - X_{f_R}^2 M_{f_R}) \nonumber \\
&=& 3 \times 2 X_{q_L}^2 M_{q_L} +  2 X_{l_L}^2 M_{l_L} + 3 X_{U_L}^2 M_{U_L} +  3 X_{D_L}^2 M_{D_L} +  X_{N_L}^2 M_{N_L} \nonumber \\
&& +  X_{E_L}^2 M_{E_L}  - (3 \times 2 X_{I_R^u}^2 M_{I_R^u} + 3 \times 2 X_{I_R^d}^2 M_{I_R^d} +  2 X_{I_R^\nu}^2 M_{I_R^\nu} +  2 X_{I_R^e}^2 M_{I_R^e}) \nonumber \\
&=& 3 \times 2 \left(\frac{1}{36}\right)(0) +  2 \left(\frac{1}{4}\right)(0) +  3 \left(\frac{4}{9}\right)(1) +  3 \left(\frac{1}{9}\right)(-1) + (0)(1) + (1)(-1) \nonumber \\
&& -  3 \times 2 \left(\frac{1}{36}\right)\left(-\frac{1}{2}\right) -  3 \times 2 \left(\frac{1}{36}\right)\left(\frac{1}{2}\right) -  2 \left(\frac{1}{4}\right)\left(-\frac{1}{2}\right) -  2 \left(\frac{1}{4}\right)\left(\frac{1}{2}\right) \crn
&& = 0,
\end{eqnarray}
and
\begin{eqnarray}
U(1)_X [U(1)_M]^2 &\sim& \sum_{\text{all fermions}} (X_{f_L} M_{f_L}^2 - X_{f_R} M_{f_R}^2) \nonumber \\
&=& 3 \times 2 X_{q_L} M_{q_L}^2 +  2 X_{l_L} M_{l_L}^2 +  3 X_{U_L} M_{U_L}^2 +  3 X_{D_L} M_{D_L}^2 +  X_{N_L} M_{N_L}^2  \nonumber \\
&& +  X_{E_L} M_{E_L}^2 - (3 \times 2 X_{I_R^u} M_{I_R^u}^2 +  3 \times 2 X_{I_R^d} M_{I_R^d}^2 +  2 X_{I_R^\nu} M_{I_R^\nu}^2 +  2 X_{I_R^e} M_{I_R^e}^2) \nonumber \\
&=&  3 \times 2 \left(\frac{1}{6}\right)(0) +  2 \left(-\frac{1}{2}\right)(0) +  3 \left(\frac{2}{3}\right)(1) +  3 \left(-\frac{1}{3}\right)(1) + (0)(1) + (-1)(1) \nonumber \\
&& -  3 \times 2 \left(\frac{1}{6}\right)\left(\frac{1}{4}\right) - 3 \times 2 \left(\frac{1}{6}\right)\left(\frac{1}{4}\right) -  2 \left(-\frac{1}{2}\right)\left(\frac{1}{4}\right) -  2 \left(-\frac{1}{2}\right)\left(\frac{1}{4}\right) \crn
&& = 0.
\end{eqnarray}

Thus, all anomalies cancel generation by generation, just as in the SM. By pairing the new dark fermions with ordinary right-handed fermions into $SU(2)_H$ doublets, their nontrivial anomaly contributions cancel against those of ordinary matter. Consequently, anomaly cancellation strictly requires the existence of the dark fermion sector. Moreover, introducing the gauge-singlet sterile fermions $S_L$ for inverse seesaw neutrino mass generation does not affect anomaly cancellation.

\section{\label{appb} Vacuum stability conditions}

To realize the desired symmetry-breaking vacuum, we require negative mass-squared parameters,
\begin{equation}
\mu^2_\chi<0,\hs \mu^2_\phi<0,\hs \mu^2_\varphi<0,
\end{equation}
together with the parameter hierarchy
\begin{equation}
|\mu_\varphi|\ll |\mu_\phi|\sim |\mu_\chi|,
\end{equation}
which ensures $v\ll \om,\La$.

Boundedness of the scalar potential from below requires the quartic coupling matrix to be copositive~\cite{copo}, leading to the conditions
\begin{eqnarray}
 &&\la_1>0,\hs \la_2>0,\hs \la_3+\la_4>0,\label{apb1}\\
&& \la_5>-2\sqrt{\la_1\la_2},\hs \la_6>-2\sqrt{\la_1(\la_3+\la_4)},\hs \la_7+\la_8 \theta(-\la_8)>-2\sqrt{\la_2(\la_3+\la_4)},\label{apb2}
\end{eqnarray}
where $\theta(x)$ is the Heaviside step function. Conditions~\eqref{apb1} guarantee positivity of the potential when any single field among $(\chi,\phi,\varphi)$ tends to infinity, while conditions~\eqref{apb2} ensure positivity along directions where any two fields simultaneously tend to infinity. The more intricate simultaneous three-field positivity constraints are omitted here (see Ref.~\cite{copo} for details).

\section{\label{appc} Couplings of gauge bosons with scalars}

This appendix collects the scalar gauge-boson vertices derived in Sec. \ref{subsec:scalar_gauge}, Tables \ref{bangdd1}, \ref{bangdd2}, \ref{bangdd3}, \ref{bangdd4}, \ref{bangdd5}, \ref{bangdd6}, \ref{bangdd7}, \ref{bangdd8}, and \ref{bangdd9}. The dimensionless mixing coefficients $f_{AHi}$, $f_{Bi}$, and $f_{Ci}$ that appear in these tables are the components of $Z_i$ ($i=2,3$) along the canonically normalized fields $A_{3H}$, $\hat{B}$, and $\hat{C}$, respectively, i.e., the corresponding entries of $V\simeq UU_\epsilon$; the factors $\delta$ and $1/\sqrt{1-\delta^2}$ arising from the kinetic mixing appear explicitly in the vertices. They are
\begin{align}
f_{B2} &= -\frac{(g_X/g)}{\sqrt{(g_H/g)^2 + (g_X/g)^2}} c_\epsilon,\hs
f_{B3} = -\frac{(g_X/g)}{\sqrt{(g_H/g)^2 + (g_X/g)^2}} s_\epsilon,\\
f_{C2} &= -s_\epsilon,\hs
f_{C3} = c_\epsilon,\\
f_{AH2} &= \frac{(g_H/g)}{\sqrt{(g_H/g)^2 + (g_X/g)^2}} c_\epsilon,\hs
f_{AH3} = \frac{(g_H/g)}{\sqrt{(g_H/g)^2 + (g_X/g)^2}} s_\epsilon,
\end{align}
{\allowdisplaybreaks
and the shorthand vertex factors $V_{Z_i Z_j \dots}$ denote
\begin{align}
V_{Z_{2} Z_{3} H_2}&=\frac{i}{2} \Big\{s_\xi \, \omega \left[ (f_{AH2}\,g_H - f_{B2}\,g_X) - \frac{f_{C2}\,(g_M - \delta\,g_X)}{\sqrt{1-\delta^2}} \right]\crn
&\quad \times \left[ (f_{AH3}\,g_H - f_{B3}\,g_X) - \frac{f_{C3}\,(g_M - \delta\,g_X)}{\sqrt{1-\delta^2}} \right]\nonumber \\ &\quad+ \frac{16\,f_{C2}\,f_{C3}\,g_M^2\,c_\xi\,\Lambda}{1-\delta^2}\Big\},
\\
V_{Z_{2} Z_{3} H_1}&=\frac{i}{2} \Big\{c_\xi \, \omega \left[ (f_{AH2}\,g_H - f_{B2}\,g_X) - \frac{f_{C2}\,(g_M - \delta\,g_X)}{\sqrt{1-\delta^2}} \right]\crn
&\quad\times \left[ (f_{AH3}\,g_H - f_{B3}\,g_X) - \frac{f_{C3}\,(g_M - \delta\,g_X)}{\sqrt{1-\delta^2}} \right]\nonumber \\ &\quad- \frac{16\,f_{C2}\,f_{C3}\,g_M^2\,s_\xi\,\Lambda}{1-\delta^2}\Big\},
\\
V_{Z_{2} Z_{3} H_1 H_1}&=
\frac{i}{2}\Big\{c_{\xi} ^2 \left[(f_{AH2}\,g_H - f_{B2}\,g_X)-\frac{f_{C2}\,(g_M - \delta\,g_X)}{\sqrt{1-\delta^2}}\right]\crn
&\quad\times \left[(f_{AH3}\,g_H - f_{B3}\,g_X)-\frac{f_{C3}\,(g_M - \delta\,g_X)}{\sqrt{1-\delta^2}}\right]\nonumber \\ &\quad+\frac{16\,f_{C2}\,f_{C3}\,g_M^2\,s_{\xi}^2}{1-\delta^2}\Big\},
\\
V_{Z_{2} Z_{3} H_2 H_2}&=\frac{i}{2}\Big\{s_{\xi} ^2 \left[(f_{AH2}\,g_H - f_{B2}\,g_X)-\frac{f_{C2}\,(g_M - \delta\,g_X)}{\sqrt{1-\delta^2}}\right]\crn
&\quad\times \left[(f_{AH3}\,g_H - f_{B3}\,g_X)-\frac{f_{C3}\,(g_M - \delta\,g_X)}{\sqrt{1-\delta^2}}\right]\nonumber \\ &\quad+\frac{16\,f_{C2}\,f_{C3}\,g_M^2\,c_{\xi}^2}{1-\delta^2}\Big\},
\\
V_{Z_{2} Z_{3} H_1 H_2}&=\frac{i \, c_\xi \, s_\xi}{2}\Big\{\left[ (f_{AH2}\,g_H - f_{B2}\,g_X) - \frac{f_{C2}\,(g_M - \delta\,g_X)}{\sqrt{1-\delta^2}} \right]\crn
&\quad\times \left[ (f_{AH3}\,g_H - f_{B3}\,g_X) - \frac{f_{C3}\,(g_M - \delta\,g_X)}{\sqrt{1-\delta^2}} \right]\nonumber \\ &\quad- \frac{16\,f_{C2}\,f_{C3}\,g_M^2}{1-\delta^2}\Big\},
\end{align}
\begin{align}
V_{Z_1Z_2H_{dark}^+ H_{dark}^-}&= \frac{i g}{2 c_W \sqrt{1-\delta^2}} \Big[ (s_\beta^2 - 2 s_W^2) \left( \sqrt{1-\delta^2} f_{AH2} g_H + f_{C2} g_M \right) \nonumber \\ &\quad- 2 c_\beta^2 s_W^2 \left( \sqrt{1-\delta^2} f_{B2} g_X - \delta f_{C2} g_X \right) \Big],
\\
V_{Z_2Z_2H_{dark}^+ H_{dark}^-}&=\frac{i}{2(1-\delta^2)} \Big\{ c_\beta^2 \left[ \sqrt{1-\delta^2} (f_{AH2} g_H + f_{B2} g_X) + f_{C2} (g_M - \delta g_X) \right]^2 \nonumber \\ &\quad+ s_\beta^2 \left( \sqrt{1-\delta^2} f_{AH2} g_H + f_{C2} g_M \right)^2 \Big\},
\\
V_{Z_1Z_3H_{dark}^+ H_{dark}^-}&=\frac{i g}{2 c_W \sqrt{1-\delta^2}} \Big[ (s_\beta^2 - 2 s_W^2) \left( \sqrt{1-\delta^2} f_{AH3} g_H + f_{C3} g_M \right)\nonumber \\ &\quad - 2 c_\beta^2 s_W^2 \left( \sqrt{1-\delta^2} f_{B3} g_X - \delta f_{C3} g_X \right) \Big],
\\
V_{Z_2Z_3H_{dark}^+ H_{dark}^-}&= \frac{i}{2} \Bigg\{ c_\beta ^2 \left[ (f_{AH2}\,g_H + f_{B2}\,g_X) + \frac{f_{C2}\,(g_M - \delta\,g_X)}{\sqrt{1-\delta^2}} \right]\crn
&\quad\times \left[ (f_{AH3}\,g_H + f_{B3}\,g_X) + \frac{f_{C3}\,(g_M - \delta\,g_X)}{\sqrt{1-\delta^2}} \right] \nonumber \\
&\quad + s_\beta ^2 \left( f_{AH2}\,g_H + \frac{f_{C2}\,g_M}{\sqrt{1-\delta^2}} \right)\left( f_{AH3}\,g_H + \frac{f_{C3}\,g_M}{\sqrt{1-\delta^2}} \right) \Bigg\},
\\
V_{Z_3Z_3H_{dark}^+ H_{dark}^-}&=\frac{i}{2(1-\delta^2)} \Big\{ c_\beta^2 \left[ \sqrt{1-\delta^2} (f_{AH3} g_H + f_{B3} g_X) + f_{C3} (g_M - \delta g_X) \right]^2\nonumber\\ &\quad + s_\beta^2 \left( \sqrt{1-\delta^2} f_{AH3} g_H + f_{C3} g_M \right)^2 \Big\}.
\end{align}}

\begin{table}[h]
\begin{tabular}{|c|c|c|c|}
\hline 
Vertex & Coupling & Vertex & Coupling \\ \hline
$W_{1\mu}^+ \eta^{0*} \overleftrightarrow{\partial^\mu} H_{\text{dark}}^-$ & $\frac{i}{\sqrt{2}} g s_\beta$&$W_{2\mu}^+ h \overleftrightarrow{\partial^\mu} H_{\text{dark}}^-$ & $-\frac{1}{2} i g_H s_\beta$\\
$W_{2\mu}^+ H_1 \overleftrightarrow{\partial^\mu} H_{\text{dark}}^-$ & $\frac{1}{2} i g_H c_\beta c_\xi$&$W_{2\mu}^+ H_2 \overleftrightarrow{\partial^\mu} H_{\text{dark}}^-$ & $\frac{1}{2} i g_H c_\beta s_\xi$\\
\hline
\end{tabular}
\caption{\label{bangdd1}
Interactions of a non-Hermitian gauge boson with two scalars.}
\end{table}

\begin{table}[h]
\begin{tabular}{|c|c|}
\hline 
Vertex & Coupling \\ \hline
$A_\mu H_{\text{dark}}^+ \overleftrightarrow{\partial^\mu} H_{\text{dark}}^-$ & $i e$ \\$Z_{1\mu} \eta^0 \overleftrightarrow{\partial^\mu} \eta^{0*}$ & $\frac{i g}{2 c_W}$\\
$Z_{1\mu} H_{\text{dark}}^+ \overleftrightarrow{\partial^\mu} H_{\text{dark}}^-$ & $\frac{i g}{2 c_W} (s_\beta^2 - 2 s_W^2)$\\$Z_{2\mu} \eta^0 \overleftrightarrow{\partial^\mu} \eta^{0*}$ & $-\frac{i \left( \sqrt{1-\delta^2} f_{AH2} g_H + f_{C2} g_M \right)}{2\sqrt{1-\delta^2}}$\\
$Z_{2\mu} H_{\text{dark}}^+ \overleftrightarrow{\partial^\mu} H_{\text{dark}}^-$&$ \frac{i }{2\sqrt{1-\delta^2}} \left[ \sqrt{1-\delta^2} f_{AH2} g_H + f_{C2} g_M + c_\beta^2 \left( \sqrt{1-\delta^2} f_{B2} g_X - \delta f_{C2} g_X \right) \right] $\\
$Z_{3\mu} \eta^0 \overleftrightarrow{\partial^\mu} \eta^{0*}$ & $-\frac{i \left( \sqrt{1-\delta^2} f_{AH3} g_H + f_{C3} g_M \right)}{2\sqrt{1-\delta^2}}$ \\
$Z_{3\mu} H_{\text{dark}}^+ \overleftrightarrow{\partial^\mu} H_{\text{dark}}^-$ & $\frac{i}{2\sqrt{1-\delta^2}} \left[ \sqrt{1-\delta^2} f_{AH3} g_H + f_{C3} g_M + c_\beta^2 \left( \sqrt{1-\delta^2} f_{B3} g_X - \delta f_{C3} g_X \right) \right]$ \\
\hline
\end{tabular}
\caption{\label{bangdd2}
Interactions of a neutral gauge boson with two scalars.}
\end{table}

\begin{table}[h]
\begin{tabular}{|c|c|c|c|}
\hline 
Vertex & Coupling & Vertex & Coupling \\ \hline
$W_1^+ W_2^{-} \eta^{0*}$ & $-\frac{i}{\sqrt{2}} g_H g v$&$W_{2}^+ W_2^{-} h$ & $\frac{1}{2} i g_H^2 v$\\
$W_{2}^+ W_2^{-} H_1$ & $\frac{1}{2} i g_H^2 c_\xi \omega$ &
$W_{2}^+ W_2^{-} H_2$ & $\frac{1}{2} i g_H^2 s_\xi \omega$\\
$W_1^+ W_1^{-} h$ & $\frac{1}{2} i g^2 v$&$W_{2}^+ W_1^{-} \eta^0$ & $-\frac{i}{\sqrt{2}} g_H g v$ \\
\hline
\end{tabular}
\caption{\label{bangdd3}
Interactions of a scalar with two non-Hermitian gauge bosons.}
\end{table}

\begin{table}[h]
\begin{tabular}{|c|c|}
\hline 
Vertex & Coupling  \\ \hline
$Z_1 W_2^{+} H_{\text{dark}}^-$ & $-\frac{i g_H g}{2 c_W} \left( c_W^2 s_\beta v + s_W^2 c_\beta \omega \right)$\\
$Z_{2} W_2^{+} H_{\text{dark}}^-$ & $\frac{i g_H}{2\sqrt{1-\delta^2}} \left[ c_\beta \omega \left( f_{C2} g_M + \sqrt{1-\delta^2} f_{B2} g_X - \delta f_{C2} g_X \right) - s_\beta v f_{C2} g_M \right]$\\
$Z_{3} W_2^{+} H_{\text{dark}}^-$ & $\frac{i g_H}{2\sqrt{1-\delta^2}} \left[ c_\beta \omega \left( f_{C3} g_M + \sqrt{1-\delta^2} f_{B3} g_X - \delta f_{C3} g_X \right) - s_\beta v f_{C3} g_M \right]$ \\
\hline
\end{tabular}
\caption{\label{bangdd4}
Interactions of a scalar with a non-Hermitian and a neutral gauge boson.}
\end{table}

\begin{table}[h]
\begin{tabular}{|c|c|}
\hline 
Vertex & Coupling  \\ \hline

$Z_1 Z_1 h$ & $\frac{i g^2 v}{2 c_W^2}$\\
$Z_1 Z_{2} h$ & $-\frac{i g v}{2 c_W \sqrt{1-\delta^2}} \left( \sqrt{1-\delta^2} f_{AH2} g_H - f_{C2} g_M \right)$ \\
$Z_{2} Z_{2} H_2$ & $\frac{i}{2(1-\delta^2)} \left\{ s_\xi \omega \left[ \sqrt{1-\delta^2} (f_{AH2} g_H - f_{B2} g_X) - f_{C2} (g_M - \delta g_X) \right]^2 + 16 f_{C2}^2 g_M^2 c_\xi \Lambda \right\}$ \\
$Z_{2} Z_{2} H_1$ & $\frac{i}{2(1-\delta^2)} \left\{ c_\xi \omega \left[ \sqrt{1-\delta^2} (f_{AH2} g_H - f_{B2} g_X) - f_{C2} (g_M - \delta g_X) \right]^2 - 16 f_{C2}^2 g_M^2 s_\xi \Lambda \right\}$ \\
$Z_{2} Z_{2} h$ & $\frac{i v}{2(1-\delta^2)} \left( \sqrt{1-\delta^2} f_{AH2} g_H - f_{C2} g_M \right)^2$ \\
$Z_1 Z_{3} h$ & $-\frac{i g v}{2 c_W \sqrt{1-\delta^2}} \left( \sqrt{1-\delta^2} f_{AH3} g_H - f_{C3} g_M \right)$ \\

$Z_{2} Z_{3} H_2$ &$V_{Z_{2} Z_{3} H_2}$\\
$Z_{2} Z_{3} H_1$&$V_{Z_{2} Z_{3} H_1}$\\
$Z_{2} Z_{3} h$ & $\frac{i v}{2(1-\delta^2)} \left( \sqrt{1-\delta^2} f_{AH2} g_H - f_{C2} g_M \right) \left( \sqrt{1-\delta^2} f_{AH3} g_H - f_{C3} g_M \right)$ \\

$Z_{3} Z_{3} H_2$ & $\frac{i}{2(1-\delta^2)} \left\{ s_\xi \omega \left[ \sqrt{1-\delta^2} (f_{AH3} g_H - f_{B3} g_X) - f_{C3} (g_M - \delta g_X) \right]^2 + 16 f_{C3}^2 g_M^2 c_\xi \Lambda \right\}$ \\

$Z_{3} Z_{3} H_1$ & $\frac{i}{2(1-\delta^2)} \left\{ c_\xi \omega \left[ \sqrt{1-\delta^2} (f_{AH3} g_H - f_{B3} g_X) - f_{C3} (g_M - \delta g_X) \right]^2 - 16 f_{C3}^2 g_M^2 s_\xi \Lambda \right\}$ \\

$Z_{3} Z_{3} h$ & $\frac{i v}{2(1-\delta^2)} \left( \sqrt{1-\delta^2} f_{AH3} g_H - f_{C3} g_M \right)^2$ \\
\hline
\end{tabular}
\caption{\label{bangdd5}
Interactions of a scalar with two neutral gauge bosons.}
\end{table}

\begin{table}[h]
\begin{tabular}{|c|c|c|c|}
\hline 
Vertex & Coupling & Vertex & Coupling \\ \hline
$W_1^+ W_2^{-} \eta^{0*} h$ & $-\frac{i}{\sqrt{2}} g_H g$ &
$W_{2}^+ W_2^{-} \eta^0 \eta^{0*}$ & $\frac{1}{2} i g_H^2$ \\
$W_{2}^+ W_2^{-} h h$ & $\frac{1}{2} i g_H^2$ &
$W_{2}^+ W_2^{-} H_1 H_1$ & $\frac{1}{2} i g_H^2 c_\xi^2$ \\
$W_{2}^+ W_2^{-} H_{\text{dark}}^+ H_{\text{dark}}^-$ & $\frac{1}{2} i g_H^2$ &
$W_{2}^+ W_2^{-} H_1 H_2$ & $\frac{1}{2} i g_H^2 c_\xi s_\xi$ \\
$W_{2}^+ W_2^{-} H_2 H_2$ & $\frac{1}{2} i g_H^2 s_\xi^2$ &$W_1^+ W_1^{-} \eta^0 \eta^{0*}$ & $\frac{1}{2} i g^2$\\
$W_1^+ W_1^{-} h h$ & $\frac{1}{2} i g^2$ &
$W_1^+ W_1^{-} H_{\text{dark}}^+ H_{\text{dark}}^-$ & $\frac{1}{2} i g^2 s_\beta^2$ \\
$W_{2}^+ W_1^{-} \eta^0 h$ & $-\frac{i}{\sqrt{2}} g_H g$&&\\
\hline
\end{tabular}
\caption{\label{bangdd6}
Interactions of two non-Hermitian gauge bosons with two scalars.}
\end{table}

\begin{table}[h]
\begin{tabular}{|c|c|}
\hline 
Vertex & Coupling  \\ \hline
$A W_1^{+} \eta^{0*} H_{\text{dark}}^-$ & $\frac{i}{\sqrt{2}} e g s_\beta$ \\
$A W_2^{+} h H_{\text{dark}}^-$ & $-\frac{1}{2} i e g_H s_\beta$ \\
$A W_2^{+} H_1 H_{\text{dark}}^-$ & $\frac{1}{2} i e g_H c_\beta c_\xi$ \\$A W_2^{+} H_2 H_{\text{dark}}^-$  & $\frac{1}{2} i e g_H c_\beta s_\xi$\\
$A W_2^{-} h H_{\text{dark}}^+$ & $-\frac{1}{2} i e g_H s_\beta$\\$A W_2^{-} H_1 H_{\text{dark}}^+$ & $\frac{1}{2} i e g_H c_\beta c_\xi$\\
$A W_2^{-} H_2 H_{\text{dark}}^+$ & $\frac{1}{2} i e g_H c_\beta s_\xi$\\$A W_1^{-} \eta^0 H_{\text{dark}}^+$ & $\frac{i}{\sqrt{2}} e g s_\beta$\\
$Z_1 W_1^{+} \eta^{0*} H_{\text{dark}}^-$ & $-\frac{i}{\sqrt{2}} g^2 s_\beta \frac{s_W^2}{c_W}$ \\
$Z_1 W_2^{+} h H_{\text{dark}}^-$ & $-\frac{1}{2} i c_W g_H g s_\beta$ \\
$Z_1 W_2^{+} H_1 H_{\text{dark}}^-$ & $-\frac{1}{2} i c_\beta c_\xi g_H g \frac{s_W^2}{c_W}$ \\
$Z_1 W_2^{+} H_2 H_{\text{dark}}^-$ & $-\frac{1}{2} i c_\beta s_\xi g_H g \frac{s_W^2}{c_W}$ \\

$Z_{2} W_1^{+} \eta^{0*} H_{\text{dark}}^-$ & $\frac{i g s_\beta}{\sqrt{2}\sqrt{1-\delta^2}} \left( \sqrt{1-\delta^2} f_{AH2} g_H + f_{C2} g_M \right)$ \\
$Z_{2} W_2^{+} h H_{\text{dark}}^-$ & $-\frac{i f_{C2} g_H g_M s_\beta}{2 \sqrt{1-\delta^2}}$ \\
$Z_{2} W_2^{+} H_1 H_{\text{dark}}^-$ & $\frac{i c_\beta c_\xi g_H}{2 \sqrt{1-\delta^2}} \left[ f_{C2} g_M + \sqrt{1-\delta^2} f_{B2} g_X - \delta f_{C2} g_X \right]$ \\
$Z_{2} W_2^{+} H_2 H_{\text{dark}}^-$ & $\frac{i c_\beta s_\xi g_H}{2 \sqrt{1-\delta^2}} \left[ f_{C2} g_M + \sqrt{1-\delta^2} f_{B2} g_X - \delta f_{C2} g_X \right]$ \\
$Z_{2} W_2^{-} h H_{\text{dark}}^+$ & $-\frac{i f_{C2} g_H g_M s_\beta}{2 \sqrt{1-\delta^2}}$\\

$Z_{3} W_1^{+} \eta^{0*} H_{\text{dark}}^-$ & $\frac{i g s_\beta}{\sqrt{2}\sqrt{1-\delta^2}} \left( \sqrt{1-\delta^2} f_{AH3} g_H + f_{C3} g_M \right)$ \\
$Z_{3} W_2^{+} H_1 H_{\text{dark}}^-$ & $\frac{i c_\beta c_\xi g_H}{2 \sqrt{1-\delta^2}} \left[ f_{C3} g_M + \sqrt{1-\delta^2} f_{B3} g_X - \delta f_{C3} g_X \right]$ \\
$Z_{3} W_2^{+} h H_{\text{dark}}^-$ & $-\frac{i f_{C3} g_H g_M s_\beta}{2 \sqrt{1-\delta^2}}$ \\
$Z_{3} W_2^{+} H_2 H_{\text{dark}}^-$ & $\frac{i c_\beta s_\xi g_H}{2 \sqrt{1-\delta^2}} \left[ f_{C3} g_M + \sqrt{1-\delta^2} f_{B3} g_X - \delta f_{C3} g_X \right]$ \\
$Z_{3} W_1^{-} \eta^0 H_{\text{dark}}^+$ & $\frac{i g s_\beta}{\sqrt{2}\sqrt{1-\delta^2}} \left( \sqrt{1-\delta^2} f_{AH3} g_H + f_{C3} g_M \right)$ \\
\hline
\end{tabular}
\caption{\label{bangdd7} Interactions of two scalars with a non-Hermitian and a neutral gauge boson.}
\end{table}

\begin{table}[h]
\begin{tabular}{|c|c|}
\hline 
Vertex & Coupling \\ \hline
$A A H_{\text{dark}}^+ H_{\text{dark}}^-$&$2 i e^2$ \\ $A Z_1 H_{\text{dark}}^+ H_{\text{dark}}^-$ & $i g^2 t_W (s_\beta^2 - 2 s_W^2)$ \\
$A Z_{2} H_{\text{dark}}^+ H_{\text{dark}}^-$&$ \frac{i e}{\sqrt{1-\delta^2}} \left[ \sqrt{1-\delta^2} f_{AH2} g_H + f_{C2} g_M + c_\beta^2 \left( \sqrt{1-\delta^2} f_{B2} g_X - \delta f_{C2} g_X \right) \right] $\\

$Z_1 Z_1 \eta^0 \eta^{0*}$ & $\frac{i g^2}{2 c_W^2}$ \\
$Z_1 Z_1 h h$ & $\frac{i g^2}{2 c_W^2}$ \\
$Z_1 Z_1 H_{\text{dark}}^+ H_{\text{dark}}^-$ & $\frac{i g^2}{2 c_W^2} \left[ s_\beta^2 (1 - 2 s_W^2)^2 + 4 c_\beta^2 s_W^4 \right]$\\

$Z_1 Z_{2} \eta^0 \eta^{0*}$ & $-\frac{i g}{2 c_W \sqrt{1-\delta^2}} \left( \sqrt{1-\delta^2} f_{AH2} g_H + f_{C2} g_M \right)$ \\
$Z_1 Z_{2} h h$ & $-\frac{i g}{2 c_W \sqrt{1-\delta^2}} \left( \sqrt{1-\delta^2} f_{AH2} g_H - f_{C2} g_M \right)$ \\
$Z_1 Z_{2} H_{\text{dark}}^+ H_{\text{dark}}^-$ &$V_{Z_1Z_2H_{dark}^+ H_{dark}^-}$ \\
$Z_{2} Z_{2} \eta^0 \eta^{0*}$ & $\frac{i}{2(1-\delta^2)} \left( \sqrt{1-\delta^2} f_{AH2} g_H + f_{C2} g_M \right)^2$ \\
$Z_{2} Z_{2} h h$ & $\frac{i}{2(1-\delta^2)} \left( \sqrt{1-\delta^2} f_{AH2} g_H - f_{C2} g_M \right)^2$ \\
$Z_{2} Z_{2} H_1 H_1$ & $\frac{i}{2(1-\delta^2)} \left\{ c_\xi^2 \left[ \sqrt{1-\delta^2} (f_{AH2} g_H - f_{B2} g_X) - f_{C2} (g_M - \delta g_X) \right]^2 + 16 f_{C2}^2 g_M^2 s_\xi^2 \right\}$ \\
$Z_{2} Z_{2} H_2 H_2$ & $\frac{i}{2(1-\delta^2)} \left\{ s_\xi^2 \left[ \sqrt{1-\delta^2} (f_{AH2} g_H - f_{B2} g_X) - f_{C2} (g_M - \delta g_X) \right]^2 + 16 f_{C2}^2 g_M^2 c_\xi^2 \right\}$ \\
$Z_{2} Z_{2} H_{\text{dark}}^+ H_{\text{dark}}^-$ & $V_{Z_2Z_2H_{dark}^+ H_{dark}^-}$  \\
$Z_{2} Z_{2} H_1 H_2$ & $\frac{i c_\xi s_\xi}{2(1-\delta^2)} \left\{ \left[ \sqrt{1-\delta^2} (f_{AH2} g_H - f_{B2} g_X) - f_{C2} (g_M - \delta g_X) \right]^2 - 16 f_{C2}^2 g_M^2 \right\}$ \\
$A Z_{3} H_{\text{dark}}^+ H_{\text{dark}}^-$ & $\frac{i e}{\sqrt{1-\delta^2}} \left[ \sqrt{1-\delta^2} f_{AH3} g_H + f_{C3} g_M + c_\beta^2 \left( \sqrt{1-\delta^2} f_{B3} g_X - \delta f_{C3} g_X \right) \right]$ \\
\hline
\end{tabular}
\caption{\label{bangdd8}
Interactions of two scalars with two neutral gauge bosons (continued in Table~\ref{bangdd9}).}
\end{table}

\begin{table}[h]
\begin{tabular}{|c|c|}
\hline 
Vertex & Coupling \\ \hline
$Z_1 Z_{3} \eta^0 \eta^{0*}$ & $-\frac{i g}{2 c_W \sqrt{1-\delta^2}} \left( \sqrt{1-\delta^2} f_{AH3} g_H + f_{C3} g_M \right)$ \\
$Z_1 Z_{3} h h$ & $-\frac{i g}{2 c_W \sqrt{1-\delta^2}} \left( \sqrt{1-\delta^2} f_{AH3} g_H - f_{C3} g_M \right)$ \\
$Z_1 Z_{3} H_{\text{dark}}^+ H_{\text{dark}}^-$ & $V_{Z_1Z_3H_{dark}^+ H_{dark}^-} $ \\

$Z_{2} Z_{3} \eta^0 \eta^{0*}$ & $\frac{i}{2(1-\delta^2)} \left( \sqrt{1-\delta^2} f_{AH2} g_H + f_{C2} g_M \right) \left( \sqrt{1-\delta^2} f_{AH3} g_H + f_{C3} g_M \right)$ \\
$Z_{2} Z_{3} h h$ & $\frac{i}{2(1-\delta^2)} \left( \sqrt{1-\delta^2} f_{AH2} g_H - f_{C2} g_M \right) \left( \sqrt{1-\delta^2} f_{AH3} g_H - f_{C3} g_M \right)$ \\

$Z_{2} Z_{3} H_1 H_1$ & $V_{Z_{2} Z_{3} H_1 H_1}$ \\

$Z_{2} Z_{3} H_2 H_2$&$V_{Z_{2} Z_{3} H_2 H_2}$\\

$Z_{2} Z_{3} H_{\text{dark}}^+ H_{\text{dark}}^-$ & $V_{Z_2Z_3H_{dark}^+ H_{dark}^-}$ \\
$Z_{2} Z_{3} H_1 H_2$&$V_{Z_{2} Z_{3} H_1 H_2}$\\

$Z_{3} Z_{3} \eta^0 \eta^{0 *}$ & $\frac{i}{2(1-\delta^2)} \left( \sqrt{1-\delta^2} f_{AH3} g_H + f_{C3} g_M \right)^2$ \\

$Z_{3} Z_{3} h h$ & $\frac{i}{2(1-\delta^2)} \left( \sqrt{1-\delta^2} f_{AH3} g_H - f_{C3} g_M \right)^2$ \\

$Z_{3} Z_{3} H_1 H_1$ & $\frac{i}{2(1-\delta^2)} \left\{ c_\xi^2 \left[ \sqrt{1-\delta^2} (f_{AH3} g_H - f_{B3} g_X) - f_{C3} (g_M - \delta g_X) \right]^2 + 16 f_{C3}^2 g_M^2 s_\xi^2 \right\}$ \\

$Z_{3} Z_{3} H_2 H_2$ & $\frac{i}{2(1-\delta^2)} \left\{ s_\xi^2 \left[ \sqrt{1-\delta^2} (f_{AH3} g_H - f_{B3} g_X) - f_{C3} (g_M - \delta g_X) \right]^2 + 16 f_{C3}^2 g_M^2 c_\xi^2 \right\}$ \\

$Z_{3} Z_{3} H_{\text{dark}}^+ H_{\text{dark}}^-$ & $V_{Z_3Z_3H_{dark}^+ H_{dark}^-} $ \\

$Z_{3} Z_{3} H_1 H_2$ & $\frac{i c_\xi s_\xi}{2(1-\delta^2)} \left\{ \left[ \sqrt{1-\delta^2} (f_{AH3} g_H - f_{B3} g_X) - f_{C3} (g_M - \delta g_X) \right]^2 - 16 f_{C3}^2 g_M^2 \right\}$ \\

\hline
\end{tabular}
\caption{\label{bangdd9}
Interactions of two scalars with two neutral gauge bosons (continued).}
\end{table}

\end{document}